\documentclass[12pt]{article}

\def\be{\begin{equation}}
\def\ee{\end{equation}}

\def\R{\mathbb R}
\usepackage{amsmath,amssymb,amsthm}
\usepackage{graphicx,color,caption}
\usepackage{float}
\usepackage{placeins}
\usepackage{url}
\usepackage{array}
\usepackage{booktabs}
\usepackage{tabularx}
\usepackage{mathrsfs}
\usepackage[margin=1in]{geometry}
\usepackage{setspace}
\usepackage{cite}
\usepackage{microtype}
\usepackage[hidelinks]{hyperref}
\graphicspath{{Fig/}}
\newtheorem{theorem}{Theorem}
\newtheorem{proposition}[theorem]{Proposition}
\newtheorem{lemma}[theorem]{Lemma}
\newtheorem{corollary}[theorem]{Corollary}
\newtheorem{definition}[theorem]{Definition}

\newtheorem{remark}[theorem]{Remark}
\newtheorem{example}[theorem]{Example}
\makeatletter
\renewcommand{\@cite}[2]{({\itshape #1}{\if@tempswa , #2\fi})}
\makeatother

\title{ Fleeting Coherence in Chaotic Dynamics.}
\author{Igor Mezi\'c\thanks{University of California, Santa Barbara; mezic@ucsb.edu}\thanks{AIMdyn, Inc.}}
\date{}

\makeatletter
\renewcommand*\l@subsection{\@dottedtocline{2}{1.5em}{3.5em}}
\renewcommand*\l@subsubsection{\@dottedtocline{3}{5em}{4.4em}}
\makeatother
\let\arxivOriginalBibliography\thebibliography
\renewcommand{\thebibliography}[1]{%
  \arxivOriginalBibliography{#1}%
  \addcontentsline{toc}{section}{References and Notes}}

\begin{document}

\maketitle
\singlespacing

\begin{abstract}

Chaos theory introduced us to the surprising phenomenon: even low-dimensional natural phenomena can exhibit chaotic dynamics. And yet,  fleeting coherent phenomena occur in  chaotic processes as diverse as turbulent fluid convection and short-time coherent sleep spindles in neurology. They exhibit organized patterns that appear and disappear irregularly into the chaos. We characterize them using frequency-localized Koopman pseudo-eigenfunctions. We define the concept of Koopman Wavelet Modes (KWM), and relate their transient expression to passages near unstable periodic orbits and Cantor sets, and introduce the concept of initial condition-frequency analysis (ICON-FA) for study of coherence in chaotic dynamical systems. The framework connects operator-theoretic functional calculus, wavelet analysis, and dynamical systems, yielding a direct, matrix-free method - the Koopman Wavelet Algorithm (KWA) - for detecting finite-duration organization in chaotic dynamics. Applications include fluid convection and analysis of sleep spindle waves using multi-lead EEG measurements, in which KWA achieved the highest observed event F1 among sixteen implementations, including two pretrained neural networks. With no learned weights, this illustrates how an interpretable, lean computational method can extract short-lived organized activity from complex data.\end{abstract}

\clearpage
\tableofcontents
\clearpage

\section{Introduction}
 Humans have an innate sense of periodicity. Sun rises and sets in periodic interval, earth spins around it. These are examples of ``perfectly" periodic processes. However, we also have a deep reaction to music. Every note in music exhibits a finitely periodic behavior - the underlying oscillation of air driven by the vibration of a string (guitar)  or surface (drums, wind instruments) rises from nothing and it decays to it. Atmospheric phenomena such as the Madden-Julian oscillation exhibit coherent oscillatory patterns that strengthen, persist for finite intervals, and weaken, recurring irregularly.  But while we have a complete relationship between ``infinite time" periodicity and dynamical systems processes that produce it, we have few theoretical and computational tools describing such fleeting coherent events. 
 
 We address this problem here. Specifically, we 
 \begin{itemize}
 \item Formulate a set of theoretical tools that enable a precise definition of "fleeting coherence" in dynamical data. These are based on methods from operator theory and dynamical systems. We provide a deep connection between continuous spectrum of the Koopman operator, and unstable periodic orbits in chaotic systems whose instability is the underlying mechanistic cause of the so-called ``butterfly effect" \cite{lorenz2017deterministic}.
 \item Provide computational tools that enable detection of fleeting coherence. These are based on wavelets - mathematical objects that enable capture of finite time events from data \cite{Meyer1,MeyerCoifman}. In particular, in our formulation there is no need to even exhibit the matrix that corresponds to the operator driving the dynamics - thus avoiding the $n^2$ or worse scaling of methods that require matrix formulations such as the quadratic time and memory complexity of the self-attention mechanism in transformers relative to the input sequence length $n$.
 \item Introduce a set of new  tools useful for analysis of chaotic dynamical systems.   We introduce the concept of initial condition-frequency (ICON-FA) analysis as the state-space analogue of the standard  time-frequency wavelet analysis. We define Koopman Wavelet Modes (KWM) to be the continuous spectrum analogues of Koopman Modes. We show that the wavelet filtering provides us with objects - pseudo-eigenfunctions - that have  a finite-time regular, predictable behavior even as the full dynamics is unpredictable, and base an algorithm named Koopman Wavelet Algorithm (KWA) on them. We also prove these have a direct relationship with unstable periodic orbits (UPO's) in the chaotic sea \cite{cvitanovic2005chaos}. Given that time series foundational models still struggle with chaotic nature of such data\footnote{Results presented at NeurIPS 2025 showed that carefully tuned
linear regression outperforms widely used time-series foundation
models, including Chronos Base, on the forecasting benchmarks
examined \cite{bouainouche2025linear}.} \cite{NeurIPS2025TimeSeries} such tools provide the necessary mathematical backbone for future developments.
 \item In the process, we connect three mathematical subfields: operator theory, harmonic analysis and dynamical systems; specifically functional calculus, wavelet analysis and unstable periodic orbits in chaotic dynamical systems. The associated mathematical results and proofs are given in the Appendix. 
 \end{itemize}
This provides a computationally economical route to analyzing
systems of high dynamical complexity. Large model architectures
are not always necessary for extracting temporal structure:
simple linear models have outperformed substantially more
computationally demanding transformers on long-term forecasting
benchmarks \cite{zeng2023transformers}. In addition, modern large language model have an inherent interpretability issue. Here, our focus is the
definition, identification and interpretation of fleeting coherence using a lean computational method.
Our examples begin with the classical Lorenz system, proceed to direct
numerical simulations of Rayleigh--B\'enard convection, and
extend the analysis to neurophysiological recordings of sleep
spindles. These examples show how a lean computational method
can reveal recurrent coherent patterns in complex time series of different provenance,
and connect their temporal signatures to  organization
in observable space. 
The practical outcome is illustrated early in
Figure~\ref{fig:koopman-schematic-spectra}h,i: organized neurological sleep spindle
oscillations become visible in the filtered EEG. KWA, based on
their amplitude, phase coherence, and prominence above the spectral
background, achieves the highest observed event F1 - a measure of detection accuracy that balances correct detections against missed events and false alarms, described in the Appendix - under the primary overlap criterion
in a sixteen-implementation comparison on the NapEEG cohort, including
the pretrained SUMO and SUMOv2 neural networks
\cite{MeiEtAl2018NapEEG,KaulenEtAl2022SUMO,GriegerEtAl2026SUMOv2}.
The method uses explicit, interpretable criteria rather than learned
network weights; the comparison protocol and operating-point selection
are detailed in Section~\ref{sec:sleep-spindles} and the Appendix.
 
\section{Setting}
We assume that the dynamical evolution is generated by a continuous
invertible flow
\[
S^t:M\rightarrow M,\qquad t\in\mathbb R,
\]
where $M\subset\mathbb R^n$ is a compact attractor. Restricting
the dynamics to $M$ excludes off-attractor transients.
We assume that $S^t$ preserves a probability measure $\mu$,
so that the observation process is stationary with respect to $\mu$.
We take $\mu$ to be a physical invariant measure: time averages
of continuous observables converge to their corresponding
$\mu$-averages for a set of initial conditions of positive
Lebesgue measure in the ambient state space
\cite{young2002srb}.
We further assume that $\mu$ is ergodic. Thus, for
$\mu$-almost every initial condition, a single trajectory recovers
the ensemble averages and correlation functions of the selected
observables in the infinite-time limit, and hence their spectral
measures.

Let $\{\mathcal{K}^t\}$ denote the Koopman group associated with $S^{t}$, acting
on the space of observables $\mathcal H=L^{2}(M,\mu)$ by composition,
$
\mathcal K^{t}f=f\circ S^{t}
$
(see figure \ref{fig:koopman-schematic-spectra}a). 
\begin{figure}[!htbp]
\centering
\includegraphics[width=\textwidth,height=0.94\textheight,keepaspectratio]{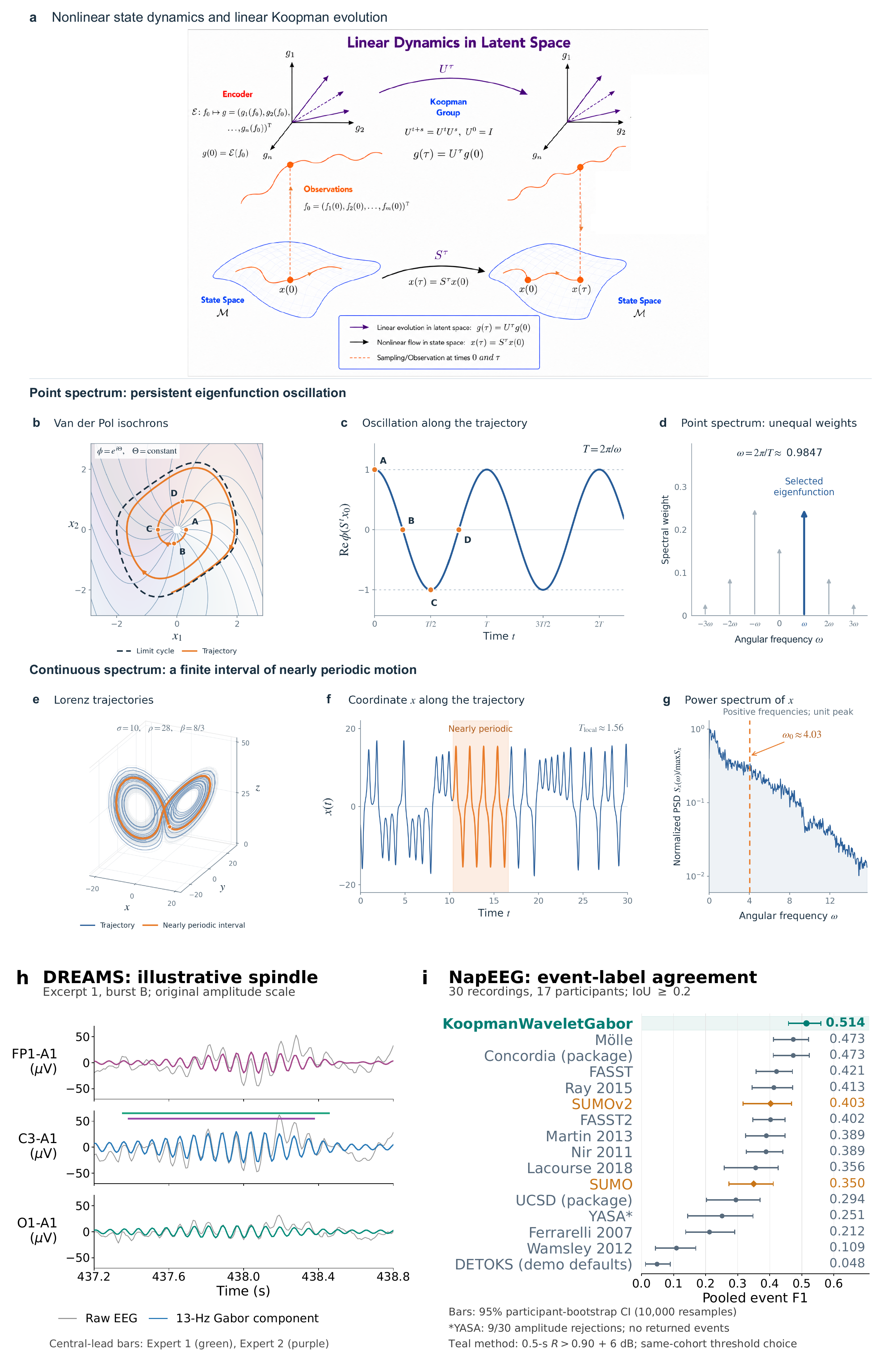}
\caption*{\textbf{Figure 1.} Koopman representations and spindle detection.
Full caption follows.}
\end{figure}
\begin{figure}[!htbp]
\caption{\footnotesize
Koopman representations, spectral signatures, and detection of fleeting coherence.
\label{fig:koopman-schematic-spectra}
(a) Nonlinear state evolution is represented through observations encoded
into latent coordinates, whose evolution is governed linearly by the
Koopman group. Orange dashed lines connect state, observation and latent
representations. 
(b) Van der Pol system's orange trajectory spirals toward
the stable limit cycle (dashed black).
(c) Despite this nonperiodic state evolution  the Koopman
eigenfunction's $\phi=e^{i\Theta}$ real
part oscillates periodically with constant amplitude; A--D mark
quarter-period increments. The constant-phase level sets - isochrons - of the eigenfunction are shown in the figure.
(d) Illustrative point-spectrum weights for a multiharmonic phase
observable on the limit cycle.  The selected fundamental frequency is
$\omega\approx0.9847$.
(e--g) Lorenz dynamics: state-space trajectories (e), the coordinate
$x(t)$ (f), and the peak-normalized, one-sided power spectral density
of the centered coordinate (g). Orange highlights a nearly periodic
episode with local period $T_{\mathrm{local}}\approx1.56$.
Its frequency $\omega_0=2\pi/T_{\mathrm{local}}\approx4.03$ is marked
by a dashed reference line that sits within broad continuous spectrum.
The broad spectrum coexists with temporary nearly periodic motion.
(h) Illustrative DREAMS excerpt-1 EEG during burst B, showing the three
record-mean-centered leads and their 13-Hz Gabor wavelet filtered components
$2\operatorname{Re}\phi$; this is the episode analyzed in
Figure~\ref{fig:sleep-spindles-compound}d,e. Green and purple bars are
the two experts' central-lead annotations; grey traces are EEG and
coloured curves are filtered components, without amplitude rescaling.
(i) NapEEG event-detection F1 for sixteen implementations on all 30 recordings from 17 participants,
using the same one-to-one matching rule for every method
(intersection-over-union $\geq0.2$).
KoopmanWaveletGabor uses a 0.5-s phase-coherence test $R>0.90$ and a
6-dB spectral-background test. Teal identifies KoopmanWaveletGabor, orange identifies
the SUMO and SUMOv2 neural networks, and grey identifies the other comparators.
Bars are 95\% participant-bootstrap intervals, conditional
on the selected settings.
Methods, threshold-selection history, and the common-21-record
comparison are given in Appendix Section~\ref{sec:napeeg-benchmark}.
}
\end{figure}
The Koopman Mode Decomposition \cite{Mezic:2005} separates $\mathcal{K}^t$ into
its point and continuous spectrum parts,
\be
\mathcal{K}^t=\mathcal{K}^t_p+\mathcal{K}^t_c ,
\ee
where $\mathcal{K}^t_p$ has pure point spectrum and $\mathcal{K}^t_c$ purely
continuous spectrum (see figure \ref{fig:koopman-schematic-spectra}b-g. For an observable $f\in L^2$
\be
\mathcal{K}^t_p f(x_0)=\sum_{j=1}^{n} e^{i\omega_j t} \phi_j P_j f(x_0)
\ee
where $ n $ can be $\infty$, $i\omega_j,\phi_j$ are eigenvalues and eigenfunctions of $\mathcal{K}^t$ 
that satisfy
\be
\mathcal{K}^t\phi_j=e^{i\omega_j t}\phi_j
\ee
and $P_j(f)$ is the j-th Koopman Mode. This can be interpreted as the value of the ``forever coherently oscillating" part of the observable $f$ starting at $x_0$ after time $t$.  In Koopman operator theory, eigenfunctions 
play a special role, as they define geometric features in state space - such as invariant sets, isochrons and isostables 
\cite{Mezic1998,MauroyandMezic,MauroyMezicandMoehlis}.

 However, many systems of scientific interest---including
chaotic systems, turbulent flows, and mixing phenomena---possess a
 continuous spectrum, for which no individual frequency carries
finite spectral weight. 
It is well known \cite{Mane} that on the space of zero-mean, square integrable functions, weakly mixing measure-preserving systems do not have any eigenvalues   and thus possess only continuous spectrum. It is also well known that many chaotic systems of interest, including uniformly hyperbolic systems and Lorenz-type attractors, possess a dense set of unstable periodic orbits.   In such systems, methods of projection on eigenfunctions such as the Fourier averaging at a single frequency \cite{MauroyandMezic,MauroyMezicandMoehlis}
converge to zero in $L^2(\mu)$ on the continuous spectral component, even though the dynamics may contain strong finite-duration oscillatory
components.  Consequently,
 Fourier averages are intrinsically limited to the point spectrum
of the Koopman operator. However, exceptional trajectories in the chaotic sea, for example unstable periodic orbits (UPO's), can nevertheless have nonzero Fourier averages, and play a critical role in description of statistical properties of chaotic dynamics \cite{cvitanovic2005chaos}. But they are sets of zero measure (probability of observing them). A natural way to overcome this limitation is to replace the extraction of a
single frequency by a \emph{localized spectral filter} that selects a narrow
band of frequencies.  This leads to spectral filtering onto narrow frequency bands that define
$\epsilon$-pseudo-eigenfunctions - observables $\phi$ of finite magnitude that satisfy
\be
||\mathcal{K}^t\phi-e^{i\omega t}\phi||\leq\epsilon t||\phi||
\ee
These observables can have appreciable amplitude in regions whose
trajectories follow resonant unstable periodic orbits over the interval
emphasized by the wavelet kernel described next. 
\section{Spectral Filtering and Complex Wavelet Time Averaging}
\label{sec:spectfil}

Let $\mathcal P_g$ denote the spectral filtering operator associated
with a frequency filter $g$. Rather than isolating a single Koopman
eigenfrequency, $\mathcal P_g$ extracts the component of an observable
within the frequency band selected by $g$. For an observable $f$ with
continuous spectral amplitude $a_f(\theta,x_0)$, where
$|a_f(\theta,x_0)|^2$ is the spectral density and $\theta$ parameterizes
the generator spectrum $i\theta$,
\be
\mathcal P_g f(x_0)
=
\int_{\mathbb R}g(\theta)a_f(\theta,x_0)\,d\theta.
\ee
The general functional-calculus formulation is given in the
Appendix.

If $\psi_g=\mathcal F^{-1}g$, where $\mathcal F^{-1}$ is the inverse Fourier transform, the functional calculus gives
\be
\mathcal P_g f(x_0)
=
\int_{-\infty}^{\infty}
\psi_g(t)\,\mathcal K^t f(x_0)\,dt.
\label{wav}
\ee
Thus, every spectral filter with an inverse Fourier transform
defines a time-domain ``wavelet average" (\ref{wav}). Because
$\mathcal K^t f(x_0)$ is evaluated along a trajectory, equation
(\ref{wav}) provides a direct, data-driven method for computing
frequency-localized observables.

The sharp filter selecting the interval
$[\omega-\Delta,\omega+\Delta]$ is
$
g_{\omega,\Delta}(\theta)
=
\chi_{[\omega-\Delta,\omega+\Delta]}(\theta).
$
Its inverse Fourier transform is the complex Shannon wavelet
\be
\psi_{\Delta}(t,\omega)
=
\frac{1}{\pi}e^{-i\omega t}\frac{\sin(\Delta t)}{t},
\ee
and therefore
\be
E([\omega-\Delta,\omega+\Delta])f(x_0)
=
\int_{-\infty}^{\infty}
\psi_{\Delta}(t,\omega)\,
\mathcal K^t f(x_0)\,dt.
\label{ShannFilm}
\ee
This integral converges for almost every initial condition under the
continuous Wiener--Wintner theorem \cite{Petersen,Laceyetal}. The
Shannon wavelet is distinguished because it gives the exact spectral
projection onto the selected interval. Its slow
$O(|t|^{-1})$ decay reflects the trade-off between exact frequency
localization and temporal localization. As shown below, the resulting
band-limited observables evolve approximately as Koopman
eigenfunctions, motivating the term \emph{pseudo-eigenfunction}.

\begin{figure}[!htbp]
\centering
\includegraphics[width=\textwidth,trim=0 228bp 0 0,clip]
{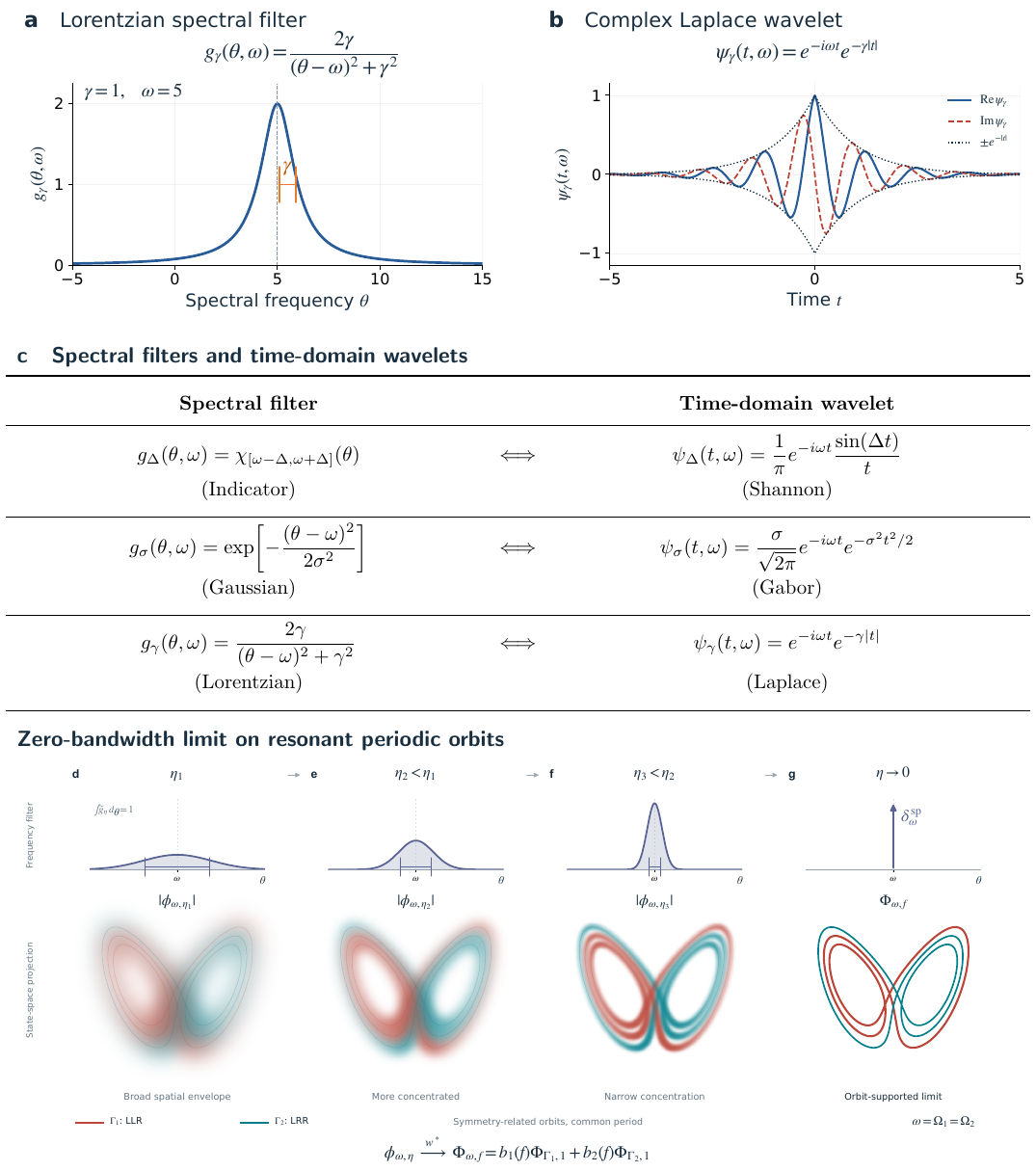}
\captionsetup{font=footnotesize}
\caption{Spectral filters and time-domain wavelets.
(a,b) A Lorentzian spectral filter and its complex Laplace wavelet,
shown for $\gamma=1$ and $\omega=5$.
(c) Indicator, Gaussian, and Lorentzian filters and the corresponding
Shannon, Gabor, and Laplace wavelets under the manuscript's Fourier
convention. For comparison with orbit Fourier coefficients, peak
normalization divides each filter and its kernel by
$g_\eta(\omega,\omega)$; this equals one for the displayed indicator
and Gaussian filters and $2/\gamma$ for the Lorentzian filter.}
\label{fig:filters-wavelets-upo}
\end{figure}

Smoother localization is obtained with, for example, Gaussian or
Lorentzian filters centered at $\omega$, decribed in Figure~\ref{fig:filters-wavelets-upo}.
Their inverse Fourier transforms are the Gabor and complex Laplace
wavelets, respectively. Both retain the carrier frequency $\omega$ but
replace the slowly decaying Shannon envelope by Gaussian or
exponential temporal localization. Figure~\ref{fig:filters-wavelets-upo} compares these filters and their
time-domain wavelets. Their relation to periodic-orbit shadowing is
developed in Sections~\ref{sec:distlimit} and~\ref{sec:localization}.
The Shannon, Gabor, and Laplace wavelets have different localization
and smoothness properties, but all arise from the same Koopman
functional calculus. We use peak-normalized spectral filters,
$g_\eta(\omega,\omega)=1$, allowing direct comparison of their
resonant responses with the Fourier coefficients of periodic orbits.

\subsection{Koopman Pseudo-eigenfunctions and Predictability}
\label{sec:pseudoeig}
Let $g_\eta(\cdot,\omega)$ be a   spectral filter centered at frequency
$\omega$. To describe the filters in
Figure~\ref{fig:filters-wavelets-upo}c uniformly, let $\eta$ denote their
spectral scale: $\eta=\Delta$ for Shannon, $\eta=\sigma$ for Gabor,
and $\eta=\gamma$ for Laplace. The corresponding filtered observable - or wavelet average -
has the equivalent spectral- and time-domain representations
\be
\phi_{\omega,\eta}
:=
\mathcal P_{g_\eta}f
=
\int_{\mathbb R}
g_\eta(\theta,\omega)\,dE(\theta)f
=
\int_{-\infty}^{\infty}
\psi_\eta(t,\omega)\,\mathcal K^t f\,dt .
\label{FilteredObservable}
\ee
Proposition \ref{prop:filtered-evolution} in Appendix gives the exact evolution
\be
\mathcal K^t\phi_{\omega,\eta}
=
e^{i\omega t}
\int_{\mathbb R}
e^{i(\theta-\omega) t}
g_\eta(\theta,\omega)\,dE(\theta)f .
\label{FilteredEvolution}
\ee
 For small $\eta$, the filter concentrates its spectral weight near
$\omega$, 
so the relative phase factors $e^{i(\theta-\omega)t}$ remain nearly
$1$ over a finite time. Consequently,
$\mathcal K^t\phi_{\omega,\eta}\approx
e^{i\omega t}\phi_{\omega,\eta}$, and we call
$\phi_{\omega,\eta}$ a Koopman pseudo-eigenfunction. Appendix
Proposition~\ref{prop:spectral-filter-pseudoeigenfunction} shows that the
relative $L^2$ error 
\be 
\epsilon=\frac{||\mathcal K^t \phi_{\omega,\eta}-
e^{i\omega t}\phi_{\omega,\eta}||}{||\phi_{\omega,\eta}||}
\ee is bounded by
$|t|\Delta_{\mathrm{eff}}(\omega,\eta;f)$, where
$\Delta_{\mathrm{eff}}$ is the effective spectral width at $\omega$
(see eq. \ref{eq:effective-spectral-width} in the Appendix). The approximation is therefore accurate whenever
$|t|\Delta_{\mathrm{eff}}(\omega,\eta;f)\ll1$. Consequently, for any 
\(\epsilon>0\), 
that prescribed relative error tolerance is achieved whenever $
|t|
\le
\varepsilon/\Delta_{\mathrm{eff}}.
$
It is important to emphasize that this notion of error is
fundamentally different from classical ``butterfly effect" error.  In chaotic
systems, nearby trajectories satisfy
$
\|x(t)-y(t)\|
\sim
e^{\Lambda t},
$
where \(\Lambda\) is the maximal Lyapunov exponent, leading to exponential
growth of trajectory fivergence.  In contrast, the estimate above
concerns the root-mean-square error  in the evolution of the pseudoeigenfunction,  governed  by the amplitude and the spectral
bandwidth.

Appendix Corollary~\ref{cor:narrow-window-scaling} shows that the
width $\Delta_{\mathrm{eff}}$ scales with $\eta$ for the filters considered here, so the guaranteed
coherence window scales as $\eta^{-1}$ under that corollary's assumptions.
This is a relative $L^2$ evolution bound. An appreciable wave packet
associated with a particular orbit additionally requires a nonnegligible
orbit Fourier coefficient and a close passage lasting sufficiently long
relative to the averaging window
(Section~\ref{sec:localization}).

Filtering near zero frequency probes temporary persistence instead of oscillation. The filtered observable
remains approximately unchanged over the coherence interval,
rather than undergoing a coherent oscillation. The same framework
therefore captures temporary stationary patterns as well as oscillatory
ones (Appendix Remark~\ref{rem:zero-frequency-filter}). 

\subsection{Pseudo-eigenfunctions and  Distributional Eigenfunctions}
\label{sec:distlimit}
For an initial condition on an unstable periodic orbit $\Gamma$,
every continuous observable produces a periodic time signal.
Its harmonics, at frequencies $k\Omega_\Gamma$ with
$\Omega_\Gamma=2\pi/T_\Gamma$, correspond to Koopman distributional
eigenfunctions supported on the orbit
(equation~\ref{eq:distfunc})\footnote{We follow \cite{MezicNumerical} in calling these
distributional eigenfunctions. In operator theory, they are called generalized
eigenfunctions following Gel'fand and Shilov
\cite{GelfandShilov}; the qualifier ``distributional'' avoids confusion
with the distinct  notion of generalized eigenfunctions of the Koopman operator, as defined in \cite{MezicFunc}.}.
These objects are phase-weighted measures concentrated on the
periodic trajectory, rather than ordinary state-space functions.

The dual Koopman action propagates these measures according to
\be
(\mathcal K^s)'\Phi_{\Gamma,k}
=e^{ik\Omega_\Gamma s}\Phi_{\Gamma,k}.
\ee
Their evolution therefore changes only their complex phase
(Appendix Lemma~\ref{lem:orbit-supported-functional}).

To connect these objects to wavelet averages, we normalize each
filter to have unit gain at its center frequency. When centered
at a harmonic of the periodic orbit, wavelet averaging converges
to the corresponding Fourier component as the bandwidth tends
to zero. Shannon, Gabor, and Laplace filters all give this same
limit: its amplitude is determined by the orbit Fourier coefficient,
and its phase advances with the periodic motion
(Appendix Proposition~\ref{prop:periodic-orbit-wavelet-limit}).

During a sufficiently long, close passage near a periodic orbit,
a chaotic trajectory produces nearly the same wavelet response as
the orbit itself. The accuracy depends on the closeness of the
passage and on how much weight the filter assigns to observations
outside it. Narrower filters average over longer times and therefore
require longer close passages. The same wavelet weights can also be
applied to the visited states themselves, defining a trajectory
measure. For Gabor and Laplace filters, we prove that this measure
converges to the orbit's eigendistribution as the bandwidth narrows
and the passages become increasingly close and long enough that
the filter weight outside them tends to zero. This means that
every continuous observable yields the corresponding orbit Fourier
coefficient in the limit
(Appendix Corollary~\ref{cor:selected-center-orbit-limit}).

 In the hyperbolic setting described in Appendix
Remark~\ref{rem:generic-finite-resonance}, a nonzero frequency
generically resonates with at most one periodic orbit, apart
from symmetry-related copies. Surprisingly, aperiodic invariant
Cantor sets carrying an oscillatory phase factor can also produce
a resonant response; the suspension example in Appendix
Section~\ref{sec:cantor-suspension-example} illustrates this
additional mechanism.

\subsection{Geometric Interpretation: Localization Near Unstable Periodic Orbits}
\label{sec:localization}

The previous discussion indicates a clear geometric interpretation of the wavelet averaging method
for computing $\phi_{\omega,\eta}$
(\ref{FilteredObservable}).  At each state $x$, the filter analyzes
the trajectory passing through $x$, with that state fixing the
time origin $t=0$. The magnitude $|\phi_{\omega,\eta}(x)|$ therefore
maps the strength of the selected oscillatory component across
state space, rather than along a time-indexed signal.

For a trajectory passing close to a  periodic orbit resonating with the filter frequency $\omega$,
the accuracy of peak-normalized Gabor and Laplace filtering is
controlled by three sources of error: contributions from other
harmonics of the orbit, differences between the measured signal
on the nearby trajectory and on the orbit itself, and contributions
from observations outside the close passage
(Appendix Proposition~\ref{prop:finite-shadowing-wavelet}).
Narrowing the bandwidth suppresses the other harmonics, while
closer passages reduce the difference between the two signals.
Longer passages reduce the contribution from outside the interval.
These requirements are linked: narrower filters average over
longer times and therefore require longer close passages.

When the orbit harmonic has appreciable amplitude and these
errors are small relative to it, the filtered response reveals
the orbit's oscillatory pattern. The estimate also applies as
the averaging center moves through the passage, showing that
the response evolves approximately harmonically at the orbit
frequency.

This explains why finite-bandwidth wavelet averages can highlight
neighborhoods of resonant unstable periodic orbits. Scanning over
initial conditions can reveal these close passages without prior
knowledge of the orbit. The resulting map of oscillatory response
across state space leads to Initial Condition--Frequency Analysis
(ICON-FA).


\subsection{Initial Condition-Frequency Analysis (ICON-FA)}
\label{sec:ICONFA}

Let
$
g_\omega(\theta)=g(\theta,\omega)
$
denote a spectral filter centered at frequency $\omega$, and let
$\psi_\omega=\mathcal F^{-1}g_\omega$ be its time-domain kernel. For
each $\omega$, the filtered observable
$
\mathcal P_{g_\omega}f:M\rightarrow\mathbb C
$
is a function on the attractor. The $\omega$-parametrized family of these functions defines
the initial-condition--frequency representation
\be
\mathcal I_f(x,\omega)
=
(\mathcal P_{g_\omega}f)(x).
\label{ICF}
\ee
For each fixed $\omega$, the restriction of the state-space
function $\mathcal P_{g_\omega}f$ to an orbit is obtained by translating by $\tau$
the corresponding filter kernel along the trajectory signal.  $\mathcal I_f(x,\omega)$ is the basis for initial-condition--frequency analysis - the state-space
analogue of time-frequency analysis \cite{hess1996wavelets} where the time--frequency representation $\tilde y(\omega,\tau)$
identifies the times at which a trajectory signal has a strong response
near a given frequency. Initial-condition--frequency analysis instead
identifies the states on the attractor at which that frequency-localized
response is strong. 

We next illustrate the localization and ICON-FA concepts for the Lorenz system.

\subsection{Lorenz System: Unstable Periodic Orbit Detection and Initial Condition-Frequency Analysis}
\label{sec:lorenz-upo}

To illustrate the relationship between wavelet-based pseudo-eigenfunctions and
unstable periodic orbits (UPOs), we consider the classical Lorenz system
\be
\dot x=\sigma(y-x),\qquad
\dot y=x(\rho-z)-y,\qquad
\dot z=xy-\beta z,
\ee
with the parameters leading to chaotic (mixing) dynamics
\cite{MelbourneandLuzzatto},
\(
\sigma=10,\ \rho=28,\ \beta=8/3 .
\)
A long chaotic trajectory is first generated and used to seed a shooting
algorithm for the computation of unstable periodic orbits. Starting from a near
recurrence with period close to the shortest known orbit, a Newton algorithm
converges to the periodic orbit of period $T_{\min}=1.558652$, in excellent
agreement with the value reported in the literature \cite{Maiochhietal} (see
Appendix).

\begin{figure}[!htbp]
\centering
\begin{minipage}[t]{0.32\textwidth}
  \centering
  \includegraphics[width=\linewidth]{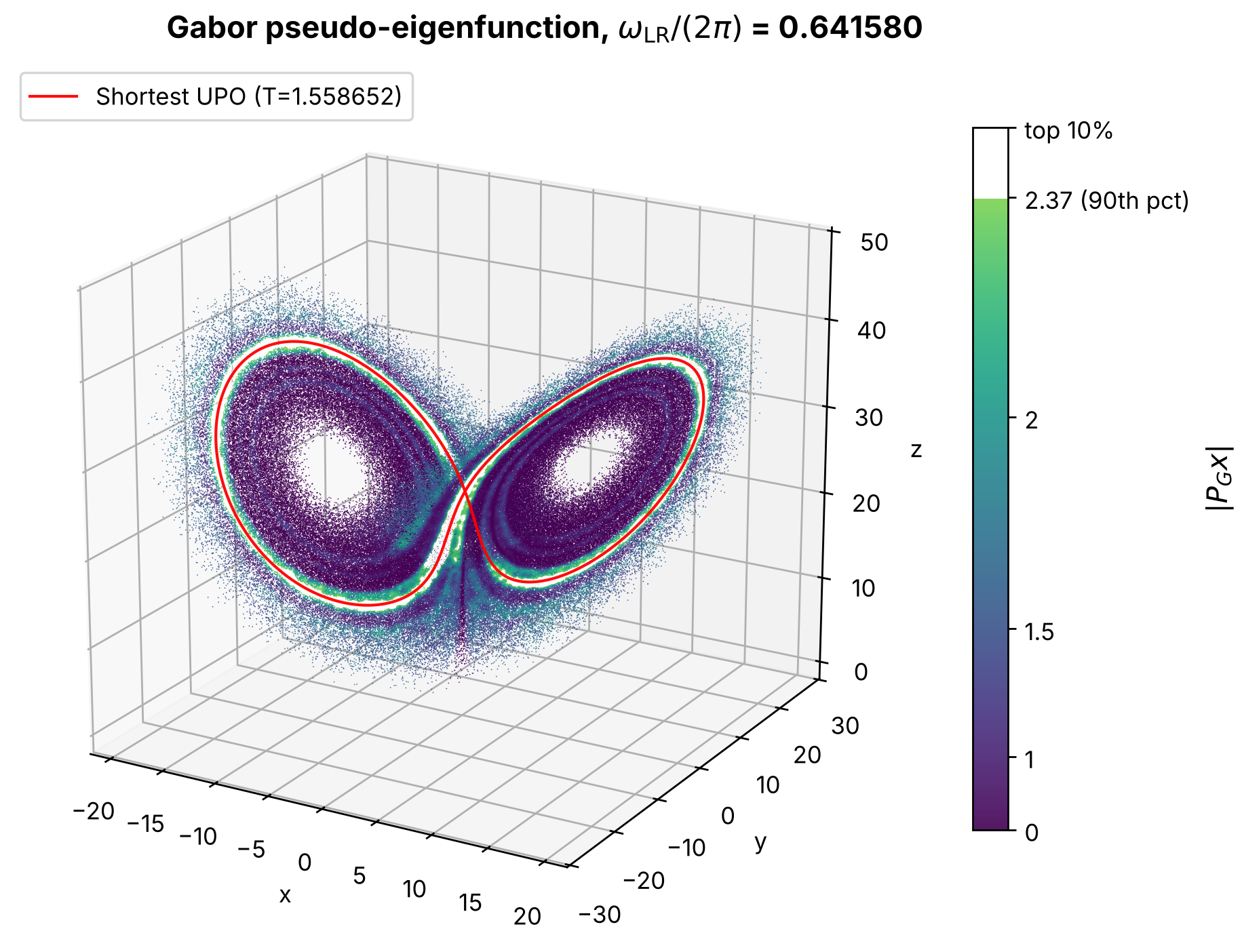}\\[0.25em]
  \small\textbf{(a)} Gabor pseudo-eigenfunction with the $LR$ periodic orbit superposed.
\end{minipage}
\hfill
\begin{minipage}[t]{0.32\textwidth}
  \centering
  \includegraphics[width=\linewidth]{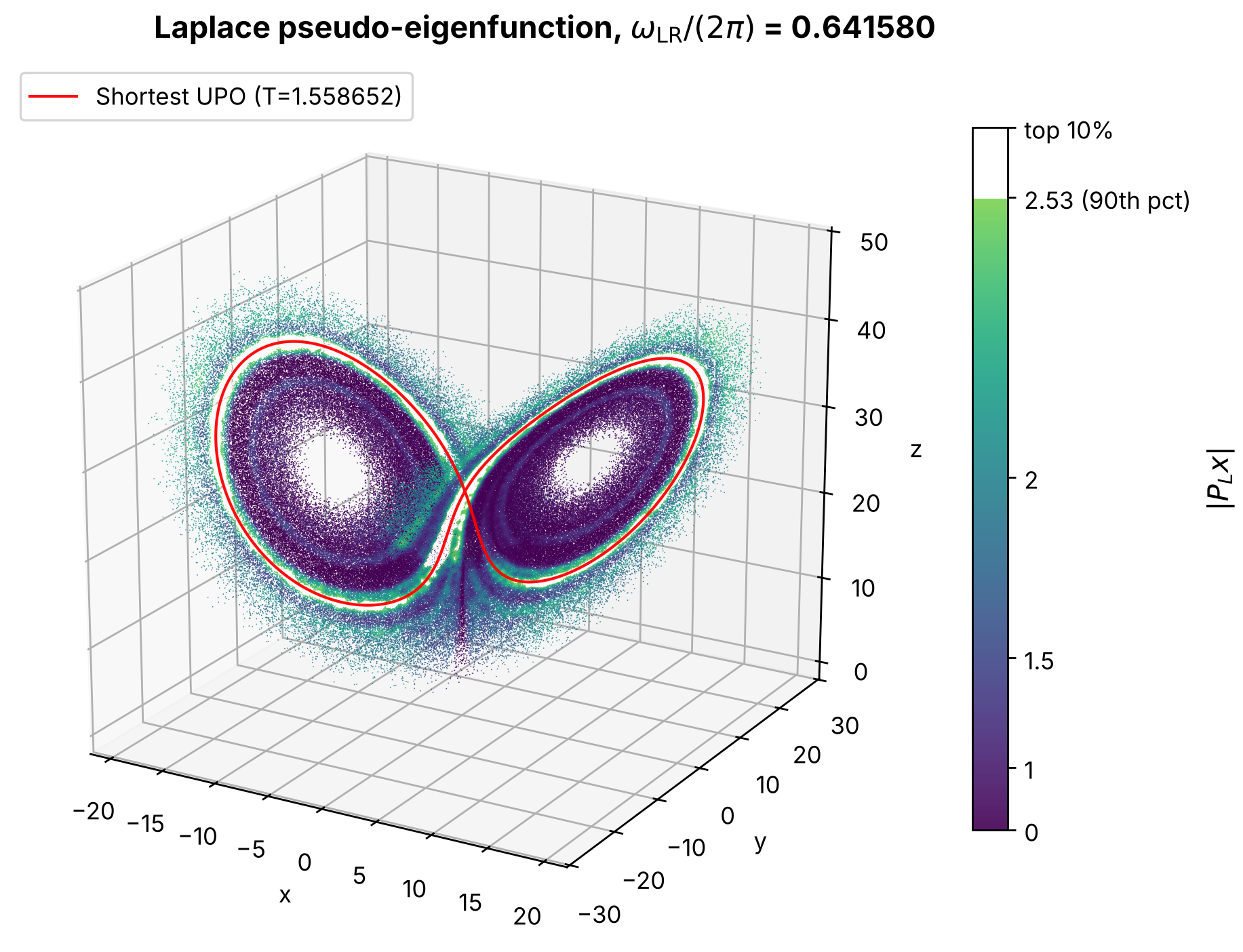}\\[0.25em]
  \small\textbf{(b)} Laplace pseudo-eigenfunction with the $LR$ periodic orbit superposed.
\end{minipage}
\hfill
\begin{minipage}[t]{0.32\textwidth}
  \centering
  \includegraphics[width=\linewidth]{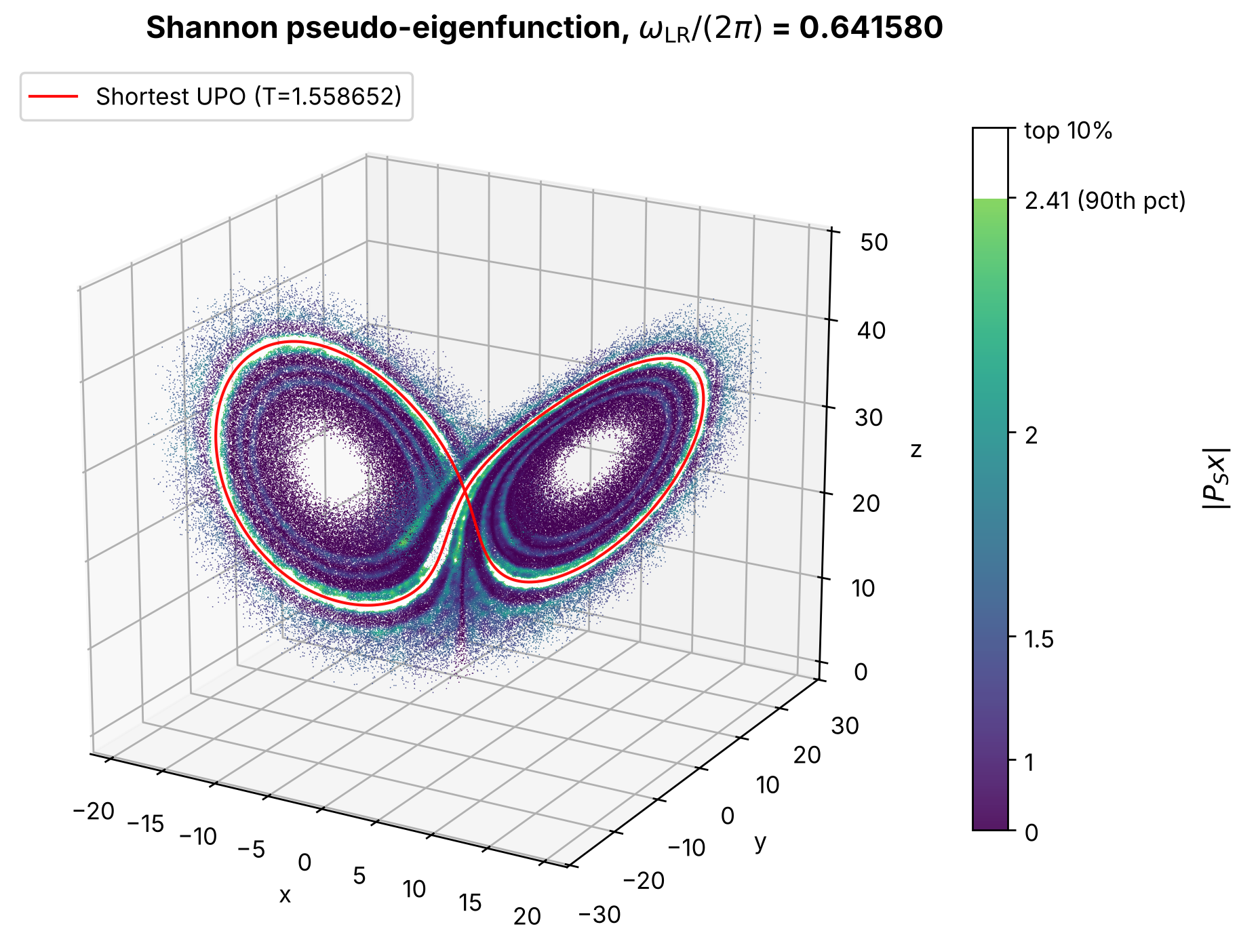}\\[0.25em]
  \small\textbf{(c)} Shannon pseudo-eigenfunction with the $LR$ periodic orbit superposed.
\end{minipage}

\vspace{1em}

\begin{minipage}[t]{0.32\textwidth}
  \centering
  \includegraphics[width=\linewidth]{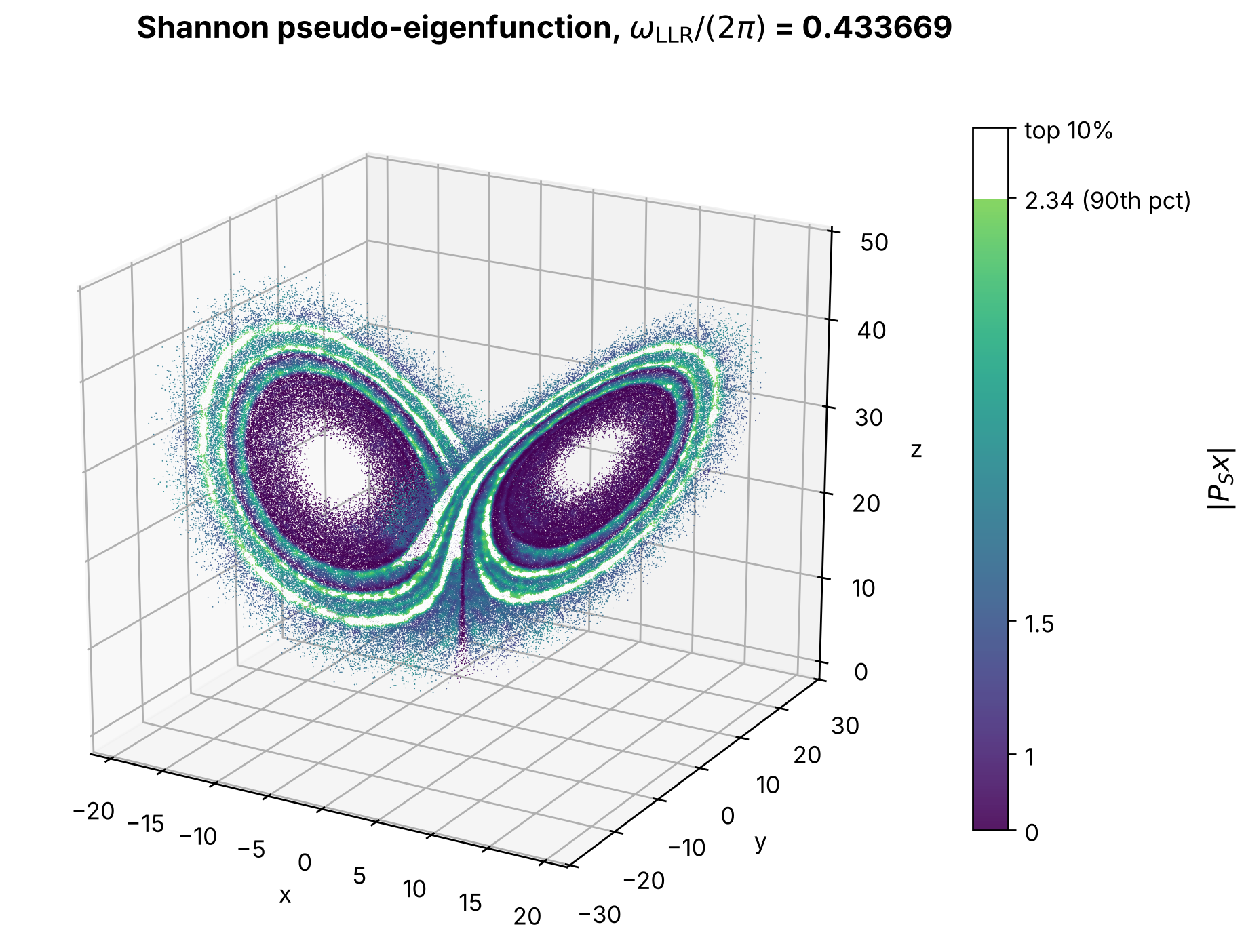}\\[0.25em]
  \small\textbf{(d)} Shannon pseudo-eigenfunction at $\omega_{\rm LLR}$.
\end{minipage}
\hfill
\begin{minipage}[t]{0.32\textwidth}
  \centering
  \includegraphics[width=\linewidth]{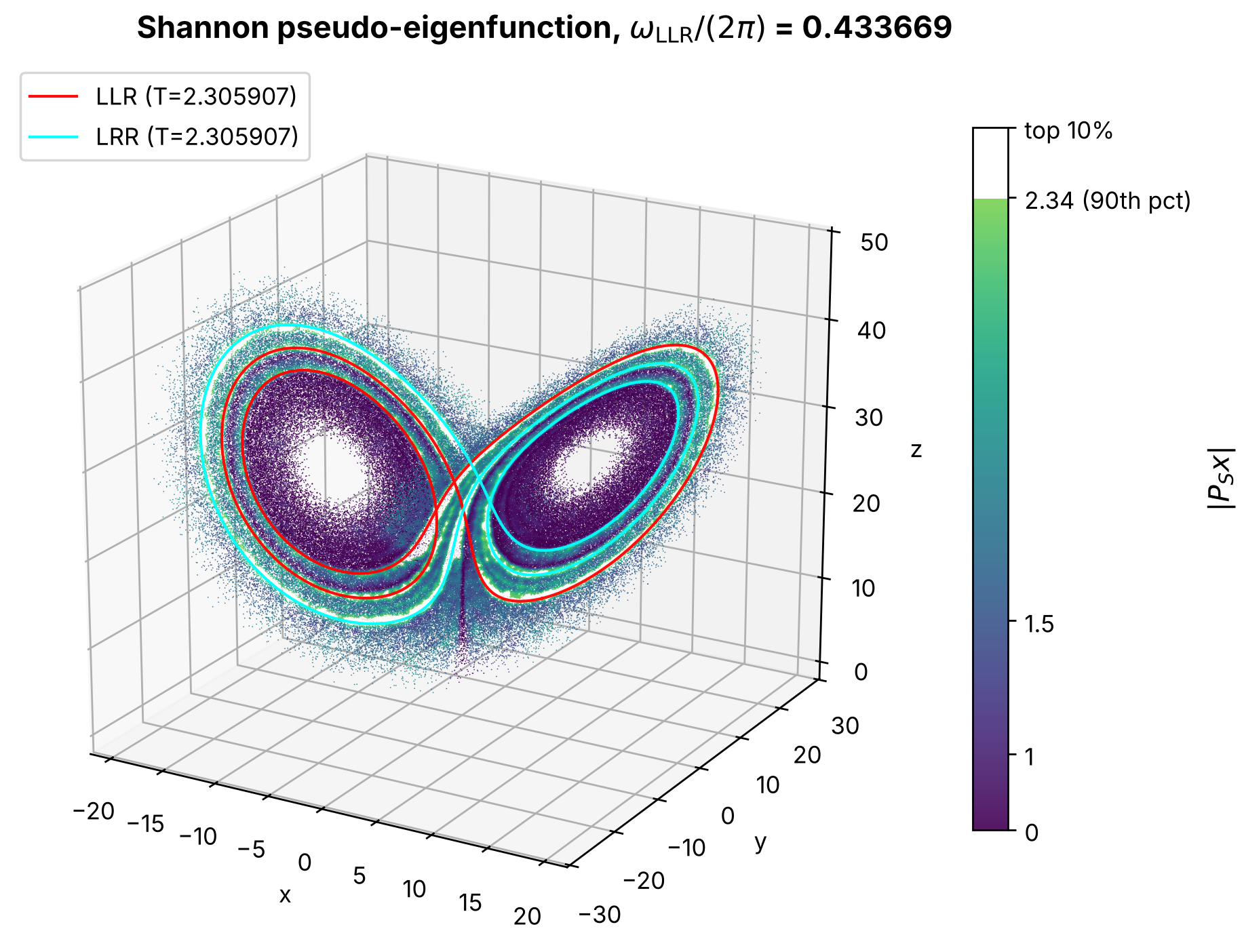}\\[0.25em]
  \small\textbf{(e)} Shannon pseudo-eigenfunction, with ${\rm LLR}$ and ${\rm LRR}$ orbits superposed.
\end{minipage}
\hfill
\begin{minipage}[t]{0.32\textwidth}
  \centering
  \includegraphics[width=\linewidth]{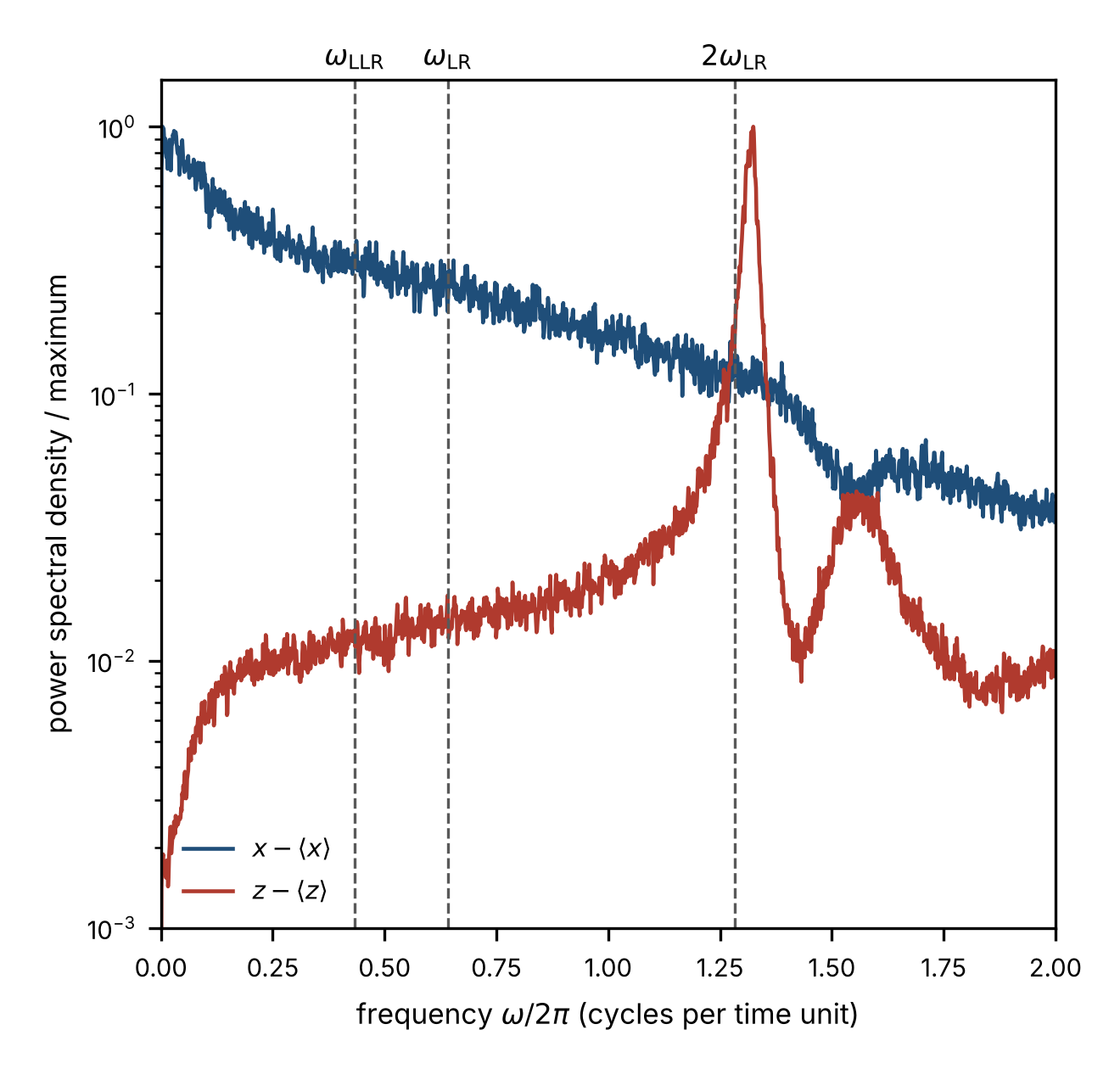}\\[0.25em]
  \small\textbf{(f)} Lorenz attractor power spectra.
\end{minipage}

\caption{\footnotesize Frequency-localized Koopman pseudo-eigenfunctions on the Lorenz
attractor for the observable $f=x-\langle x\rangle$. Each point is an initial
condition taken from a long chaotic trajectory, colored by the magnitude
of the complex filtered coefficient after averaging over the $128$
nearest sampled states. Brighter colors indicate larger values, with
the top decile shown in white; the independently
computed periodic orbits are overlaid. Panels (a)--(c) are computed for spectral filters centered at
$\omega_{\rm LR}=2\pi/T_{\min}$, where
$\omega_{\rm LR}/(2\pi)\approx0.641580$ and
$T_{\min}=1.558652210716$ is the period of the shortest unstable
periodic orbit, and use
respectively a Gaussian filter with its Gabor kernel, a Lorentzian
filter with its two-sided exponential kernel, and an indicator filter
with the complex Shannon kernel. All spectral filters are normalized
to unit peak. The three filters share the half-width at
half-maximum $0.785$ but differ substantially in temporal localization and
decay; their high-amplitude regions follow the same outer portions of the
orbit. Panels (d) and (e) relate to 
$\omega_{\rm LLR}=2\pi/T_p$, with
$\omega_{\rm LLR}/(2\pi)\approx0.433669$ and $T_p=2.305907$: (d) shows the $\mathcal P_g f(x_0)$ pseudo-eigenfunction field alone, in which the ridges are unobscured,
and (e) superposes on it the two symmetry-related orbits $LLR$ (red) and $LRR$ (cyan).
The ridges underlie both, a consequence of the $\mathbb Z_2$ symmetry
$(x,y,z)\mapsto(-x,-y,z)$, which exchanges the orbits while preserving the
 frequency. Panel (f) shows Welch estimates of the power spectral densities of
$x-\langle x\rangle$ and $z-\langle z\rangle$, each normalized to its own maximum, with the resonances at
$\omega_{\rm LLR}$, $\omega_{\rm LR}$ and $2\omega_{\rm LR}$ marked.
 The
spectrum of $x$ carries no feature at either orbit frequency. The spectrum of $z$ has a
pronounced maximum (but not an atom) at $\omega/2\pi\approx1.32$, slightly above
$2\omega_{\rm LR}/2\pi\approx1.28$. All panels are computed by a single script
described in the Appendix.}
\label{fig:lorenz}
\end{figure}

We use the observable $f=x-\langle x\rangle$, the mean being subtracted to
operate on the subspace on which the Koopman operator has purely continuous
spectrum. The shortest orbit has angular frequency
$\omega_{\rm LR}=2\pi/T_{\min}$, corresponding to
$\omega_{\rm LR}/(2\pi)=1/T_{\min}\approx0.641580$. The power
spectrum of $f$ shows no feature there, as
Figure~\ref{fig:lorenz}f shows.
The flow is mixing \cite{MelbourneandLuzzatto} and the Koopman
spectrum on the orthogonal complement of the constant observables is therefore purely
continuous, admitting no atom at $\omega_{\rm LR}$ or anywhere else. Thus,
the localization reported below is not a consequence of point spectrum.

The pseudo-eigenfunction at this frequency is computed by convolution along a
single sampled trajectory of duration $48{,}000$, as in equation (\ref{wav})
truncated to the finite window $|t|\le120$, for each of the
three spectral filters of Section~\ref{sec:spectfil}: the Gaussian filter
with its Gabor kernel, the Lorentzian filter with its Laplace kernel, and
the indicator filter with the complex Shannon kernel.
The spectral filters are normalized to unit peak and share a
half-width at half-maximum of $0.785$ radians per unit time.
Values computed at individual trajectory points are
noisy, because nearby initial conditions separate rapidly. For display, the
complex filtered values are therefore averaged over the $128$ nearest sampled
states before taking their magnitudes (see Appendix)

The results are shown in figures~\ref{fig:lorenz}a--c. In all three the largest values
of the pseudo-eigenfunction occur along the outer portions of the two lobes, closely following the
independently computed periodic orbit. That filters with the same half-width but such different temporal
decay agree indicates that the localization is not an artifact of the choice of
kernel but reflects the Koopman spectral content associated with the orbit.

Figures~\ref{fig:lorenz}d,e repeat the computation at
$\omega_{\rm LLR}=2\pi/T_p$, with
$\omega_{\rm LLR}/(2\pi)\approx0.433669$ and $T_p=2.305907$.
The LLR orbit spins twice around the left lobe followed by once around
the right lobe. Panel (d) shows the pseudo-eigenfunction, where several
distinct high-amplitude ridges are visible; panel (e) superposes
the $LLR$ and $LRR$ orbits on the same field, showing the close match of the position of ridges with the position of the orbits. The $\mathbb Z_2$ symmetry $S(x,y,z)=(-x,-y,z)$ of
the Lorenz equations implies that the pseudo-eigenfunction ridges indicate locations of two UPO's of the same period.

We note that existing studies focus on locating unstable
periodic orbits through Newton correction, symbolic dynamics, or
computer-assisted proofs
\cite{Auerbach1987,Schmelcher1997,Davidchack1999,Barrio2015}; the periodic orbit
itself is the primary computational object. The present approach can construct
frequency-localized Koopman pseudo-eigenfunctions from a long chaotic trajectory
without prior knowledge of an orbit; for the orbit-centered plots here,
the frequencies and overlays were selected as described above.
A method for finding unstable
periodic orbits using Dynamic Mode Decomposition \cite{Schmid,Rowleyetal} was
proposed in \cite{KerswellPage}, but Dynamic Mode Decomposition - when
convergent \cite{korda2018convergence} - finds true eigenvalues and
eigenfunctions, which do not exist in mixing flows such as Lorenz
\cite{MelbourneandLuzzatto}. Nevertheless, their approximate harmonic
structure can provide useful initial guesses for periodic-orbit
computations.
\subsubsection{Initial condition - frequency (ICON-FA) Analysis}
\label{sec:icf}

Initial condition - frequency  analysis resolves spectral content
jointly over initial condition and frequency. For the centered Lorenz
observable $f=x-\langle x\rangle$, we evaluate the filtered observable
$\phi_{\omega,\eta}(x_0)=\mathcal P_{g_\eta}f(x_0)$ and display its
magnitude. Along a trajectory, wavelet filtering gives a
time - frequency representation; ICON-FA instead attaches these coefficients
to states, revealing where particular frequencies are expressed in the
dynamics.

\begin{figure}[!htbp]
\centering
\includegraphics[width=\textwidth]{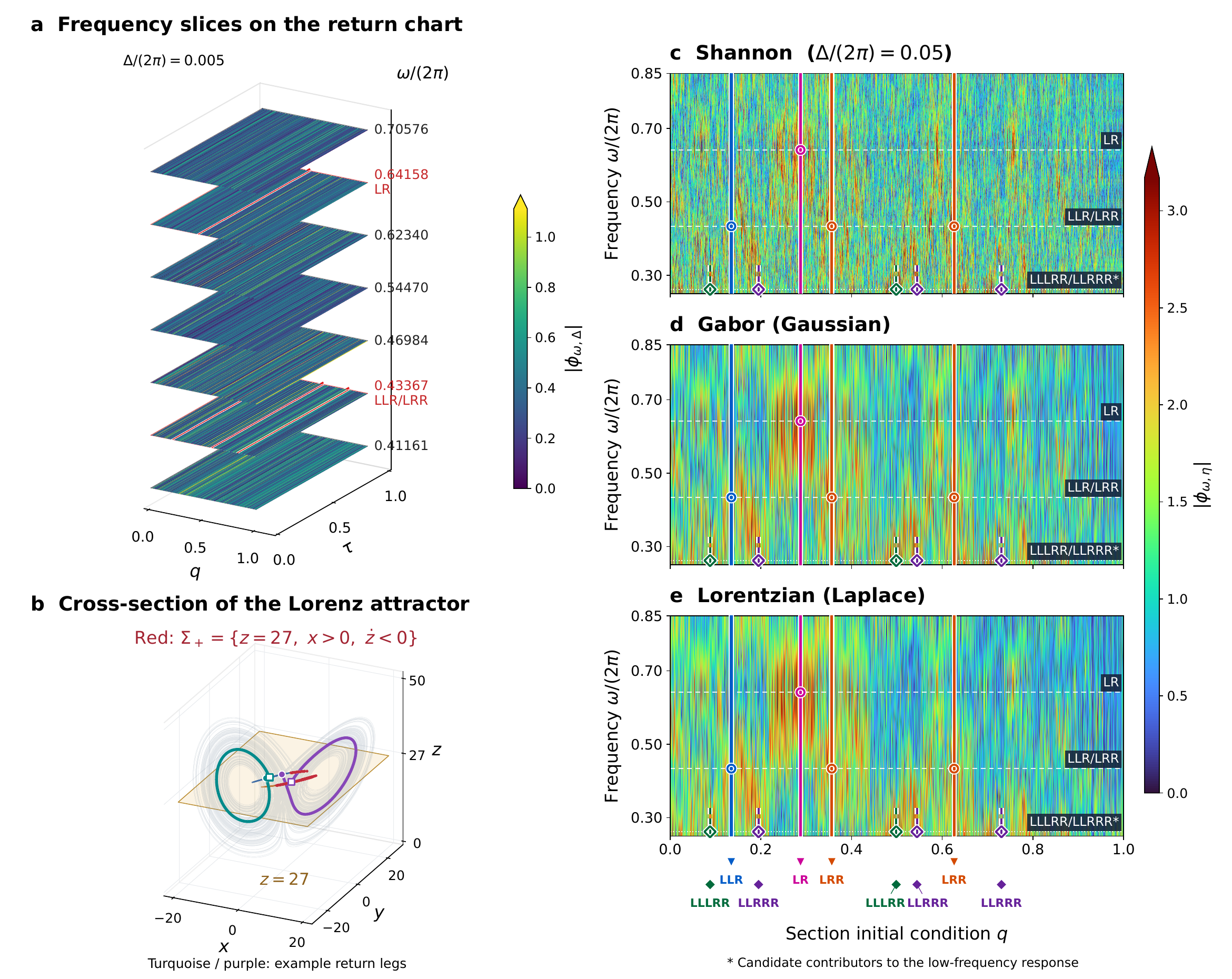}
\caption{\small
Initial condition--frequency analysis of the Lorenz attractor for
$f=x-\langle x\rangle$.
(a) Seven Shannon-filtered slices show $|\phi_{\omega,\Delta}|$ on the
symmetry-reduced return chart $(q,\tau)$, with
$\Delta/(2\pi)=0.005$. Here $q$ labels sampled return segments after
symmetry matching, and $\tau$ is normalized forward flight time.
Slices are ordered by frequency but equally separated for visibility;
vertical spacing is not proportional to frequency. Red fibers mark
LR and LLR/LRR.
(b) The orange plane marks $z=27$. Turquoise and purple curves
illustrate return legs between successive downward crossings; red points
identify the positive-$x$ crossings $\Sigma_+$ used in (c)--(e).
(c)--(e) Shannon, Gabor (Gaussian), and Lorentzian (Laplace) filtering
on this section, for 2,628 initial conditions and 301 frequencies.
Here $q$ labels section points in increasing order of $x$, unlike the
return-segment label in (a). Filters are normalized to unit peak magnitude and equal integrated squared magnitude; their scales are $\Delta/(2\pi)=0.05$,
$\sigma/(2\pi)=0.05642$, and $\gamma/(2\pi)=0.06366$.
Horizontal lines and circles locate the LR and LLR/LRR frequencies
($0.64158$ and $0.43367$) and section intersections. Magenta, blue,
and orange identify LR, LLR, and LRR, respectively. Green and purple
diamonds mark the LLLRR/LLRRR pair at $0.26176$; the asterisk denotes
its  attribution to the low-frequency response. Frequencies are expressed as $\omega/(2\pi)=1/T$,
with filter scales in the same units, consistently with
Figure~\ref{fig:lorenz}. Colors represent filtered magnitude, with
one common scale for (a) and a separate common scale for (c)--(e).}
\label{fig:lorenz-icf}
\label{fig:lorenz-icf-frequency-stack}
\end{figure}

Figure~\ref{fig:lorenz-icf} presents two complementary views of ICON-FA. In panel (a), we present a three-dimensional view in which each shown slice indicates initial frequencies along the attractor that resonate with a selected frequency shown on the vertical axis. Successive downward crossings of $z=27$ divide trajectories into return segments. Each segment is straightened by holding its starting section label fixed and rescaling elapsed time to a phase $\tau\in[0,1]$. The return map connects its upper endpoint to the starting point of the next segment. Symmetry-related portions of the trajectory are then superposed. Their return points are also symmetry-related, so this folding respects the return dynamics. In the numerical chart, $q$ is the reduced section label obtained by ordering sampled departure points within each lobe. The construction and numerical labeling are detailed in Appendix, Section~\ref{sec:icf-analysis} and Figure~\ref{fig:lorenz-return-chart-geometry}.  Each of the seven surfaces shows $|\phi_{\omega,\Delta}|$ at a different frequency $\omega$. The red vertical lines identify the periodic orbits: LR gives one symmetry-reduced line, while the LLR/LRR pair shares three. 

Panels (c)--(e) instead restrict the initial conditions to the single
cross-section $\Sigma_+=\{z=27,\ x>0,\ \dot z<0\}$ shown in panel (b).
Here the horizontal coordinate $q$ labels the section intersections in
increasing order of $x$; it is distinct from the reduced return segment
label in panel (a); frequency
is on the vertical axis. Thus, panel (a) shows where a few selected
frequencies are expressed across the sampled return segments, whereas
panels (c)--(e) show the frequency dependence at each selected section
initial condition. These maps use broader filters than panel (a), with
Shannon half-width $\Delta/(2\pi)=0.05$ rather than $0.005$ and
comparably scaled Gabor and Laplace filters. In both representations,
the computed coefficients are displayed without spatial averaging.

The colored vertical lines in panels (c)--(e) locate periodic-orbit
intersections with the section, while the horizontal lines indicate their
fundamental frequencies; circles mark the corresponding
initial-condition--frequency pairs. Frequencies below are expressed as
$\omega/(2\pi)$, in cycles per Lorenz time. The strongest response in all
three maps occurs near frequency $0.642$ and $q=0.290$, closely matching
LR at frequency $0.64158$ and $q=0.287$ (magenta). Resonant responses also
occur near the common LLR/LRR frequency $0.43367$: LLR intersects this
section at $q=0.135$ (blue), and LRR at $q=0.356$ and $0.626$ (orange).
The enhanced response extends across a range of nearby frequencies,
indicating appreciable spectral content in these UPO-associated regions.

The strong low-frequency regions, around $0.25$--$0.30$, suggest
contributions from longer periodic orbits. The LLLRR/LLRRR pair has
fundamental frequency $0.26176$, marked by diamonds and short vertical
guides. LLLRR intersects the section at $q=0.088$ and $0.499$ (green),
while LLRRR intersects at $q=0.195$, $0.544$, and $0.731$ (purple).
Several of these locations lie near areas of larger response, particularly the
prominent low-frequency region around $q=0.54$. 

\subsection{Pseudo-eigenfunctions as Koopman Wave Packets}
\label{wavepack}
Spectral filtering provides a natural interpretation of
pseudo-eigenfunction evolution  (\ref{FilteredEvolution}) as Koopman ``wave packets" \cite{Colbrooketal2025,bramburger2026spectral}. This representation applies to both compactly supported filters
and filters with spectral tails. 

The factor $e^{i\omega\tau}$ describes the central oscillation,
while the relative phase factors $e^{i(\theta-\omega)\tau}$
describe departures from it. When the nonzero filtered observable
has a small effective spectral width
$\Delta_{\mathrm{eff}}(\omega,\eta;f)$, these relative phases
change slowly, and
$\mathcal K^\tau\phi_{\omega,\eta}\approx
e^{i\omega\tau}\phi_{\omega,\eta}$.
The relative $L^2$ error is bounded by
$|\tau|\Delta_{\mathrm{eff}}$, making this approximation accurate
whenever $|\tau|\Delta_{\mathrm{eff}}\ll1$
(Appendix Proposition~\ref{prop:spectral-filter-pseudoeigenfunction}).
For the filter families and spectral-regularity conditions in
Appendix Corollary~\ref{cor:narrow-window-scaling},
$\Delta_{\mathrm{eff}}$ scales with $\eta$, so the guaranteed
coherence interval grows as $\eta^{-1}$.

The same spectral mechanism governs quantum wave-packet evolution.
For a prepared quantum state $\Psi$ with energies concentrated near
$E_0$ - analogous to a Koopman pseudo-eigenfunction with frequencies
concentrated near $\omega$ - the spectral theorem gives
\cite[Sections~3.1 and~5.1]{TeschlQM}
\be
e^{-iH\tau/\hbar}\Psi
=
e^{-iE_0\tau/\hbar}
\int_{\mathbb R}
e^{-i(\mathcal E-E_0)\tau/\hbar}\,dE_H(\mathcal E)\Psi,
\ee
where $H$ is the Hamiltonian, $E_H$ its spectral measure, and
$\mathcal E$ the energy. Nearby energy components have nearly equal phase factors, allowing the state to evolve approximately by
multiplication with $e^{-iE_0\tau/\hbar}$ over a finite interval
controlled by the energy spread.

A Koopman wave packet replaces a superposition of nearby energies with
a superposition of nearby dynamical frequencies. Since quantum energies
correspond to angular frequencies $\mathcal E/\hbar$, the correspondence
is exact at the level of spectral evolution: both constructions contain
components whose phase factors remain nearly equal over an interval
controlled by their frequency spread.

Equation~(\ref{FilteredEvolution}) also shows that phase coherence alone
is not sufficient for a physically meaningful Koopman wave packet. The
spectral band selected by the filter 
must carry appreciable
spectral weight. Indeed,
$\|\phi_{\omega,\eta}\|^2
=\int_{\mathbb R}|g_\eta(\theta,\omega)|^2\,d\mu_f(\theta)$.
If the spectral measure of $f$ is negligible near $\omega$, then
the pseudoeigenfunction is not contributing much to the evolution.

In the Lorenz example, appreciable frequency-localized amplitudes
follow resonant low-period UPOs. The finite-shadowing estimate in
Appendix Proposition~\ref{prop:finite-shadowing-wavelet} connects this
observed geometry to the orbit Fourier amplitude and the duration
of close passages.
Periodic shadowing is one mechanism for their transient expression;
finite-time shadowing of aperiodic invariant sets carrying an oscillatory
phase factor provides another
(Appendix Section~\ref{rem:aperiodic-phase-carriers}).

In quantum chaos, wave-packet recurrences associated with unstable
periodic orbits generate enhanced spectral weight within particular
energy windows, while scar functions provide energy-localized states
concentrated near those orbits
\cite{Heller1984,TomsovicLefebvre1997,VerginiCarlo2001}.
Here the analogous construction is performed for classical Koopman
evolution, with dynamical frequency replacing quantum energy divided
by $\hbar$.

\subsection{Koopman Wavelet Modes}
\label{sec:KWM}

A Koopman mode describes the spatial pattern associated with an
oscillatory component of a vector of observables $\mathbf f$ - a
velocity field, a temperature field, or a collection of sensor
readings. For point spectrum, projecting $\mathbf f$ onto a
Koopman eigenfunction gives a fixed spatial pattern whose scalar
amplitude evolves by multiplication with $e^{i\omega t}$
\cite{Mezic:2005}\footnote{In that reference, these were called
\emph{shape modes}.}. Spatial structure and temporal oscillation
therefore separate, connecting Koopman modes to familiar concepts
such as normal modes in vibrations.

For continuous spectrum, mode content is distributed across
frequencies and can be described by continuous Koopman mode
densities \cite{MezicENC}. Wavelet filtering selects a frequency
range and produces a pseudo-eigenfunction with approximately
oscillatory evolution over a finite time. Projecting the vector
of observables onto this pseudo-eigenfunction defines a
Koopman wavelet mode: a spatial pattern associated with the
selected transient oscillation:
For a nonzero filtered observable $\phi_{\omega,\eta}$, define
\be
\boldsymbol{\sigma}^{\omega,\eta}
:=
\big\langle
\mathbf f,\widehat\phi_{\omega,\eta}
\big\rangle_{\mathcal H},
\qquad
\widehat\phi_{\omega,\eta}
:=
\frac{\phi_{\omega,\eta}}
{\|\phi_{\omega,\eta}\|_{\mathcal H}},
\ee
with the inner product taken componentwise.
We call $\boldsymbol{\sigma}^{\omega,\eta}$ the
\emph{Koopman wavelet mode} associated with the normalized
pseudo-eigenfunction $\widehat\phi_{\omega,\eta}$.
The mode specifies a spatial pattern, while
$\widehat\phi_{\omega,\eta}$ supplies its state-dependent
amplitude and phase. Their product is the projection of
$\mathbf f$ onto the chosen scalar pseudo-eigenfunction.

Profiles obtained from filters with disjoint spectral supports
are mutually orthogonal. For an orthonormal family, the associated
mode contributions sum to the projection of $\mathbf f$ onto its
span. For nonorthogonal families, reconstruction instead uses
coefficients computed with the corresponding dual family
(Appendix, equation~\eqref{eq:KWM-general-reconstruction}).
Convergence to $\mathbf f$ as the filters narrow follows under the
spectral-coverage condition~\eqref{eq:KWM-spectral-coverage}.
A finite-filter approximation is illustrated next in
Section~\ref{sec:rbc-example}.

 As a trajectory moves through state space regions close to periodic orbits,
the corresponding spatial pattern - the Koopman Wavelet Mode - can emerge, oscillate
coherently, and fade.  This provides the background for the
 \emph{fleeting coherence} phenomena described in section \ref{sect:fleet}.


\subsection{Rayleigh--B\'enard Convection: Koopman Wavelet Modes and Reconstruction}
\label{sec:rbc-example}
The Lorenz system, while great for illustration of nonlinear dynamics concepts,  is a poor approximation to  convection in the chaotic regime. We use data from simulation of  Rayleigh-B\'enard convection described in Appendix to 
illustrate the effectiveness of the concept of Koopman Wavelet Modes in describing such complex fluid flow evolution. 

\begin{figure}[!htbp]
\centering
\includegraphics[width=0.94\textwidth]{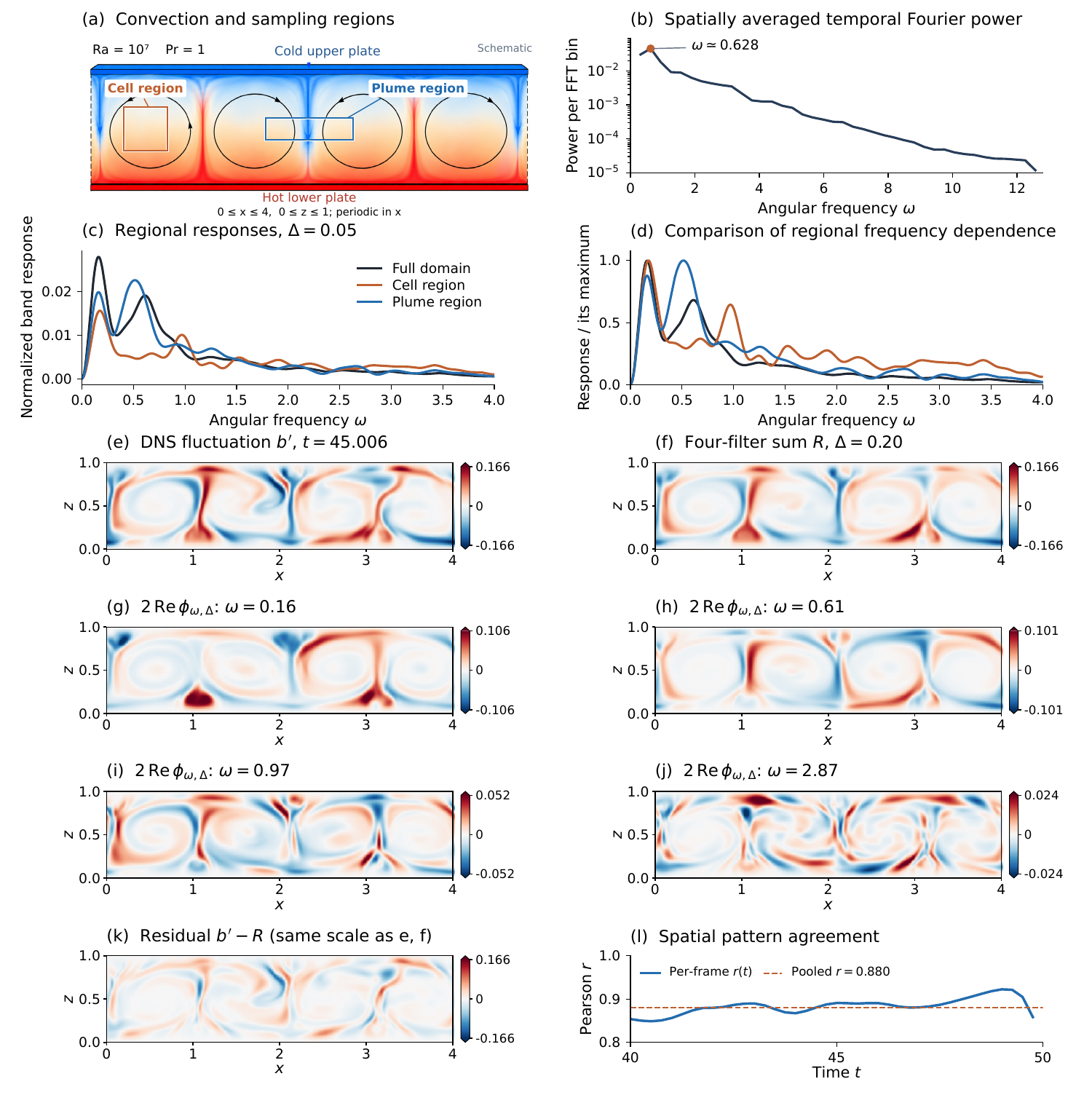}
\caption{\footnotesize{Frequency-filtered structure in Rayleigh--B\'enard convection.
(a) Schematic of convection between hot lower and cold upper plates.
The fixed cell (orange) and plume (blue) sampling regions are used in
both (c) and (d). Circulation arrows and thermal shading are illustrative,
not DNS data. (b) Spatially averaged temporal Fourier power
over $t=30.001$--$49.749$, plotted against angular frequency.
(c,d) Shannon-filtered responses at $t=34.751$, using the record
$t=20.000$--$49.749$ and half-bandwidth $\Delta=0.05$:
(c) spatial mean squared filter magnitude divided by the regional
time-averaged mean-square fluctuation; (d) each response divided by its
maximum over frequency.  (e,f) Simulated buoyancy fluctuation and four-filter sum at
$t=45.006$. (g)--(j) Individual real contributions at the indicated
frequencies, all with $\Delta=0.20$. (k) Residual. 
 (l) Per-frame spatial correlation over approximately
$t=40$--$50$; the dashed line is the pooled correlation. }}
\label{fig:rbc-consolidated}
\end{figure}

Rayleigh--B\'enard convection consists of a fluid layer heated
from below and cooled from above
(Figure~\ref{fig:rbc-consolidated}a).
When the imposed temperature difference exceeds a critical
threshold, buoyancy drives convection rolls and thermal plumes,
with turbulent flow emerging at sufficiently strong forcing.
This canonical system provides a setting for studying coherent
structures and buoyancy-driven transport relevant to atmospheric
and other geophysical flows.

We analyze a two-dimensional simulation at Rayleigh number
$\mathrm{Ra}=10^7$ and Prandtl number $\mathrm{Pr}=1$ from The Well
dataset, generated using Dedalus
\cite{ohana2024well,burns2020dedalus}. The observable is the buoyancy
fluctuation field $b'(x,z,t)$, obtained by subtracting the local temporal
mean.  The global temporal Fourier spectrum is largely featureless, with some concentration at low frequencies,
with its largest resolved peak at angular frequency
$\omega\simeq0.628$ (Figure~\ref{fig:rbc-consolidated}b).
However, the frequency-dependent wavelet analysis distinguishes the two
sampled spatial regions (Figure~\ref{fig:rbc-consolidated}c,d) corresponding to the physical domains containing the main cell circulation and the plume region. We apply the wavelet filter at each sample point in the selected domain and average the squared magnitudes of the resulting coefficients over those points with half-bandwidth
$\Delta=0.05$ and reference time $t=34.751$. The full-domain and cell-region
responses peak near $\omega=0.16$--$0.17$, whereas the plume-region
response peaks near $\omega=0.51$. Relative to its own maximum, the cell
region has stronger secondary response near $\omega=0.97$ and $2.8$
than the plume region. 

To test how much spatial structure is retained by a small set of filters,
we form the four-filter approximation led by the above findings
\be
R(x,z,t)
:=2\,\operatorname{Re}
\sum_{\omega\in\{0.16,\,0.61,\,0.97,\,2.87\}}
\phi_{\omega,0.20}(x,z;t).
\label{eq:rbc-four-filter-sum}
\ee
Panels (e)--(k) compare the simulated fluctuation, this sum, its four
contributions, and the residual at $t\simeq45$. The contributions select
different spatial patterns, and their sum follows prominent features of
the simulated field. Over the displayed interval $t\simeq40$--$50$, the
spatial Pearson correlation varies from $0.849$ to $0.922$. Combining all spatial points and displayed times in a single
correlation calculation (pooling) gives $0.880$ (panel l).  This indicates substantial
pattern agreement.  Record lengths, normalizations, and truncation effects are documented in
Appendix, Section~\ref{sec:rbc-computation}.


\section{Fleeting Coherence Phenomena}
\label{sect:fleet}
Many phenomena in nature are of the ``fleeting coherence" type. They appear at times that are not
predictable in advance, persist or oscillate coherently while they last, and then vanish, only to possibly return after a time interval not predictable with precision.
Blocking events in the atmosphere \cite{WoollingsEtAl}, El Ni\~no and La Ni\~na
episodes \cite{TimmermannEtAl}, the emergence and collapse of a convection cell
\cite{AhlersEtAl}, and a note sounded on a string \cite{FletcherRossing} are all
of this kind. We
call such structures \emph{fleetingly coherent}. They are recurrent, not periodic,  but not pure
noise. 

 If $\phi$ is
a Koopman eigenfunction with an eigenvalue $i\omega$, then
$\phi(S^{t}(x))=e^{i\omega t}\phi(x)$, and consequently
$
|\phi(S^{t}(x))|=|\phi(x)|,
$ for all  t.
As shown in the figure \ref{fig:koopman-schematic-spectra}b this is true even if the trajectory itself is not periodic. 
Thus, the modulus of such an eigenfunction is an invariant of motion, and it can not 
capture intermittent coherence phenomena that we investigate here. For the pseudo-eigenfunction no such invariance holds. The modulus
$|\phi_{\omega,\eta}|$ varies along trajectories. As discussed in Section~\ref{sec:localization} and illustrated in
Section~\ref{sec:lorenz-upo}, a close passage near an unstable periodic
orbit can produce an appreciable $|\phi_{\omega,\eta}|$ when the chosen
frequency matches an orbit harmonic and that harmonic has appreciable
amplitude in the observable. The passage must last sufficiently long
relative to the averaging window. Entry into and departure from such
regions provide a dynamical mechanism for the appearance and decay
of coherent oscillatory patterns, without requiring the response to
vanish everywhere else.
The times of arrival are set by the chaotic dynamics and are, for practical
purposes, random. The part of an intermittently coherent event described by
\be
\underbrace{\mathstrut\boldsymbol{\sigma}^{\omega,\eta}}_{\text{mode}}
\;\cdot\;
\underbrace{\mathstrut\widehat\phi_{\omega,\eta}(x)}_{\text{pseudo-eigenfunction}}
\;\cdot\;
\underbrace{\mathstrut e^{i\omega t}}_{\text{oscillation}}
\ee
has exactly the form of a term in a classical Koopman mode decomposition
$\boldsymbol\sigma^{j}\phi_j(x)e^{i\omega_j t}$.

For a prescribed relative-error tolerance $\delta$, the spectral
estimate guarantees  coherence for
$|t|\leq\delta/\Delta_{\mathrm{eff}}$
(Appendix Remark~\ref{rem:coherence-time}).
The finite-shadowing estimate separately describes approximately
harmonic evolution during an individual close passage.

\subsection{Fleeting coherence in sleep spindles}
\label{sec:sleep-spindles}

Sleep spindles are brief, waxing-and-waning oscillations of brain activity
during non-rapid-eye-movement sleep, typically in the 10--16~Hz range.
They arise through interactions between inhibitory neurons in the thalamic
reticular nucleus and thalamocortical relay neurons, with cortical feedback
shaping their expression, and participate in sleep-dependent memory
consolidation \cite{AndrillonEtAl2011,LatchoumaneEtAl2017}.
Their intermittent appearance makes them a natural physiological example
of fleeting coherence.

We examine three simultaneous EEG leads-frontal, central, and
occipital-from the 30-minute recording labeled excerpt~1 in
the DREAMS Sleep Spindles Database \cite{DevuystDREAMS}.
All times are measured from the beginning of this recording.

\begin{figure}[tp]
\centering
\captionsetup{font=footnotesize}
\includegraphics[width=\textwidth,height=0.59\textheight,keepaspectratio]
{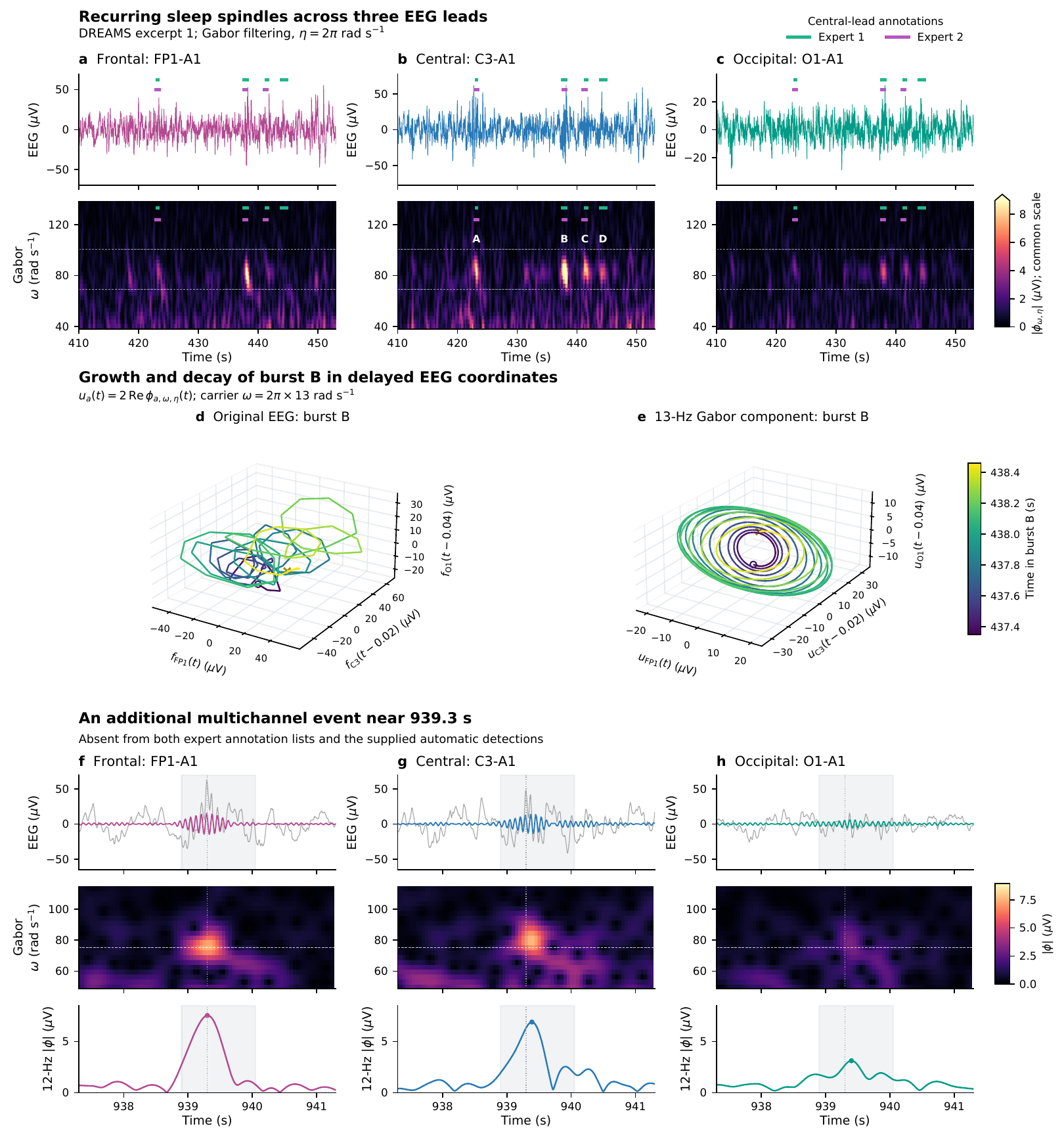}
\caption{
Recurring sleep spindles as multi-lead episodes of fleeting coherence.
(a--c) Frontal (FP1-A1), central (C3-A1), and occipital (O1-A1) EEG
from DREAMS excerpt~1 during 410--453~s. Each column shows the
record-mean-centered EEG above Gabor coefficient
magnitudes $|\phi_{\omega,\eta}|$. The Gaussian filters have unit spectral peak and
nominal scale $\eta=2\pi~\mathrm{rad\,s^{-1}}$; all magnitude maps share
one linear colour scale. Dashed lines delimit 11--16~Hz.
Green and purple bars are two experts' central-channel annotations,
repeated across leads as time references; they are not independent
annotations of each lead. Bursts A--C are marked by both experts and
D by Expert~1 only.
(d,e) Delayed-coordinate trajectories during burst B
(437.35--438.46~s), using
$(f_{\mathrm{FP1}}(t),f_{\mathrm{C3}}(t-0.02),f_{\mathrm{O1}}(t-0.04))$
for the original EEG (d) and the corresponding coordinates of
$u_a(t)=2\operatorname{Re}\phi_{a,\omega,\eta}(t)$ for the Gabor
component at $\omega=2\pi\times13~\mathrm{rad\,s^{-1}}$ (e).
Color indicates time; the circle and cross mark the start and end.
The filtered trajectory expands and contracts; its smooth curve
interpolates the filtered samples for display only. 
(f--h) An additional event near 939.3~s, displayed horizontally for the
same three leads. Each column shows the original EEG (grey) and its
12-Hz Gabor component $2\operatorname{Re}\phi$ (colour), the Gabor
frequency response, and the magnitude at the common carrier
$\omega=2\pi\times12~\mathrm{rad\,s^{-1}}$.
Frontal, central, and occipital magnitudes peak at 939.30, 939.39, and
939.40~s, respectively. Corresponding panels use identical amplitude
scales, without separate normalization of the leads.
Shading marks the interval of enhanced Gabor response.
Neither expert annotated a spindle in this interval. Time is measured in seconds from the beginning of excerpt~1.
Data: DREAMS, University of MONS--TCTS and Universit\'e Libre de
Bruxelles/CHU de Charleroi Sleep Laboratory \cite{DevuystDREAMS}.
}
\label{fig:sleep-spindles-compound}
\end{figure}

Over the interval 410--453~s, Gabor wavelet averaging reveals
four recurring bursts near 13~Hz
($\omega\approx81.7~\mathrm{rad\,s^{-1}}$)
(Figure~\ref{fig:sleep-spindles-compound}a--c).
Bursts A--C are marked by both experts in the supplied
central-channel spindle annotations, whereas burst D is marked
only by Expert~1.

The
geometry of burst B is revealed by time-delay embedding  (Figure~\ref{fig:sleep-spindles-compound}d,e).
The unfiltered EEG traces an irregular path, whereas its 13-Hz Gabor
component forms organized rotations, expanding toward an outer loop
and then contracting as the oscillation subsides. 

The same analysis identifies an additional spindle-like episode near
939.3~s (Figure~\ref{fig:sleep-spindles-compound}f--h).
Its response is concentrated near 12--13~Hz, with strong frontal and
central contributions and a weaker occipital contribution. At a common
12-Hz carrier, the three envelopes peak within 0.10~s of one another.
This episode is absent from both experts' supplied central-channel
annotations and from the automatic detections distributed with DREAMS;
we identified no event-specific report in the previous literature.
It therefore illustrates how the analysis can reveal a coherent
multi-lead candidate beyond the existing reference labels. 

Spatially organized spindle activity and recurring spindle networks
have previously been characterized, including by Dynamic Mode
Decomposition \cite{MullerEtAl2016,BruntonEtAl2016}.
The additional perspective here connects this transient expression
to the amplitude evolution of Koopman wave packets and the
periodic-orbit shadowing mechanism developed in this work. Within that
framework, the observed growth, decay, and recurrence are consistent
with approaches to, and departures from, periodic-orbit neighborhoods.
Previous thalamocortical models predict chaotic dynamics associated with
sleep transitions and spindle activity
\cite{PaulEtAl2016Chaos,ForoutanniaEtAl2021Chaos}.
In particular, Foroutannia et al. explicitly illustrate chaotic-attractor
dynamics in a spindle-generating thalamocortical model
\cite{ForoutanniaEtAl2021Chaos}.
Our observation of recurrent, transiently coherent spindle patterns
provides empirical motivation for the hypothesis that these episodes
reflect passages near unstable periodic orbits.
The model evidence and its relationship to this interpretation are
discussed in Appendix Section~\ref{sec:spindle-chaos-literature}.

To quantify detection beyond these illustrative episodes, we compared
KoopmanWaveletGabor with fifteen released comparator implementations on
30 NapEEG recordings from 17 participants \cite{MeiEtAl2018NapEEG}.
The algorithm selects events using three requirements. First, the
11--16~Hz Gabor pseudoeigenfunction amplitude must exceed an amplitude threshold for
0.5--3~s and reach a prescribed peak height. Second, the filtered
signal must exhibit approximately uniform harmonic evolution of the pseudoeigenfunction over a
0.5-s window centered on the amplitude peak, measured by the
phase-coherence score $R>0.90$. Third, a spectral peak in the
unfiltered EEG within 11--16~Hz must exceed the estimated spectral
background by at least 6~dB---approximately fourfold in power---for
at least 0.5~s within the event. Complete thresholds and procedures
are given in Appendix Section~\ref{sec:napeeg-benchmark}.

For evaluation, detections were matched one-to-one to the reference
intervals associated with expert annotations. A match required
intersection over union (IoU) of at least 0.2: the overlapping
duration had to be at least 20\% of the total duration covered by
either interval. Under this common scoring rule, KoopmanWaveletGabor
achieved F1 $=0.514$, sensitivity $57.4\%$, and precision $46.6\%$
(Figure~\ref{fig:koopman-schematic-spectra}i).
This was the highest observed pooled F1: M\"olle and Concordia each
achieved $0.473$, and the pretrained SUMOv2 and SUMO networks
achieved $0.403$ and $0.350$, respectively
\cite{WonambiSoftware,GriegerEtAl2026SUMOv2,KaulenEtAl2022SUMO}.

Thus a small set of explicit detection criteria, without learned
weights, is competitive with this broad range of implementations
and exceeds both neural networks under the primary scoring rule.
 The annotation convention,
complete settings, and alternative scoring checks are reported in
Appendix Section~\ref{sec:napeeg-benchmark}.

\section{Discussion and Conclusions}

We introduced a mathematical framework - connecting operator-theoretic functional calculus, wavelet
filtering, and the state-space geometry of unstable periodic orbits in chaotic dynamics - for analyzing  fleeting coherence, and a method
for detecting it directly from data. Koopman Wavelet Modes
represent structures that remain coherent in space and time over finite
intervals but appear and disappear intermittently in chaotic dynamics. They
arise from frequency-localized pseudo-eigenfunctions, providing a
classical counterpart for the quantum mechanical notion of wave packets.
Finite-shadowing estimates connect one mechanism for their transient
expression to resonant unstable periodic orbits, while aperiodic
invariant sets carrying an oscillatory phase can also contribute.
We  demonstrated their detection in low-dimensional
 chaotic dynamics, and high-dimensional examples of  fluid convection and neurophysiology.

The method does not require approximation or diagonalization of the Koopman
operator. A single fast transform per trajectory provides access to the full
spectral range through frequency-domain filtering, requiring
$\mathcal{O}(N\log N)$ operations per initial condition and no matrix
construction. Broad spectral searches are therefore feasible using standard
computing resources, in contrast with modern machine learning methodologies.

More generally, spectral filtering provides a framework for studying
dynamical systems with mixtures of point, absolutely continuous, and singular
continuous spectra. Important next steps include generalization to systems with transient dynamics,  quantifying robustness to
finite, noisy, and sparsely sampled data and determining how localization
depends on filter bandwidth and trajectory length. 
\section*{Acknowledgments}\addcontentsline{toc}{section}{Acknowledgments}\textbf{Funding:}  This material is partially based upon work supported by the Air Force Office of Scientific Research under award number FA9550-22-1-0531, Army Research Office award W911NF-26-1-A290  and DARPA agreement number
HR00112590152. This research was, in part, funded by the U.S. Government. The views and conclusions contained in this document are those of the author and should not be interpreted as representing the official policies, either
expressed or implied, of the U.S. Government.

 ChatGPT - an Open AI product - and Claude - an Anthropic product - were used during this research. However, all ideas presented are author's own. ChatGPT assisted in background research, derivation of formulas and theorem proofs, creation of figures, writing, and code production. Claude assisted in checking derivations and numerical results, reviewing the materials, and writing and running the code that produced Figure~\ref{fig:lorenz}. 
 
 The author thanks Marie Farge for introducing him to wavelets many years ago at the Cambridge Universities' Isaac Newton Institute, and inviting him to a conference at Luminy, where Yves Meyer and others gave beautiful lectures on the subject.
 
 \noindent \textbf{Author contributions:}
I.M. conceived the study, developed the theoretical framework,
designed the numerical analyses, interpreted the results,
and wrote the manuscript.

\noindent \textbf{Competing interests:}
The author declares no competing interests.

\noindent \textbf{Data, code, and materials availability:}
The source datasets are publicly available from The Well
\cite{ohana2024well}, the DREAMS Sleep Spindles Database
\cite{DevuystDREAMS}, and NapEEG \cite{MeiEtAl2018NapEEG}. Analysis code and numerical data underlying
the figures
are available from the  author on request.

\nocite{guckenheimer2013nonlinear,Poincare1890,Kolmogorov,Koopman:1931,Mezic:2005,Mezic:AMS,MezicBanaszuk,Conway1990,Rudin1991,kordaputinarmezic,ColbrookMezicStepanenko,giannakis,Colbrooketal2025,mezic:2004,MauroyandMezic:2013,Susukietal,Koopmanautomotivereview,Koopmancontrolreview,Mallat,Sparrow1982,AbdenurAvilaBochi2004}

\nocite{Boyland1993,CreutzPavlov2023}
\nocite{MeiEtAl2017Spindles,VallatWalker2021YASA,YASASpindlesDocumentation,SUMOv2Software,ParekhEtAl2015DETOKS}
\nocite{Postnova2019SleepModels,ScibiliaFortuna2026Hyperchaos}
\bibliographystyle{unsrt}
\bibliography{main-references,supplementary-references,new-references}

\clearpage
\appendix
\setcounter{equation}{0}
\setcounter{figure}{0}
\setcounter{table}{0}
\renewcommand{\theequation}{A\arabic{equation}}
\renewcommand{\thefigure}{A\arabic{figure}}
\renewcommand{\thetable}{A\arabic{table}}
\renewcommand{\theHequation}{appendix.\arabic{equation}}
\renewcommand{\theHfigure}{appendix.\arabic{figure}}
\renewcommand{\theHtable}{appendix.\arabic{table}}
\captionsetup{font=footnotesize,labelfont=bf}
\makeatletter
\def\arxivsectionprefix{Appendix\ }
\def\@seccntformat#1{%
  \csname arxiv#1prefix\endcsname\csname the#1\endcsname\quad}
\makeatother

\section*{Appendices}
\addcontentsline{toc}{section}{Appendices}
Appendix Text\\
Figs. A1--A2\\
Table A1\\

\section{Introduction}
\label{sec:supp-introduction}
Dynamical systems theory brings together geometric and
measure-theoretic approaches
\cite{guckenheimer2013nonlinear,Petersen}.
Poincar\'e's study of trajectories and integral invariants
provided an early connection between the geometry of motion
and properties of observables in systems with preservation of phase-space volume \cite{Poincare1890}.
 This tradition continued in Kolmogorov's address \cite{Kolmogorov}. Today, Koopman operator theory \cite{Koopman:1931} provides the framework for a powerful link between the two \cite{Mezic:2005,Mezic:AMS}.  Koopman operator is a linear operator that contains all the nonlinear features of the underlying dynamical system. Its linearity leads immediately to the analysis of the underlying spectrum. This is confounded by the fact that the operator itself acts on an infinite dimensional space of  observables - in physical terms, measurements on the underlying system. The finite linear operators - that can be represented as matrices - feature a finite number of eigenvalues and the associated eigenvectors. In a physical problem, these objects are typically important - for example eigenvectors of linear oscillations are the so-called normal modes, that represent key collective motions of the system. In the context of nonlinear systems it was discovered that the so-called Koopman modes \cite{Mezic:2005} play a similar role. These are related to the eigenvalues of the Koopman operator, and typically have physical significance. For example, for a classical mechanical system with no friction and no time dependence, energy itself is an eigenfunction of the Koopman operator. So are linear momentum and angular momentum in the case when no external forces act on the system. But an infinite-dimensional operator does not even have to possess eigenvalues. It can have what is called continuous spectrum, that generalizes the notion of eigenvalues. The question arises: are there objects in the continuous spectrum of the Koopman operator that have physical significance? A sequence of recent papers \cite{kordaputinarmezic,giannakis,Colbrooketal2025,bramburger2026spectral} provide methods to compute pseudoeigenfunctions associated with continuous spectrum from data, but none make the clear connection of specific physical phenomena (here called fleeting coherence), functional calculus of the Koopman operator, and  unstable periodic orbits in chaotic dynamics that we develop here.

 Fourier averages provide a constructive method for extracting Koopman eigenfunctions associated with the point spectrum without approximating the operator itself \cite{MezicBanaszuk}. However, they vanish identically on the continuous spectral subspace and therefore do not extend naturally to systems possessing continuous spectra. We show that the appropriate setting for such an extension is the functional calculus of the Koopman operator. In this framework, Fourier averages select individual spectral atoms, whereas wavelet time-averaging uses frequency-localized spectral multipliers. 
 
 The classical program of Meyer and collaborators \cite{Meyer1,MeyerCoifman}
establishes wavelets as a tool of harmonic analysis on $\mathbb R^{n}$, and shows
in particular that Calder\'on--Zygmund and pseudodifferential operators are
almost diagonal in a wavelet basis. Here we are interested in a specific
operator, the Koopman operator, and in the elements of wavelet-based harmonic
analysis that enable its spectral analysis - with the wavelet generated by the
operator itself rather than chosen in advance.  

The Appendix is organized into six sections.
Following this introduction, Section~\ref{sec:supp-functional-calculus}
develops the functional calculus, spectral filters, and
distributional eigenfunctions. For practical applications,
Sections~\ref{sec:supp-time-convolution}--\ref{sec:kernel}
provide the formulas for filtering trajectory data, while
Section~\ref{sec:supp-pseudoeig} relates effective spectral width
to the duration of approximate coherent evolution.
Section~\ref{sec:supp-convergence} establishes the connection
between finite passages near periodic orbits and orbit-supported
eigendistributions, and illustrates resonant responses on an
aperiodic invariant set.
Section~\ref{sec:supp-KWM} develops Koopman Wavelet Modes and
reconstruction, connecting scalar filtered observables to spatial
patterns. Section~\ref{sec:supp-examples} provides the computational
procedures, data preparation, and numerical checks for the Lorenz
system, Rayleigh--B\'enard convection, and sleep-spindle recordings,
including initial condition--frequency analysis, regional responses,
multi-lead comparisons, and a spindle-detection benchmark against
classical detectors and two pretrained neural networks. Together with the filtering formulas
and coherence bounds, these examples provide the principal guidance
for applying the method to new data.
Section~\ref{sec:supp-discussion} concludes with a discussion of
the results and computational cost.

\section[Functional calculus, spectral filtering and eigendistributions]
{Functional calculus, spectral filtering\protect\\and eigendistributions}
\label{sec:supp-functional-calculus}
\subsection{Setting}
We assume that the dynamical evolution is generated by a continuous
invertible flow
\be
S^t:M\rightarrow M,\qquad t\in\mathbb R,
\ee
where $M\subset\mathbb R^n$ is a compact attractor. Restricting
the dynamics to $M$ excludes off-attractor transients. We assume
that $S^t$ preserves a Borel probability measure $\mu$, so that
the observation process is stationary when the initial condition
is distributed according to $\mu$. We take $\mu$ to be a physical
invariant measure: time averages of continuous observables converge
to their $\mu$-averages for a set of initial conditions of positive
Lebesgue measure in the ambient state space \cite{young2002srb}.
We further assume that $\mu$ is ergodic. For $\mu$-almost every
initial condition, a single long trajectory then recovers the
ensemble averages and correlation functions of the selected
observables, and hence their spectral measures.

The Koopman group acts on the complex Hilbert space
$\mathcal H=L^2(M,\mu)$ by composition,
$\mathcal K^t f=f\circ S^t$. Invariance of $\mu$ makes each
$\mathcal K^t$ an isometry, and invertibility of $S^t$ makes it
unitary. Continuity of the flow on compact $M$ gives strong
continuity first on $C^0(M)$ and then, by density and unitarity,
on $\mathcal H$. The spectral theorem \cite[Ch.~IX]{Conway1990,Rudin1991}
therefore gives
$\mathcal K^t=e^{itA}$ with $A$ self-adjoint and a unique
projection-valued measure $E$ on $\mathbb R$ such that

\be
\mathcal{K}^t
=
\int_{\mathbb R}
e^{i\theta t}\,
dE(\theta).
\ee
Following the continuous-time convention used for linear systems,
we call $i\omega_j$ the \emph{Koopman eigenvalues} of the group
$\{\mathcal K^t\}$. They are the eigenvalues of its infinitesimal
generator $iA$: if $A\phi_j=\omega_j\phi_j$, then
\[
\mathcal K^t\phi_j=e^{i\omega_j t}\phi_j.
\]
Thus $i\omega_j$ specifies the exponential rate, whereas
$e^{i\omega_j t}$ is the eigenvalue of the evolution operator
at a fixed time $t$.

The Koopman mode decomposition \cite{Mezic:2005} separates the
point and continuous spectral contributions:
\be
\mathcal{K}^t=\mathcal{K}^t_p+\mathcal{K}^t_c
\ee
For $f\in\mathcal H$, choose normalized eigenfunctions $\phi_j$
spanning the point spectral subspace. Ergodicity makes each
eigenfrequency simple, and
\be
\mathcal{K}^t_p f=\sum_{j} e^{i\omega_j t} \phi_j P_j(f)
\ee
where the family is finite or countably infinite and the series
converges in $\mathcal H$. Here
$P_j(f):=\langle f,\phi_j\rangle_{\mathcal H}$ is the $j$th
Koopman mode coefficient, while
$\phi_jP_j(f)=E(\{\omega_j\})f$ is the corresponding eigenspace
projection. Writing $f_c$ for the component of $f$ orthogonal
to the point spectral subspace, the continuous contribution is
\be
\mathcal K^t_c f
=\int_{\mathbb R}e^{i\theta t}\,dE(\theta)f_c.
\ee
The scalar spectral measure of $f_c$ has no atoms. Throughout,
$\theta$ denotes the continuous spectral variable on $\mathbb R$,
and $\omega$ denotes a selected angular frequency.

For an initial condition $x_\Gamma$ lying on an unstable periodic orbit
$\Gamma$ of period $T$, the restriction of every continuous observable to the
trajectory is $T$-periodic. The corresponding Koopman spectral objects
are distributional eigenfunctions\footnote{We follow \cite{MezicNumerical} in calling these
distributional eigenfunctions. In operator theory, they are generalized
eigenfunctions in the sense of Gelfand and Shilov
\cite{GelfandShilov}; the qualifier ``distributional'' avoids confusion
with the distinct Koopman notion of generalized eigenfunctions \cite{MezicFunc}.}  supported on $\Gamma$. Indeed, writing $\Omega=2\pi/T$, the $k$th orbit-supported
eigenfunction is
\be
\left\langle f,\Phi_{\Gamma,k}\right\rangle
:=
\frac{1}{T}\int_0^T
e^{-ik\Omega t}f\!\left(S^t(x_\Gamma)\right)\,dt,
\ee
or, equivalently,
\be
\Phi_{\Gamma,k}
=
\frac{1}{T}\int_0^T
e^{-ik\Omega t}\,
\delta_{S^t(x_\Gamma)}\,dt.
\label{eq:distfunc}
\ee
It satisfies
\be
(\mathcal K^t)^{'} \Phi_{\Gamma,k}
=
e^{ik\Omega t}\Phi_{\Gamma,k}, t\in \R.
\label{eq:dualEF}
\ee
where $(\mathcal K^t)^{'}$ denotes the dual, or transpose, action of
the Koopman operator on distributions, as defined in
Section~\ref{sec:SupPseudoGen}.

Recent work has produced rigorous computational methodologies for the spectrum - both point and continuous \cite{kordaputinarmezic,ColbrookMezicStepanenko,giannakis,Colbrooketal2025}.
Once the point spectrum is known,
Fourier averages \cite{MezicBanaszuk, MauroyandMezic} provide a constructive method for extracting Koopman eigenfunctions associated with the point spectrum without approximating the operator itself \cite{mezic:2004,MauroyandMezic:2013} :
\be
\phi_\omega(x_0)
=
\lim_{T\rightarrow\infty}
\frac1T
\int_0^T
e^{-i\omega t}
\mathcal{K}^t f(x_0)\,dt.
\label{eigen}
\ee
When the frequency $\omega$ corresponds to a
Koopman eigenfrequency, the averaging procedure recovers the associated
spectral component, which is a nonzero eigenfunction whenever that
component is nonzero. The Koopman modes are obtained as projections of vectors of observables on Koopman eigenfunctions \cite{MezicENC},
and have shown to be of large practical interest \cite{Rowleyetal,Susukietal,Koopmanautomotivereview,Koopmancontrolreview}. 

The Wiener-Wintner theorem
for pointwise convergence \cite{mezic:2004}, proves the limit in (\ref{eigen}) exists for almost every $x_0$ for all $\omega$. It satisfies
\be
\phi_\omega
=
E(\{\omega\})f,
\label{FourProj}
\ee
where $E$ denotes the projection-valued spectral measure of the Koopman
generator. Thus Fourier averages recover the component of $f$ associated with the
atom of the spectral measure at frequency $\omega$. For observables supported entirely on the continuous spectral subspace,
$
E(\{\omega\})f=0
$
for every frequency $\omega$, and consequently every Fourier average
vanishes \cite{MezicENC}. This explains why Fourier averages recover Koopman eigenfunctions on the
point spectrum but provide no information about the continuous spectrum.

\subsection{Functional calculus and spectral filtering }
The vanishing of Fourier averages on the continuous
spectral component, as in equation~\eqref{FourProj},
motivates replacing projections onto individual spectral
atoms by localized integrals of the spectral measure. The natural framework for this extension is the Borel functional
calculus.  A bounded Borel function is a bounded complex-valued function
\be
g:\mathbb S^1\rightarrow\mathbb C
\ee
that is measurable with respect to the Borel $\sigma$-algebra on
$\mathbb S^1$.
If
\be
U
=
\int_{\mathbb S^1}
z\,dE_U(z)
\ee
-where $z=e^{i\theta}$ -is the spectral representation of a unitary operator, then the Borel
functional calculus defines
\be
g(U)
=
\int_{\mathbb S^1}
g(z)\,dE_U(z),
\label{eq:func}
\ee
where \(E\) is the projection-valued spectral measure of \(U\)
\cite{Conway1990,Rudin1991}. In particular, if
\(g=\chi_S\) is the indicator function of a Borel set
\(S\subset\mathbb S^1\), then
$g(U)=E(S),
$
the spectral projection onto \(S\).

For the strongly continuous unitary Koopman group $(\mathcal K^t)_{t\in\mathbb R}$,
with the self-adjoint generator $A$ such that $\mathcal K^t=e^{iA t}$,
the spectral representation is
\be
\mathcal K^t
=
\int_{\mathbb R}e^{i\theta t}\,dE(\theta),
\label{eq:koop}
\ee
where $E$ is the common, time-independent spectral measure
of the group and the generator $A$. 
The self-adjoint operator $A$
has spectral representation given by
\be
A=\int_{\mathbb R}\theta\,dE(\theta).
\ee
More precisely,
\be
Af=\int_{\mathbb R}\theta\,dE(\theta)f,
\qquad f\in\mathcal D(A),
\ee
where
\be
\mathcal D(A)
=
\left\{
f\in\mathcal H:
\int_{\mathbb R}\theta^2\,d\mu_f(\theta)<\infty
\right\},
\qquad
\mu_f(B):=\langle E(B)f,f\rangle_{\mathcal H}.
\ee

The formula (\ref{eq:koop}) expresses time evolution by
multiplying the spectral contribution at frequency $\theta$
by $e^{i\theta t}$.
The functional calculus uses the same spectral decomposition
but allows this factor to be replaced by any bounded Borel
function $g:\mathbb R\rightarrow\mathbb C$:
\be
\mathcal P_g:=g(A)
=
\int_{\mathbb R}g(\theta)\,dE(\theta).
\ee
The family $g_t(\theta)=e^{i\theta t}$ gives
$g_t(A)=\mathcal K^t$, whereas a fixed frequency-localized
$g$ defines the spectral filtering operator $\mathcal P_g$.  
Using the spectral measure $E$ we can define a spectral filtering operation.  For every bounded Borel function
\(g:\mathbb R\to\mathbb C\), define
\be
\mathcal P_g
=
\int_{\mathbb R}
g(\theta)\,dE(\theta).
\ee
Applied to an observable,
\be
\mathcal P_g f
=
\int_{\mathbb R}
g(\theta)\,
dE(\theta)f.
\ee
Rather than selecting a single spectral atom, a localized
filter $g$ allows $\mathcal P_g$ to select and weight spectral
contributions near a chosen frequency. In particular,
\be
g(\theta)=\chi_{[\omega-\Delta,\omega+\Delta]}(\theta)
\ee
gives $\mathcal P_g=E([\omega-\Delta,\omega+\Delta])$,
the projection onto that spectral band.
The inverse Fourier transform of this filter gives the
time-domain kernel of the Koopman--Shannon wavelet
introduced below.
\subsection{Spectral filtering and time-domain convolution }
\label{sec:supp-time-convolution}
The Borel functional calculus is defined for every bounded Borel
multiplier \(g\).  With the Fourier transform convention
\be
\mathcal F[\psi](\theta)
=
\int_{-\infty}^{\infty}
\psi(t)e^{i\theta t}\,dt,
\ee
the inverse Fourier transform is defined by
\be
\psi_g(t)
=
\mathcal F^{-1}[g](t)
=
\frac{1}{2\pi}
\int_{-\infty}^{\infty}
g(\theta)e^{-i\theta t}\,d\theta,
\ee
where the equality is understood in the classical or distributional
sense. If $\psi_g\in L^1(\mathbb R)$ and
\be
g(\theta)
=
\int_{\mathbb R}\psi_g(t)e^{i\theta t}\,dt,
\ee
then the spectral theorem and Fubini's theorem give
\be
\mathcal P_g f
=
\int_{\mathbb R}\psi_g(t)\mathcal K^t f\,dt,
\label{convolution}
\ee
with convergence in $\mathcal H$.
For kernels that are not absolutely integrable, the
time-domain representation requires a separately justified
limiting procedure, as established below for the Shannon kernel.

Thus, under these conditions, spectral filtering can be
computed directly by time-domain averaging along trajectories.

\begin{proposition}[Exact evolution of a filtered observable]
\label{prop:filtered-evolution}
Let
\be \mathcal K^\tau=\int_{\mathbb R}e^{i\theta\tau}\,dE(\theta)\ee
be a unitary Koopman group. For a bounded Borel filter
$g_\eta(\cdot,\omega)$ and $f\in\mathcal H$, the observable
$\phi_{\omega,\eta}:=\mathcal P_{g_\eta}f$ satisfies
\be
\mathcal K^\tau\phi_{\omega,\eta}
=
e^{i\omega\tau}
\int_{\mathbb R}
e^{i(\theta-\omega)\tau}
g_\eta(\theta,\omega)\,dE(\theta)f,
\qquad \tau\in\mathbb R.
\ee
\end{proposition}

\begin{proof}
The spectral functional calculus is multiplicative:
\be
\mathcal P_a\mathcal P_b=\mathcal P_{ab}
\ee
for bounded Borel functions $a$ and $b$. 
Taking $a(\theta)=e^{i\theta\tau}$ and
$b(\theta)=g_\eta(\theta,\omega)$ gives
\be
\begin{aligned}
\mathcal K^\tau\phi_{\omega,\eta}
&=
\int_{\mathbb R}
e^{i\theta\tau}g_\eta(\theta,\omega)\,dE(\theta)f
\\
&=
e^{i\omega\tau}
\int_{\mathbb R}
e^{i(\theta-\omega)\tau}
g_\eta(\theta,\omega)\,dE(\theta)f.
\end{aligned}
\ee
\end{proof}
\subsection{Spectral Filters and Wavelets}
\label{sec:kernel}

We apply the spectral-filtering construction to the three filters in
Figure~\ref{fig:filters-wavelets-upo}c, retaining the normalizations used there.
Throughout, $\mathcal K^t=e^{itA}$ is a strongly continuous unitary
Koopman group on $\mathcal H$, and $E$ is the spectral measure of the
self-adjoint generator $A$. The Gaussian and Lorentzian filters have
absolutely integrable time-domain kernels. The Shannon filter
requires  interpretation of the time integral as a principal value obtained as the infinite limit.

\subsubsection{Interval Filters and the Shannon Wavelet}

For $\Delta>0$, the interval filter and its inverse Fourier transform are
\be
\begin{aligned}
g_\Delta(\theta,\omega)
&=\chi_{[\omega-\Delta,\,\omega+\Delta]}(\theta),
\\
\psi_\Delta(t,\omega)
&=e^{-i\omega t}\frac{\sin(\Delta t)}{\pi t}.
\end{aligned}
\ee
Thus the filtered observable is the exact spectral projection
\be
\phi_{\omega,\Delta}
:=\mathcal P_{g_\Delta}f
=E([\omega-\Delta,\omega+\Delta])f.
\ee
The kernel is continuous at $t=0$, with
$\psi_\Delta(0,\omega)=\Delta/\pi$, but is not in
$L^1(\mathbb R)$ because of its oscillatory $1/|t|$ tails.
\paragraph{The Shannon time filter.}
We now establish directly the time-domain representation of the
spectral projection onto the frequency band
\[
[\omega-\Delta,\omega+\Delta].
\]
For \(R>0\), define
\be
S_R f
:=
\int_{-R}^{R}
e^{-i\omega t}
\frac{\sin(\Delta t)}{\pi t}\,
\mathcal K^t f\,dt .
\label{eq:ShannonTruncated}
\ee
The apparent singularity at \(t=0\) is removable, since
\[
\lim_{t\to 0}
\frac{\sin(\Delta t)}{\pi t}
=
\frac{\Delta}{\pi}.
\]
Hence, for every finite \(R\), the integral in
\eqref{eq:ShannonTruncated} is an ordinary \(\mathcal H\)-valued
integral.

Using the spectral representation
\[
\mathcal K^t
=
\int_{\mathbb R} e^{i\theta t}\,dE(\theta),
\]
we obtain
\be
S_R f
=
\int_{\mathbb R}
m_R(\theta)\,dE(\theta)f,
\label{eq:ShannonSpectralMultiplier}
\ee
where
\be
m_R(\theta)
:=
\int_{-R}^{R}
e^{i(\theta-\omega)t}
\frac{\sin(\Delta t)}{\pi t}\,dt.
\ee
Since the odd part of the integrand integrates to zero,
\[
m_R(\theta)
=
\frac{2}{\pi}
\int_0^R
\cos((\theta-\omega)t)
\frac{\sin(\Delta t)}{t}\,dt.
\]
Using
\[
2\sin(\Delta t)\cos((\theta-\omega)t)
=
\sin((\Delta+\theta-\omega)t)
+
\sin((\Delta-\theta+\omega)t),
\]
this becomes
\be
m_R(\theta)
=
\frac{1}{\pi}
\left[
\operatorname{Si}\big((\Delta+\theta-\omega)R\big)
+
\operatorname{Si}\big((\Delta-\theta+\omega)R\big)
\right],
\label{eq:ShannonMultiplierSi}
\ee
where
\[
\operatorname{Si}(x)
=
\int_0^x \frac{\sin u}{u}\,du.
\]
Set
\[
a=\omega-\Delta,
\qquad
b=\omega+\Delta.
\]
Since
\[
\lim_{x\to+\infty}\operatorname{Si}(x)=\frac{\pi}{2},
\qquad
\lim_{x\to-\infty}\operatorname{Si}(x)=-\frac{\pi}{2},
\]
it follows pointwise that
\be
m_R(\theta)
\longrightarrow
m(\theta)
:=
\begin{cases}
1, & a<\theta<b,\\[1mm]
\dfrac12, & \theta=a\ \text{or}\ \theta=b,\\[1mm]
0, & \theta<a\ \text{or}\ \theta>b.
\end{cases}
\label{eq:ShannonMultiplierLimit}
\ee
Moreover, \(\operatorname{Si}\) is bounded on \(\mathbb R\), so the
multipliers \(m_R\) are uniformly bounded in both \(R\) and
\(\theta\).

Let
\[
\mu_f(B):=\langle E(B)f,f\rangle
\]
be the scalar spectral measure associated with \(f\). By the
spectral-integral norm identity,
\[
\left\|
S_Rf-\int_{\mathbb R}m(\theta)\,dE(\theta)f
\right\|^2
=
\int_{\mathbb R}
|m_R(\theta)-m(\theta)|^2\,d\mu_f(\theta).
\]
The uniform boundedness of \(m_R\), together with pointwise
convergence, allows the dominated convergence theorem to be applied.
Consequently,
\be
\lim_{R\to\infty}S_Rf
=
E((a,b))f
+
\frac12E(\{a\})f
+
\frac12E(\{b\})f
\label{eq:ShannonGeneralLimit}
\ee
with convergence in \(\mathcal H\).

Thus, if the spectral measure of \(f\) has no atoms at the two band
edges,
\[
E(\{a\})f=E(\{b\})f=0,
\]
then
\be
\begin{aligned}
E([\omega-\Delta,\omega+\Delta])f
&=
\lim_{R\to\infty}
\int_{-R}^{R}
e^{-i\omega t}
\frac{\sin(\Delta t)}{\pi t}\,
\mathcal K^t f\,dt .
\end{aligned}
\label{eq:shannon-time-filter}
\ee
If spectral mass is present at either endpoint, the symmetric
time-domain limit assigns weight \(1/2\) to the corresponding endpoint spectral component.
\paragraph{Almost-everywhere single-trajectory realization.}
The preceding argument establishes convergence in \(L^2\).  For spectral
estimation from a single trajectory, one would like the corresponding
time-domain limit to exist pointwise.  This follows from the
Wiener--Wintner theorem for the Hilbert transform of Lacey and
Terwilleger \cite{Laceyetal}.  For a measure-preserving flow
\(S^t\) and \(f\in L^p\), \(1<p<\infty\), they prove that there exists
a set \(X_f\) of full measure such that, for every \(x\in X_f\),
\be
\lim_{s\downarrow0}
\int_{s<|t|<1/s}
\frac{e^{i\theta t}}{t} f(S^t x)\,dt
\ee
exists simultaneously for every \(\theta\in\mathbb R\).

To apply this result to the Shannon filter, let
$
a=\omega-\Delta,
\qquad
b=\omega+\Delta.
$
The identity
\be
e^{-i\omega t}\frac{\sin(\Delta t)}{\pi t}
=
-\frac{i}{2\pi}
\left(
\frac{e^{-iat}}{t}
-
\frac{e^{-ibt}}{t}
\right)
\label{eq:ShannonHilbertIdentity}
\ee
shows that the symmetrically truncated Shannon integral is a
difference of two modulated Hilbert transforms.  

Integrating \eqref{eq:ShannonHilbertIdentity} over
$s<|t|<1/s$ expresses the truncated Shannon integral as
$-i/(2\pi)$ times the difference of two symmetrically
truncated, modulated Hilbert integrals. Since the
Lacey--Terwilleger theorem holds for every modulation
parameter on the same full-measure set $X_f$, both integrals
converge as $s\downarrow0$ for every choice of $\omega$ and
$\Delta>0$.

For each fixed band, the preceding $L^2$ convergence identifies
this pointwise limit, almost everywhere, with the spectral
expression \eqref{eq:ShannonGeneralLimit}. On the continuous
spectral component, the endpoint contributions vanish, giving
the band projection \eqref{eq:shannon-time-filter}.

This result also provides the pointwise foundation for the
initial-condition--frequency analysis introduced in section \ref{sec:ICONFA}.  Indeed, there
exists a set \(X_f\) of full measure such that, for every initial
condition \(x\in X_f\), the trajectory-based band filter \eqref{eq:shannon-time-filter}
exists simultaneously for every \(\omega\in\mathbb R\).    The exceptional set of initial
conditions does not depend on the frequency being examined.

For the filters and kernels introduced below, this issue does not arise, since their time-domain kernels are absolutely integrable; Fubini's theorem then implies that the corresponding single-trajectory integrals converge for almost every initial condition, simultaneously for all \(\omega\).
\subsubsection{Gaussian Filters and Gabor Wavelets}

Replacing the sharp interval cutoff by a Gaussian gives
\be
\begin{aligned}
g_\sigma(\theta,\omega)
&=\exp\!\left[-\frac{(\theta-\omega)^2}{2\sigma^2}\right],
\\
\psi_\sigma(t,\omega)
&=\frac{\sigma}{\sqrt{2\pi}}
e^{-i\omega t}e^{-\sigma^2t^2/2},
\qquad \sigma>0.
\end{aligned}
\ee
The time-domain kernel is a Gaussian-windowed complex exponential,
the so-called  Gabor wavelet \cite{Mallat}. Hence
\be
\phi_{\omega,\sigma}
:=\mathcal P_{g_\sigma}f
=\frac{\sigma}{\sqrt{2\pi}}
\int_{\mathbb R}
e^{-i\omega t}e^{-\sigma^2t^2/2}\,\mathcal K^t f\,dt.
\ee
Since $\|\psi_\sigma(\cdot,\omega)\|_{L^1}=1$, this is an
absolutely convergent $\mathcal H$-valued integral for every
$f\in\mathcal H$.

\subsubsection{Lorentzian Filters and Laplace Wavelets}

With the normalization used in Figure~\ref{fig:filters-wavelets-upo}c,
the Lorentzian filter and its inverse Fourier transform are
\be
\begin{aligned}
g_\gamma(\theta,\omega)
&=\frac{2\gamma}{(\theta-\omega)^2+\gamma^2},
\\
\psi_\gamma(t,\omega)
&=e^{-i\omega t}e^{-\gamma|t|},
\qquad \gamma>0.
\end{aligned}
\ee
The kernel is a complex exponential with a two-sided exponential
envelope, which we call the complex Laplace wavelet. It gives
\be
\phi_{\omega,\gamma}
:=\mathcal P_{g_\gamma}f
=\int_{\mathbb R}
e^{-i\omega t}e^{-\gamma|t|}\,\mathcal K^t f\,dt.
\ee
Here $\|\psi_\gamma(\cdot,\omega)\|_{L^1}=2/\gamma$, so the
$\mathcal H$-valued integral again converges absolutely for every
$f\in\mathcal H$. Multiplying both the filter and its kernel by
$\gamma/2$ gives the peak-normalized Lorentzian filter
$\gamma^2/[(\theta-\omega)^2+\gamma^2]$.
\subsection{Self-adjointness of \texorpdfstring{$\mathcal P_g f$}{the spectral filter}}
Since the  time-domain kernels are complex-valued,  the self-adjointness of the  filtering operator $\mathcal P_g$ is not immediately apparent from their time-domain expressions.
We record the following standard consequence of the spectral
functional calculus, which allows a real spectral filter to be
transferred between the two arguments of the Hilbert-space
inner product.
\begin{lemma}[Norm identity for spectral integrals]
\label{lem:spectral-integral-norm}
Let $E$ be a projection-valued spectral measure on a complex
Hilbert space $\mathcal H$, let $f\in\mathcal H$, and define
\be
\mu_f(B):=\langle E(B)f,f\rangle_{\mathcal H}.
\ee
For every $h\in L^2(\mathbb R,\mu_f)$, the spectral
integral is well defined and satisfies
\be
\left\|
\int_{\mathbb R}h(\theta)\,dE(\theta)f
\right\|_{\mathcal H}^{2}
=
\int_{\mathbb R}|h(\theta)|^{2}\,d\mu_f(\theta).
\label{eq:sq}
\ee
\end{lemma}

\begin{proof}
First let
\be
h=\sum_{j=1}^{N}a_j\chi_{B_j},
\ee
where the $B_j$ are pairwise disjoint Borel sets.
By definition,
\be
\int_{\mathbb R}h(\theta)\,dE(\theta)f
=
\sum_{j=1}^{N}a_jE(B_j)f.
\ee
The vectors $E(B_j)f$ are mutually orthogonal because
$E(B_j)E(B_k)=0$ for $j\neq k$. Moreover,
\be
\|E(B_j)f\|_{\mathcal H}^{2}
=
\langle E(B_j)f,f\rangle_{\mathcal H}
=
\mu_f(B_j).
\ee
Consequently,
\be
\begin{aligned}
\left\|
\int_{\mathbb R}h(\theta)\,dE(\theta)f
\right\|_{\mathcal H}^{2}
&=
\sum_{j=1}^{N}|a_j|^2\|E(B_j)f\|_{\mathcal H}^{2}
\\
&=
\sum_{j=1}^{N}|a_j|^2\mu_f(B_j)
\\
&=
\int_{\mathbb R}|h(\theta)|^2\,d\mu_f(\theta).
\end{aligned}
\ee

For general $h\in L^2(\mathbb R,\mu_f)$, choose simple
functions $h_n$ converging to $h$ in $L^2(\mu_f)$.
Since $h_n-h_m$ is simple, the identity already proved gives
\be
\left\|
\int_{\mathbb R}h_n(\theta)\,dE(\theta)f
-
\int_{\mathbb R}h_m(\theta)\,dE(\theta)f
\right\|_{\mathcal H}^{2}
=
\|h_n-h_m\|_{L^2(\mu_f)}^2
\longrightarrow0
\qquad\text{as }n,m\to\infty.
\ee
Thus the spectral integrals form a Cauchy sequence and converge
by completeness of $\mathcal H$. Their limit defines
$\int_{\mathbb R}h(\theta)\,dE(\theta)f$.
Applying the same difference estimate to two simple-function
approximations of $h$ shows that this limit is independent
of the chosen approximation.

For each $h_n$, the identity for simple functions holds.
Since the spectral integrals converge in $\mathcal H$ and
$h_n\to h$ in $L^2(\mu_f)$, continuity of the norms gives
\be
\begin{aligned}
\left\|
\int_{\mathbb R}h(\theta)\,dE(\theta)f
\right\|_{\mathcal H}^{2}
&=
\lim_{n\to\infty}
\left\|
\int_{\mathbb R}h_n(\theta)\,dE(\theta)f
\right\|_{\mathcal H}^{2}
\\
&=
\lim_{n\to\infty}
\int_{\mathbb R}|h_n(\theta)|^{2}\,d\mu_f(\theta)
\\
&=
\int_{\mathbb R}|h(\theta)|^{2}\,d\mu_f(\theta).
\end{aligned}
\ee
This proves \eqref{eq:sq}.\end{proof}
\begin{lemma}[Self-adjointness of real spectral filters]
\label{lem:self-adjoint-filter}
Let $E$ be a projection-valued spectral measure on a complex
Hilbert space $\mathcal H$, and let $g:\mathbb R\to\mathbb R$
be a bounded Borel function. Then the spectral filter
\be
\mathcal P_g
:=
\int_{\mathbb R}g(\theta)\,dE(\theta)
\ee
is a bounded self-adjoint operator. In particular,
\be
\langle v,\mathcal P_g f\rangle_{\mathcal H}
=
\langle\mathcal P_g v,f\rangle_{\mathcal H},
\qquad v,f\in\mathcal H.
\ee
\end{lemma}

\begin{proof}
Each spectral projection is self-adjoint:
$E(B)^*=E(B)$ for every Borel set $B$.
For a real-valued simple function
\be
g_n(\theta)
=
\sum_{j=1}^{N_n}a_{j,n}\chi_{B_{j,n}}(\theta),
\qquad a_{j,n}\in\mathbb R,
\ee
we therefore have
\be
\mathcal P_{g_n}^*
=
\left(\sum_{j=1}^{N_n}a_{j,n}E(B_{j,n})\right)^*
=
\sum_{j=1}^{N_n}a_{j,n}E(B_{j,n})
=
\mathcal P_{g_n}.
\ee
Choose real-valued simple functions $g_n$ converging uniformly
to $g$.  To establish convergence of the operators, fix $u\in\mathcal H$
and write
$\mu_u(B):=\langle E(B)u,u\rangle_{\mathcal H}$.
By linearity of the spectral integral,
\be
(\mathcal P_{g_n}-\mathcal P_g)u
=
\int_{\mathbb R}
[g_n(\theta)-g(\theta)]\,dE(\theta)u.
\ee
Applying \eqref{eq:sq} with $h=g_n-g$ gives
\be
\begin{aligned}
\|(\mathcal P_{g_n}-\mathcal P_g)u\|_{\mathcal H}^{2}
&=
\int_{\mathbb R}
|g_n(\theta)-g(\theta)|^{2}\,d\mu_u(\theta)
\\
&\leq
\|g_n-g\|_\infty^{2}\,\mu_u(\mathbb R)
\\
&=
\|g_n-g\|_\infty^{2}\,\|u\|_{\mathcal H}^{2}.
\end{aligned}
\ee
Taking square roots and then the supremum over all unit
vectors yields the operator-norm estimate
\be
\|\mathcal P_{g_n}-\mathcal P_g\|
=
\sup_{\|u\|_{\mathcal H}=1}
\|(\mathcal P_{g_n}-\mathcal P_g)u\|_{\mathcal H}
\leq
\|g_n-g\|_\infty.
\ee
Since $g_n$ converges uniformly to $g$, the right-hand side
tends to zero. Thus $\mathcal P_{g_n}$ converges to
$\mathcal P_g$ in operator norm. Taking adjoints preserves operator-norm convergence.
Consequently,
\be
\mathcal P_g^*
=
\lim_{n\to\infty}\mathcal P_{g_n}^*
=
\lim_{n\to\infty}\mathcal P_{g_n}
=
\mathcal P_g.
\ee
The inner-product identity follows from self-adjointness.
\end{proof}

\subsection{Continuity of the Filtered Observables}
It is of interest to understand the continuity properties of $\mathcal P_g f$. 
\begin{proposition}[Continuity on the attractor]
\label{prop:continuity}
Let $S^t$ be a continuous flow on a compact metric space $M$, let
$f\in C^0(M)$, and suppose $\psi_g\in L^1(\mathbb R)$.
Then the integral in \eqref{convolution} converges absolutely
at every $x\in M$,
$\|\mathcal P_g f\|_\infty
\leq\|\psi_g\|_{L^1}\|f\|_\infty$,
and $\mathcal P_g f$ is continuous on $M$.
In particular, for every $y$ in the $\omega$-limit set of $x_0$
and every sequence $s_n\to\infty$ with $S^{s_n}(x_0)\to y$,
\be
\mathcal P_g f\bigl(S^{s_n}(x_0)\bigr)
\longrightarrow
\mathcal P_g f(y).
\ee
\end{proposition}

\begin{proof}

Absolute convergence and the norm bound follow from
$|f(S^t x)|\leq\|f\|_\infty$.
Let $x_n\to y$. For every fixed $t$, continuity gives
$f(S^t x_n)\to f(S^t y)$. Moreover,
\be
|\psi_g(t)[f(S^t x_n)-f(S^t y)]|
\leq
2\|f\|_\infty|\psi_g(t)|,
\ee
and the right-hand side is integrable. Dominated convergence
therefore gives
\be
(\mathcal P_g f)(x_n)-(\mathcal P_g f)(y)
=
\int_{\mathbb R}\psi_g(t)
[f(S^t x_n)-f(S^t y)]\,dt
\longrightarrow0.
\ee
Thus $\mathcal P_g f$ is continuous.
The assertion concerning the $\omega$-limit set follows
by applying continuity to $S^{s_n}(x_0)\to y$.
\end{proof}
\begin{remark}
\label{cor:kernel-continuity}
For $f\in C^0(M)$, the Gabor- and Laplace-filtered observables
are continuous on $M$ at every fixed positive bandwidth.
The Shannon kernel is not absolutely integrable, so
Proposition~\ref{prop:continuity} does not establish continuity
for the Shannon-filtered observable.
 Replacing the sharp spectral cutoff
by a compactly supported continuous piecewise-linear or smooth bump 
approximation to the interval-supported filter yields
a different filter whose time-domain kernel is absolutely integrable;
Proposition~\ref{prop:continuity} then applies.
\end{remark}

\subsection{Spectrally Filtered Koopman Pseudo-eigenfunctions}
\label{sec:supp-pseudoeig}
Let \(A\) denote the self-adjoint generator of the Koopman group,
\(\mathcal K^\tau=e^{i\tau A}\), and let \(E\) be its projection-valued
spectral measure.
A nonzero $\phi\in\mathcal D(A)$ is an
$\varepsilon$-approximate Koopman eigenfunction, or
$\varepsilon$-pseudoeigenfunction, at frequency $\omega$ if
\be
\frac{\|(A-\omega I)\phi\|_{\mathcal H}}
     {\|\phi\|_{\mathcal H}}
\leq
\varepsilon .
\ee

\begin{proposition}[Spectrally filtered Koopman pseudo-eigenfunctions]
\label{prop:spectral-filter-pseudoeigenfunction}
Let \(\mathcal H\) be a complex Hilbert space and let
\((\mathcal K^\tau)_{\tau\in\mathbb R}\) be a strongly continuous unitary
group,
with self-adjoint generator \(A\) and projection-valued spectral measure
\(E\). Let \(f\in\mathcal H\), let
\(g_{\eta}(\cdot,\omega)\) be a bounded Borel function, and define
\be
\phi_{\omega,\eta}
:=
\mathcal P_{g_\eta}f
:=
\int_{\mathbb R}
g_{\eta}(\theta,\omega)\,dE(\theta)f .
\ee
Let
$
\mu_f(B)
:=
\langle E(B)f,f\rangle_{\mathcal H}.
$
Assume that \(\phi_{\omega,\eta}\neq0\) and that
\be
\int_{\mathbb R}
(\theta-\omega)^2
\left|g_{\eta}(\theta,\omega)\right|^2
\,d\mu_f(\theta)
<\infty.
\label{eq:secmom}
\ee
Define the effective spectral width  at $\omega$ by
\be
\Delta_{\mathrm{eff}}(\omega,\eta;f)
:=
\left(
\frac{
\displaystyle
\int_{\mathbb R}
(\theta-\omega)^2
\left|g_\eta(\theta,\omega)\right|^2\,d\mu_f(\theta)
}{
\displaystyle
\int_{\mathbb R}
\left|g_\eta(\theta,\omega)\right|^2\,d\mu_f(\theta)
}
\right)^{1/2}.
\label{eq:effective-spectral-width}
\ee
Then \(\phi_{\omega,\eta}\in\mathcal D(A)\) and
\be
\frac{
\|(A-\omega I)\phi_{\omega,\eta}\|_{\mathcal H}
}{
\|\phi_{\omega,\eta}\|_{\mathcal H}
}
=
\Delta_{\mathrm{eff}}(\omega,\eta;f).
\label{eq:generator-residual}
\ee
Moreover, for every \(\tau\in\mathbb R\),
\be
\frac{
\left\|
\mathcal K^\tau\phi_{\omega,\eta}
-
e^{i\omega\tau}\phi_{\omega,\eta}
\right\|_{\mathcal H}^2
}{
\|\phi_{\omega,\eta}\|_{\mathcal H}^2
}
=
\frac{
\displaystyle
\int_{\mathbb R}
\left|e^{i(\theta-\omega)\tau}-1\right|^2
\left|g_{\eta}(\theta,\omega)\right|^2
\,d\mu_f(\theta)
}{
\displaystyle
\int_{\mathbb R}
\left|g_{\eta}(\theta,\omega)\right|^2
\,d\mu_f(\theta)
},
\label{eq:exact-filtered-error}
\ee
and
\be
\frac{
\left\|
\mathcal K^\tau\phi_{\omega,\eta}
-
e^{i\omega\tau}\phi_{\omega,\eta}
\right\|_{\mathcal H}
}{
\|\phi_{\omega,\eta}\|_{\mathcal H}
}
\leq
|\tau|\Delta_{\mathrm{eff}}(\omega,\eta;f)
.
\label{eq:filtered-error-bound}
\ee
Thus $\phi_{\omega,\eta}$ is a
$\Delta_{\mathrm{eff}}(\omega,\eta;f)$-pseudoeigenfunction of $A$,
and its Koopman evolution remains close to multiplication by
$e^{i\omega\tau}$ whenever
$|\tau|\Delta_{\mathrm{eff}}(\omega,\eta;f)\ll1$.
\end{proposition}
\begin{proof}

Since $g_\eta(\cdot,\omega)$ is bounded and
$
\mu_f(\mathbb R)
=
||f||_{\mathcal H}^{2}
<\infty,
$
we have
\be
\int_{\mathbb R}
|g_\eta(\theta,\omega)|^2\,d\mu_f(\theta)
<\infty.
\ee
Moreover,
\be
\begin{aligned}
\int_{\mathbb R}
\theta^2|g_\eta(\theta,\omega)|^2\,d\mu_f(\theta)
\leq {}&
2\int_{\mathbb R}
(\theta-\omega)^2
|g_\eta(\theta,\omega)|^2\,d\mu_f(\theta)
\\
&+
2\omega^2
\int_{\mathbb R}
|g_\eta(\theta,\omega)|^2\,d\mu_f(\theta).
\end{aligned}
\ee
The first term is finite by Assumption~(\ref{eq:secmom}), and the second
is finite by the preceding observation. Hence
\be
\theta g_\eta(\theta,\omega)
\in L^2(\mathbb R,\mu_f).
\ee
and thus
$\phi_{\omega,\eta}\in\mathcal D(A).$
The spectral theorem therefore implies that
\be
A\phi_{\omega,\eta}
=
\int_{\mathbb R}
\theta g_\eta(\theta,\omega)\,dE(\theta)f.
\ee
For every $h\in L^2(\mathbb R,\mu_f)$, the projection-valued spectral
measure satisfies (\ref{eq:sq}).

 The spectral theorem 
gives
\be
(A-\omega I)\phi_{\omega,\eta}
=
\int_{\mathbb R}
(\theta-\omega)g_{\eta}(\theta,\omega)\,dE(\theta)f,
\ee
and therefore
\be
\|(A-\omega I)\phi_{\omega,\eta}\|_{\mathcal H}^2
=
\int_{\mathbb R}
(\theta-\omega)^2
\left|g_{\eta}(\theta,\omega)\right|^2\,d\mu_f(\theta).
\ee
Dividing by \(\|\phi_{\omega,\eta}\|_{\mathcal H}^2\) proves
\eqref{eq:generator-residual}.

Similarly,
\be
\mathcal K^\tau\phi_{\omega,\eta}
-
e^{i\omega\tau}\phi_{\omega,\eta}
=
\int_{\mathbb R}
\left(e^{i\theta\tau}-e^{i\omega\tau}\right)
g_{\eta}(\theta,\omega)\,dE(\theta)f .
\ee
Taking the squared norm and applying (\ref{eq:sq}) and the spectral theorem  proves
\eqref{eq:exact-filtered-error}. Finally,
\be
\left|e^{iy}-1\right|
=
2\left|\sin\left(\frac{y}{2}\right)\right|
\leq
\min\{2,|y|\}.
\ee
Using \(y=(\theta-\omega)\tau\) in
\eqref{eq:exact-filtered-error} gives
\eqref{eq:filtered-error-bound}.
\end{proof}
\begin{remark}[Filters with compact spectral support]
\label{rem:compact-spectral-support}
Suppose that $g_\eta(\cdot,\omega)$ vanishes outside
$I_{\omega,\Delta}=[\omega-\Delta,\omega+\Delta]$ and that
$\phi_{\omega,\eta}\neq0$. Since $|\theta-\omega|\leq\Delta$
throughout this interval, the effective spectral width satisfies
\be
\begin{aligned}
\Delta_{\mathrm{eff}}(\omega,\eta;f)^2
=
\frac{
\displaystyle\int_{I_{\omega,\Delta}}
(\theta-\omega)^2|g_\eta(\theta,\omega)|^2\,d\mu_f(\theta)}
{
\displaystyle\int_{I_{\omega,\Delta}}
|g_\eta(\theta,\omega)|^2\,d\mu_f(\theta)}
\leq\Delta^2.
\end{aligned}
\ee
In particular, the finite-second-moment condition is automatic.
Proposition~\ref{prop:spectral-filter-pseudoeigenfunction}
therefore gives
\be
\frac{
\|(A-\omega I)\phi_{\omega,\eta}\|_{\mathcal H}}
{\|\phi_{\omega,\eta}\|_{\mathcal H}}
\leq\Delta
\ee
and
\be
\frac{
\|\mathcal K^t\phi_{\omega,\eta}
-e^{i\omega t}\phi_{\omega,\eta}\|_{\mathcal H}}
{\|\phi_{\omega,\eta}\|_{\mathcal H}}
\leq |t|\Delta.
\ee
Thus the half-width $\Delta$ provides an upper bound on the
effective spectral width, rather than necessarily equaling it.
\end{remark}
\begin{remark}[Filtering near zero frequency]
\label{rem:zero-frequency-filter}
For the filters considered here, setting $\omega=0$ removes
the oscillatory carrier. The resulting pseudo-eigenfunction
encodes near-invariance rather than oscillation.
For example, the Shannon projection
$\phi_{0,\Delta}=E([-\Delta,\Delta])f$ satisfies
\be
\|\mathcal K^t\phi_{0,\Delta}-\phi_{0,\Delta}\|_{\mathcal H}
\leq
|t|\Delta\|\phi_{0,\Delta}\|_{\mathcal H},
\ee
by Proposition~\ref{prop:spectral-filter-pseudoeigenfunction}
and $\Delta_{\mathrm{eff}}(0,\Delta;f)\leq\Delta$
when $\phi_{0,\Delta}\neq0$.

The zero-frequency eigenspace contains all  invariant
observables, including constants. To exclude this component,
we replace $f$ by $f-E(\{0\})f$. For ergodic dynamics this reduces
to subtracting the mean. 
\end{remark}

\begin{corollary}[Narrow-window scaling]
\label{cor:narrow-window-scaling}
Suppose that
\be
g_{\eta}(\theta,\omega)
=
a_{\eta}
G\!\left(\frac{\theta-\omega}{\eta}\right),
\qquad
a_{\eta}\neq0,
\ee
where \(G\) is bounded , $\eta>0$ and
\be
0<M_0=\int_{\mathbb R}|G(u)|^2\,du<\infty,
\qquad
M_2=\int_{\mathbb R}u^2|G(u)|^2\,du<\infty.
\ee
Assume that the scalar spectral measure is absolutely continuous,
\be
d\mu_f(\theta)=\rho_f(\theta)\,d\theta,
\ee
where \(\rho_f\) is bounded, continuous at \(\omega\), and
\(\rho_f(\omega)>0\). Then $\phi_{\omega,\eta}\neq0$ for all sufficiently small
$\eta>0$, and
\be
\Delta_{\mathrm{eff}}(\omega,\eta;f)
=
\eta
\left(\frac{M_2}{M_0}\right)^{1/2}
[1+o(1)]
\qquad
\text{as }\eta\downarrow0.
\ee
\end{corollary}

\begin{proof}
Changing variables according to
\(u=(\theta-\omega)/\eta\) gives
\be
\begin{aligned}
\|\phi_{\omega,\eta}\|_{\mathcal H}^2
&=
|a_{\eta}|^2\eta
\int_{\mathbb R}
|G(u)|^2\rho_f(\omega+\eta u)\,du,\\
\|(A-\omega I)\phi_{\omega,\eta}\|_{\mathcal H}^2
&=
|a_{\eta}|^2\eta^3
\int_{\mathbb R}
u^2|G(u)|^2\rho_f(\omega+\eta u)\,du .
\end{aligned}
\ee
Define the integrals
\be
I_0(\eta)
:=
\int_{\mathbb R}
|G(u)|^2\rho_f(\omega+\eta u)\,du
\ee
and
\be
I_2(\eta)
:=
\int_{\mathbb R}
u^2|G(u)|^2\rho_f(\omega+\eta u)\,du.
\ee
For every fixed $u\in\mathbb R$, continuity of $\rho_f$ at $\omega$
gives
\be
\rho_f(\omega+\eta u)
\longrightarrow
\rho_f(\omega)
\qquad
\text{as }\eta\downarrow0.
\ee
Moreover, boundedness of $\rho_f$ gives
\be
|G(u)|^2\rho_f(\omega+\eta u)
\leq
\|\rho_f\|_\infty |G(u)|^2
\ee
and
\be
u^2|G(u)|^2\rho_f(\omega+\eta u)
\leq
\|\rho_f\|_\infty u^2|G(u)|^2.
\ee
The functions on the right are integrable by the assumptions
$M_0<\infty$ and $M_2<\infty$. The dominated convergence theorem
therefore gives
\be
I_0(\eta)
\longrightarrow
\rho_f(\omega)M_0,
\qquad
I_2(\eta)
\longrightarrow
\rho_f(\omega)M_2
\qquad
\text{as }\eta\downarrow0.
\ee
Since $\rho_f(\omega)>0$ and $M_0,M_2>0$, this is equivalently
\be
I_0(\eta)
=
\rho_f(\omega)M_0[1+o(1)],
\qquad
I_2(\eta)
=
\rho_f(\omega)M_2[1+o(1)],
\ee
where both $o(1)$ terms tend to zero as $\eta\downarrow0$.

 Hence
\be
\begin{aligned}
\|\phi_{\omega,\eta}\|_{\mathcal H}^2
&=
|a_{\eta}|^2\eta\,\rho_f(\omega)M_0[1+o(1)],\\
\|(A-\omega I)\phi_{\omega,\eta}\|_{\mathcal H}^2
&=
|a_{\eta}|^2\eta^3\,\rho_f(\omega)M_2[1+o(1)].
\end{aligned}
\ee
Taking their ratio and then the square root proves the result.
\end{proof}

For the three filters in Figure~\ref{fig:filters-wavelets-upo}c in the main text, the corresponding
prototype windows and constants are
\be
\begin{array}{c|c|c}
\text{Spectral filter} & G(u) &
\left(M_2/M_0\right)^{1/2}
\\ \hline
\text{Indicator (Shannon)}
& \chi_{[-1,1]}(u)
& 1/\sqrt{3}
\\[1mm]
\text{Gaussian (Gabor)}
& e^{-u^2/2}
& 1/\sqrt{2}
\\[1mm]
\text{Lorentzian (Laplace)}
& (1+u^2)^{-1}
& 1 .
\end{array}
\ee
Thus, under the assumptions of
Corollary~\ref{cor:narrow-window-scaling},
\be
\Delta_{\mathrm{eff}}
\sim
\frac{\Delta}{\sqrt{3}},
\qquad
\Delta_{\mathrm{eff}}
\sim
\frac{\sigma}{\sqrt{2}},
\qquad
\Delta_{\mathrm{eff}}
\sim
\gamma
\ee
for the Shannon, Gabor, and Laplace wavelets, respectively. These constants
are independent of the overall normalization factor $a_\eta$.

\begin{remark}
\label{rem:coherence-time}
For any fixed relative-error tolerance $\delta>0$,
Proposition~\ref{prop:spectral-filter-pseudoeigenfunction} guarantees
that the relative error does not exceed $\delta$ whenever
\be
|\tau|
\leq
\frac{\delta}
{\Delta_{\mathrm{eff}}(\omega,\eta;f)}
=
\delta
\left(\frac{M_0}{M_2}\right)^{1/2}
\eta^{-1}[1+o(1)].
\ee
Thus, for fixed relative-error tolerance $\delta$, the guaranteed
coherence time
$t_{\mathrm{coh}}(\delta):=\delta/\Delta_{\mathrm{eff}}$
is proportional to $\eta^{-1}$.
For the Shannon filter, $\Delta_{\mathrm{eff}}\leq\Delta$, so
$t_{\mathrm{coh}}(\delta)\geq\delta/\Delta$.
\end{remark}
The relative-error estimate \eqref{eq:filtered-error-bound} in
Proposition~\ref{prop:spectral-filter-pseudoeigenfunction} bounds
the departure from harmonic evolution in the $\mathcal H$ norm.
It does not, however, ensure that the filtered observable has
appreciable amplitude at a particular state: a weak response can
still evolve coherently. Detecting an event therefore also requires
appreciable $|\phi_{\omega,\eta}(x)|$ at the states visited by
the trajectory.

Section~\ref{sec:finite-shadowing} addresses this amplitude question
for trajectories passing close to a resonant periodic orbit.
For peak-normalized Gabor and Laplace filters,
Proposition~\ref{prop:finite-shadowing-wavelet} shows that a
sufficiently long, close passage produces a response close to
the orbit's corresponding Fourier component. The response is
therefore appreciable when that Fourier component is appreciable
and the filtering and shadowing errors are small.
The Lorenz computations in main-text
Section~\ref{sec:lorenz-upo}, particularly
Figures~\ref{fig:lorenz}a--e and \ref{fig:lorenz-icf}c--e,
illustrate this connection. Prominent filtered responses follow
neighborhoods of resonant low-period unstable periodic orbits.

\begin{remark}[Coherence at sampled times]
\label{rem:sampled-time-coherence}
A corresponding estimate holds at equally spaced times without
assuming strong continuity of the Koopman group. Fix $\tau>0$.
If $\phi_{\omega,\eta}\neq0$ satisfies
\be
\|\mathcal K^\tau\phi_{\omega,\eta}
-e^{i\omega\tau}\phi_{\omega,\eta}\|_{\mathcal H}
\leq
\varepsilon\|\phi_{\omega,\eta}\|_{\mathcal H},
\ee
then, for every integer $n\geq1$,
\be
\|\mathcal K^{n\tau}\phi_{\omega,\eta}
-e^{i\omega n\tau}\phi_{\omega,\eta}\|_{\mathcal H}
\leq
n\varepsilon\|\phi_{\omega,\eta}\|_{\mathcal H}.
\ee
Indeed,
\be
\begin{aligned}
&\left\|
\mathcal K^{n\tau}\phi_{\omega,\eta}
-e^{i\omega n\tau}\phi_{\omega,\eta}
\right\|_{\mathcal H}
\\
&=
\left\|
\sum_{j=0}^{n-1}
e^{i\omega(n-1-j)\tau}\mathcal K^{j\tau}
\left(\mathcal K^\tau\phi_{\omega,\eta}
-e^{i\omega\tau}\phi_{\omega,\eta}\right)
\right\|_{\mathcal H}
\\
&\leq
\sum_{j=0}^{n-1}
\left\|
\mathcal K^{j\tau}
\left(\mathcal K^\tau\phi_{\omega,\eta}
-e^{i\omega\tau}\phi_{\omega,\eta}\right)
\right\|_{\mathcal H}
\\
&=
n\left\|
\mathcal K^\tau\phi_{\omega,\eta}
-e^{i\omega\tau}\phi_{\omega,\eta}
\right\|_{\mathcal H}
\\
&\leq n\varepsilon\|\phi_{\omega,\eta}\|_{\mathcal H}.
\end{aligned}
\ee
\end{remark}
\subsection{From Pseudo-eigenfunctions to Distributional Eigenfunctions (Eigendistributions)}
\label{sec:SupPseudoGen}

Throughout this section, the Hilbert-space inner product is taken to be
linear in its first argument and anti-linear in its second argument.

\begin{definition}[Gelfand triple]
\label{def:gelfand-triple}
 Let $\mathcal H$ be a complex Hilbert space and let
$\mathcal S\subset\mathcal H$ be a dense space of test observables.
Equip $\mathcal S$ with a locally convex topology stronger than
the topology induced by the Hilbert-space norm. Thus convergence
in $\mathcal S$ implies convergence in $\mathcal H$, but may
require additional regularity.

 Denote by $\mathcal S^{'}$ the space of continuous
linear functionals on $\mathcal S$, with dual pairing
\be
\langle v,F\rangle_{\mathcal S,\mathcal S^{'}}
:=
F(v),
\qquad
v\in\mathcal S,
\quad
F\in\mathcal S^{'}.
\ee
The Hilbert space $\mathcal H$ is identified with a subspace of
$\mathcal S^{'}$ through the canonical conjugate-linear embedding
that associates with each $h\in\mathcal H$ the functional
\be
\langle v,h\rangle_{\mathcal S,\mathcal S^{'}}
:=
\langle v,h\rangle_{\mathcal H},
\qquad
v\in\mathcal S.
\ee
For each fixed $h$, this functional is linear and continuous in $v$.
The embedding is conjugate-linear in $h$ because
\be
\langle v,\alpha h\rangle_{\mathcal H}
=
\overline{\alpha}\,
\langle v,h\rangle_{\mathcal H}.
\ee
With this identification, the inclusions
\be
\mathcal S
\subset
\mathcal H
\subset
\mathcal S^{'}
\ee
form a \emph{Gelfand triple}, or rigged Hilbert space
\cite{GelfandShilov}. We suppress the embedding and regard every
$h\in\mathcal H$ as an element of $\mathcal S^{'}$.
\end{definition}

\begin{definition}[Weak-$*$ convergence]
\label{def:weak-star-convergence}
A family $F_\eta\in\mathcal S^{'}$ converges weakly-$*$, or
distributionally, to $F\in\mathcal S^{'}$ if
\be
\langle v,F_\eta\rangle_{\mathcal S,\mathcal S^{'}}
\longrightarrow
\langle v,F\rangle_{\mathcal S,\mathcal S^{'}}
\ee
for every $v\in\mathcal S$. We write
\be
F_\eta
\overset{w^\ast}{\longrightarrow}
F
\qquad\text{in }\mathcal S^{'}.
\ee
This is convergence in the weak-$*$ topology
$\sigma(\mathcal S^{'},\mathcal S)$.
\end{definition}

\begin{definition}[Dual action of an operator]
\label{def:dual-action}
Let $O$ be a densely defined operator on $\mathcal H$. Assume that
\be
\mathcal S\subset D(O)
\qquad\text{and}\qquad
O:\mathcal S\longrightarrow\mathcal S
\ee
is continuous. The \emph{dual action}, or \emph{transpose}, of $O$ is
the operator
\be
O^{'}:\mathcal S^{'}\longrightarrow\mathcal S^{'}
\ee
defined by
\be
\langle v,O^{'} F\rangle_{\mathcal S,\mathcal S^{'}}
:=
\langle Ov,F\rangle_{\mathcal S,\mathcal S^{'}},
\qquad
v\in\mathcal S,\quad F\in\mathcal S^{'}.
\ee
Equivalently,
\be
(O^{'} F)(v)=F(Ov).
\ee

If $h\in D(O^*)$ - where $O^*$ is the Hilbert-space adjoint - is regarded as an element of
$\mathcal S^{'}$ through the conjugate-linear Hilbert-space
embedding, then
\be
O^{'} h=O^*h
\qquad\text{in }\mathcal S^{'}.
\ee
Indeed,
\be
\langle v,O^{'} h\rangle_{\mathcal S,\mathcal S^{'}}
=
\langle Ov,h\rangle_{\mathcal H}
=
\langle v,O^*h\rangle_{\mathcal H}.
\ee

\end{definition}

\begin{definition}[Dual Koopman group and generator]
\label{def:dual-koopman-group}
Let
\be
\mathcal K^s=e^{isA},
\qquad
A=A^*,
\ee
be a unitary Koopman group on $\mathcal H$. Assume that
\be
\mathcal K^s\mathcal S\subset\mathcal S,
\qquad
A\mathcal S\subset\mathcal S,
\qquad
s\in\mathbb R,
\ee
and that the restrictions of $\mathcal K^s$ and $A$ to $\mathcal S$
are continuous. The dual Koopman operators
\be
(\mathcal K^s)^{'}:
\mathcal S^{'}\longrightarrow\mathcal S^{'}
\ee
and the dual generator
\be
A^{'}:
\mathcal S^{'}\longrightarrow\mathcal S^{'}
\ee
are defined by
\be
\langle v,(\mathcal K^s)^{'} F\rangle_{\mathcal S,\mathcal S^{'}}
:=
\langle \mathcal K^s v,F\rangle_{\mathcal S,\mathcal S^{'}}
\ee
and
\be
\langle v,A^{'} F\rangle_{\mathcal S,\mathcal S^{'}}
:=
\langle Av,F\rangle_{\mathcal S,\mathcal S^{'}},
\qquad
v\in\mathcal S,\quad F\in\mathcal S^{'}.
\ee
Equivalently,
\be
\big((\mathcal K^s)^{'} F\big)(v)
=
F(\mathcal K^s v),
\qquad
(A^{'} F)(v)=F(Av).
\ee
\end{definition}

\begin{definition}[Distributional Koopman eigenfunction]
\label{def:distributional-koopman-eigenfunction}
A nonzero element $F_\omega\in\mathcal S^{'}$ is a
\emph{distributional Koopman eigenfunction} at frequency $\omega \in \R$ if
\[
(\mathcal K^t)^{'} F_\omega
=
e^{i\omega t}F_\omega,
\qquad t\in\mathbb R.
\]
If $F_\omega$ belongs to the embedded copy of $\mathcal H$, it is an
ordinary Koopman eigenfunction. Otherwise, it is a generalized
eigenfunction in the sense of the Gelfand triple.
\end{definition}

\begin{definition}[The measure-valued dual of $C^0(X)$]
\label{def:C0-dual}
Assume that $X$ is a compact metric space and that $\mu$ is a finite invariant
regular Borel measure defining the Hilbert space
\be
\mathcal H=L^2(X,\mu).
\ee
The space $C^0(X)$ is equipped with the uniform norm
\be
\|f\|_\infty:=\sup_{x\in X}|f(x)|.
\ee
By the Riesz--Markov representation theorem,
\be
C^0(X)^{'}=\mathcal M(X),
\ee
where $\mathcal M(X)$ is the space of finite complex regular Borel
measures on $X$, equipped with the total-variation norm
\be
\|\nu\|_{\mathrm{TV}}:=|\nu|(X).
\ee
The dual pairing is
\be
\langle f,\nu\rangle_{C^0(X),C^0(X)^{'}}
:=
\int_X f\,d\nu,
\qquad
f\in C^0(X),\quad
\nu\in\mathcal M(X).
\ee
\end{definition}

\begin{lemma}[Orbit-supported functional]
\label{lem:orbit-supported-functional}
Let $\Gamma\subset X$ be a periodic orbit of period $T_\Gamma$, fix
$x_\Gamma\in\Gamma$, and define
\be
\Omega_\Gamma:=\frac{2\pi}{T_\Gamma}.
\ee
For every $k\in\mathbb Z$, the weak-$*$ integral
\be
\Phi_{\Gamma,k}
:=
\frac{1}{T_\Gamma}
\int_0^{T_\Gamma}
e^{-ik\Omega_\Gamma t}
\delta_{S^t(x_\Gamma)}\,dt
\ee
defines an element of
\be
C^0(X)^{'}=\mathcal M(X).
\ee
Its action on $f\in C^0(X)$ is
\be
\langle f,\Phi_{\Gamma,k}\rangle_{C^0(X),C^0(X)^{'}}
=
\frac{1}{T_\Gamma}
\int_0^{T_\Gamma}
e^{-ik\Omega_\Gamma t}
f(S^t(x_\Gamma))\,dt.
\ee
Moreover,
\be
\|\Phi_{\Gamma,k}\|_{\mathrm{TV}}\leq1,
\qquad
(\mathcal K^s)'\Phi_{\Gamma,k}
=e^{ik\Omega_\Gamma s}\Phi_{\Gamma,k}.
\ee
\end{lemma}

\begin{proof}
For every $f\in C^0(X)$, continuity of the flow implies that
\be
t\longmapsto f(S^t(x_\Gamma))
\ee
is a continuous $T_\Gamma$-periodic function. Hence
\be
f\longmapsto
\frac{1}{T_\Gamma}
\int_0^{T_\Gamma}
e^{-ik\Omega_\Gamma t}
f(S^t(x_\Gamma))\,dt
\ee
is a well-defined linear functional on $C^0(X)$. Furthermore,
\be
\begin{aligned}
\left|
\frac{1}{T_\Gamma}
\int_0^{T_\Gamma}
e^{-ik\Omega_\Gamma t}
f(S^t(x_\Gamma))\,dt
\right|
&\leq
\frac{1}{T_\Gamma}
\int_0^{T_\Gamma}
\left|f(S^t(x_\Gamma))\right|\,dt
\leq
\|f\|_\infty.
\end{aligned}
\ee
Thus the functional is continuous and has norm at most one. By the
Riesz--Markov representation theorem, it is represented by a finite
complex regular Borel measure in $\mathcal M(X)$. Since
\be
\langle f,\delta_{S^t(x_\Gamma)}\rangle
=
f(S^t(x_\Gamma)),
\ee
that measure is precisely
\be
\Phi_{\Gamma,k}
=
\frac{1}{T_\Gamma}
\int_0^{T_\Gamma}
e^{-ik\Omega_\Gamma t}
\delta_{S^t(x_\Gamma)}\,dt,
\ee
where the integral is understood in the weak-$*$ sense.
Finally, the change of variable $u=t+s$ and periodicity give
\be
\begin{aligned}
\langle\mathcal K^s f,\Phi_{\Gamma,k}\rangle
&=\frac{1}{T_\Gamma}\int_0^{T_\Gamma}
e^{-ik\Omega_\Gamma t}f(S^{t+s}x_\Gamma)\,dt=e^{ik\Omega_\Gamma s}\langle f,\Phi_{\Gamma,k}\rangle,
\end{aligned}
\ee
which proves the eigenfunctional relation.
\end{proof}
\begin{remark}
The choice of $x_\Gamma$ fixes the phase of the distributional
eigenfunction. Replacing $x_\Gamma$ by $S^s(x_\Gamma)$
multiplies $\Phi_{\Gamma,k}$ by $e^{ik\Omega_\Gamma s}$,
without changing its eigenfrequency.
\end{remark}
\begin{definition}
\label{def:resonant-frequency}
$\omega\neq0$ is a resonant frequency provided that
\be
\omega=k\Omega_\Gamma,
\qquad
\Omega_\Gamma:=\frac{2\pi}{T_\Gamma},
\ee
for at least one periodic orbit $\Gamma$ of minimal period
$T_\Gamma$ and some $k\in\mathbb Z\setminus\{0\}$.
\end{definition}
\begin{remark}[Generic uniqueness of periodic resonance]
\label{rem:generic-finite-resonance}
The relevant generic property is the pairwise
noncommensurability of the fundamental periods of distinct
periodic orbits. Specifically, in the absence of imposed
symmetries, a generic flow in the hyperbolic setting satisfies \cite{AbdenurAvilaBochi2004}
\be
\frac{T_{\Gamma_j}}{T_{\Gamma_\ell}}\notin\mathbb Q,
\qquad j\neq\ell,
\ee
or, equivalently,
\be
k\Omega_{\Gamma_j}\neq m\Omega_{\Gamma_\ell}
\qquad
\text{for every }k,m\in\mathbb N.
\ee
Thus distinct periodic orbits generically share no nonzero
harmonic frequency.

Here genericity means a residual set of $C^r$ perturbations,
$r\geq1$, near a flow possessing a compact locally maximal
hyperbolic set. The periodic orbits form a countable family
and persist under small perturbations. For any two distinct
orbits and any prescribed positive integers $k,m$, the equality
$k\Omega_{\Gamma_j}=m\Omega_{\Gamma_\ell}$ is a closed condition
with empty interior: a localized smooth change of speed can
alter one period without changing the other or destroying
hyperbolicity. Since there are only countably many orbit pairs
and integer pairs, all such equalities are simultaneously
excluded on a residual set. 

If perturbations are required to preserve a finite symmetry group
$G$, symmetry-related periodic orbits necessarily retain equal
periods. Generically within this class of flows, periodic orbits
not related by symmetry have incommensurable periods.
Thus a nonzero frequency can resonate only with one family
of symmetry-related orbits. Since such a family contains at
most $|G|$ distinct orbits, the orbit-generated eigenspace
satisfies
\be
\dim\operatorname{span}
\{\Phi_{\Gamma,k}:k\Omega_\Gamma=\omega\}\leq |G|.
\ee
Without imposed symmetry, this dimension is generically one
at every nonzero resonant frequency.

This finiteness concerns only the subspace generated by
periodic-orbit eigenfunctionals, not the entire distributional
eigenspace. Aperiodic invariant sets can also carry the same
frequency, as discussed in
Section~\ref{rem:aperiodic-phase-carriers} and illustrated by
the suspended Cantor-set example in
Section~\ref{sec:cantor-suspension-example}.\end{remark}

\begin{proposition}[Wavelet filtering on a periodic orbit]
\label{prop:periodic-orbit-wavelet-limit}
Let $\Gamma$ be a periodic orbit with minimal period $T_\Gamma$,
let $\Omega_\Gamma=2\pi/T_\Gamma$, and let
$\omega=k\Omega_\Gamma$, $k\in\mathbb Z$.
Suppose $f\in C^0(X)$ and $g_\eta(\omega,\omega)\neq0$.
Assume that the associated time-domain kernels satisfy
\be
\frac{\psi_{g_\eta}(t,\omega)}{g_\eta(\omega,\omega)}
=
e^{-i\omega t}\eta a(\eta t),
\qquad
a\in L^1(\mathbb R).
\ee
The Fourier-transform identity at the center frequency gives
$\int_{\mathbb R}a(u)\,du=1$.
Then
\be
\lim_{\eta\downarrow0}
\frac{(\mathcal P_{g_\eta}f)(x_\Gamma)}
     {g_\eta(\omega,\omega)}
=
c_{\Gamma,k}(f)
:=
\frac1{T_\Gamma}
\int_0^{T_\Gamma}
e^{-ik\Omega_\Gamma t}f(S^t x_\Gamma)\,dt.
\label{eq:periodic-orbit-wavelet-limit}
\ee
The conclusion also holds for the Shannon kernel
\be
\frac{\psi_{g_\Delta}(t,\omega)}{g_\Delta(\omega,\omega)}
=
e^{-i\omega t}\frac{\sin(\Delta t)}{\pi t}.
\ee
In this case the normalized filtered value equals
$c_{\Gamma,k}(f)$ exactly whenever $0<\Delta<\Omega_\Gamma$.
\end{proposition}

\begin{proof}
The function
$q(t):=e^{-ik\Omega_\Gamma t}f(S^t x_\Gamma)$
is continuous and $T_\Gamma$-periodic. Setting \(u=\eta t\) gives
\be
\frac{(\mathcal P_{g_\eta}f)(x_\Gamma)}
     {g_\eta(\omega,\omega)}
=
\int_{\mathbb R}a(u)q(u/\eta)\,du.
\ee
For a trigonometric-polynomial orbit signal, write
\be
f(S^t x_\Gamma)
=
\sum_m c_{\Gamma,m}(f)e^{im\Omega_\Gamma t},
\ee
where the sum is finite. Multiplication by
$e^{-ik\Omega_\Gamma t}$ shifts the $k$th harmonic to zero
frequency, giving
\be
\int_{\mathbb R}a(u)q(u/\eta)\,du
=
\sum_m c_{\Gamma,m}(f)
\int_{\mathbb R}
a(u)e^{i(m-k)\Omega_\Gamma u/\eta}\,du.
\ee
Since $a\in L^1(\mathbb R)$, the Riemann-Lebesgue Lemma implies that every oscillatory integral with
$m\neq k$ tends to zero as $\eta\downarrow0$, while the $m=k$
integral equals $\int a=1$. Therefore,
\be
\int_{\mathbb R}a(u)q(u/\eta)\,du
\longrightarrow c_{\Gamma,k}(f).
\ee
Uniform trigonometric
approximation, together with
\be
\left|\int_{\mathbb R}a(u)q(u/\eta)\,du\right|
\leq \|a\|_{L^1}\|q\|_\infty,
\ee
extends the conclusion to continuous periodic $q$. Its constant
Fourier coefficient is precisely $c_{\Gamma,k}(f)$.
\paragraph{Shannon kernel.}
For the peak-normalized Shannon filter,
$g_\Delta(\omega,\omega)=1$, and its time-domain kernel is
\be
\psi_\Delta(t,\omega)
=
e^{-i\omega t}\frac{\sin(\Delta t)}{\pi t}.
\ee
Using the periodic function $q$ defined above, the filtered
value on the orbit is
\be
(\mathcal P_{g_\Delta}f)(x_\Gamma)
=
J_\Delta(q)
:=
\lim_{R\to\infty}
\int_{-R}^{R}
\frac{\sin(\Delta t)}{\pi t}q(t)\,dt.
\ee
We prove that this limit exists and satisfies
\be
J_\Delta(q)=c_{\Gamma,k}(f),
\qquad
0<\Delta<\Omega_\Gamma.
\ee
\medskip
\noindent
\emph{Trigonometric polynomials.}
The Dirichlet integral gives
\be
\begin{aligned}
J_\Delta(e^{in\Omega_\Gamma t})
&=
\frac{1}{\pi}
\int_0^\infty
\frac{
\sin((\Delta+n\Omega_\Gamma)t)
+
\sin((\Delta-n\Omega_\Gamma)t)}
{t}\,dt
\\
&=
\frac12
\left[
\operatorname{sgn}(\Delta+n\Omega_\Gamma)
+
\operatorname{sgn}(\Delta-n\Omega_\Gamma)
\right].
\end{aligned}
\ee
Therefore,
\be
J_\Delta(e^{in\Omega_\Gamma t})
=
\begin{cases}
1,&n=0,\\
0,&n\neq0,
\end{cases}
\qquad
0<\Delta<\Omega_\Gamma.
\ee
By linearity, every trigonometric-polynomial orbit signal $p$
satisfies
\be
J_\Delta\!\left(e^{-ik\Omega_\Gamma(\cdot)}p\right)
=
c_{\Gamma,k}(p),
\qquad
0<\Delta<\Omega_\Gamma,
\ee

\medskip
\noindent
\emph{Boundedness of the Shannon integral.}
To extend this identity to continuous periodic functions, we establish
a bound in the uniform norm. For $0<\Delta<\Omega_\Gamma$, define
\be
Q_\pm(t)
:=
\frac{
\displaystyle\int_t^{t+T_\Gamma}e^{\pm i\Delta s}q(s)\,ds}
{e^{\pm i\Delta T_\Gamma}-1}.
\ee
The denominator is nonzero. Using $q(t+T_\Gamma)=q(t)$, differentiation gives
\be
\begin{aligned}
Q_\pm'(t)
&=
\frac{
e^{\pm i\Delta(t+T_\Gamma)}q(t+T_\Gamma)
-
e^{\pm i\Delta t}q(t)}
{e^{\pm i\Delta T_\Gamma}-1}
\\
&=
\frac{
e^{\pm i\Delta t}q(t)
\left(e^{\pm i\Delta T_\Gamma}-1\right)}
{e^{\pm i\Delta T_\Gamma}-1}
\\
&=
e^{\pm i\Delta t}q(t).
\end{aligned}
\ee
Moreover,
\be
\|Q_\pm\|_\infty
\leq
\frac{T_\Gamma}{|e^{\pm i\Delta T_\Gamma}-1|}
\|q\|_\infty
=
\frac{T_\Gamma}{2\sin(\Delta T_\Gamma/2)}
\|q\|_\infty.
\ee
Thus $Q_\pm$ are bounded antiderivatives of
$e^{\pm i\Delta t}q(t)$. For $0<R<L$, integration by parts yields
\be
\int_R^L
\frac{e^{\pm i\Delta t}q(t)}{t}\,dt
=
\frac{Q_\pm(L)}{L}
-
\frac{Q_\pm(R)}{R}
+
\int_R^L\frac{Q_\pm(t)}{t^2}\,dt.
\ee
Since $Q_\pm$ are bounded, the right-hand side converges as
$L\to\infty$, and
\be
\left|
\int_R^\infty
\frac{e^{\pm i\Delta t}q(t)}{t}\,dt
\right|
\leq
\frac{2\|Q_\pm\|_\infty}{R}.
\ee
The same argument applies on the negative half-line. Since
\be
\sin(\Delta t)
=
\frac{e^{i\Delta t}-e^{-i\Delta t}}{2i},
\ee
both tails of the Shannon integral converge, and
\be
\left|
\int_{|t|>R}
\frac{\sin(\Delta t)}{\pi t}q(t)\,dt
\right|
\leq
\frac{2T_\Gamma}{\pi R\sin(\Delta T_\Gamma/2)}
\|q\|_\infty.
\ee
Here the integral over $|t|>R$ denotes the sum of the two
one-sided improper integrals. The integrand at $t=0$ has a
removable singularity, so $J_\Delta(q)$ is well defined.

For the central part, the inequality
$|\sin(\Delta t)|\leq\Delta|t|$ gives
\be
\left|
\int_{-R}^{R}
\frac{\sin(\Delta t)}{\pi t}q(t)\,dt
\right|
\leq
\frac{2\Delta R}{\pi}\|q\|_\infty.
\ee
Combining the central and tail estimates and choosing $R=1/\Delta$
therefore gives
\be
|J_\Delta(q)|
\leq
C_\Delta\|q\|_\infty,
\qquad
C_\Delta
:=
\frac{2}{\pi}
+
\frac{2\Delta T_\Gamma}{\pi\sin(\Delta T_\Gamma/2)}.
\ee
In particular, for $0<\Delta\leq\Omega_\Gamma/2$, the inequality
$\sin(\Delta T_\Gamma/2)\geq\Delta T_\Gamma/\pi$ implies
\be
|J_\Delta(q)|
\leq
\left(2+\frac{2}{\pi}\right)\|q\|_\infty.
\ee
This provides the analogue of the $L^1$-kernel estimate, uniformly
for sufficiently small $\Delta$.

The preceding bound, together with uniform trigonometric
approximation, extends the identity from trigonometric-polynomial
orbit signals to every continuous periodic orbit signal.
Consequently,
\be
(\mathcal P_{g_\Delta}f)(x_\Gamma)
=
J_\Delta(q)
=
c_{\Gamma,k}(f),
\qquad
0<\Delta<\Omega_\Gamma,
\qquad
\omega=k\Omega_\Gamma.
\ee
Thus the peak-normalized Shannon filtering equals the resonant
Fourier coefficient exactly whenever the bandwidth excludes the
other orbit harmonics; in particular, it converges to that
coefficient as $\Delta\downarrow0$.
\end{proof}

\section{Convergence to Eigendistributions}
\label{sec:supp-convergence}
\subsection{Eigendistributions on periodic orbits  and finite shadowing}
\label{sec:finite-shadowing}
Let $S^t$ be a continuous flow on a compact metric space $(X,d)$.
For the following results, we use a peak-normalized time kernel
\be
\psi^{\mathrm{pk}}_\eta(t,\omega)
=\eta a(\eta t)e^{-i\omega t},
\qquad
a\geq0,\qquad a\in L^1(\mathbb R),\qquad
\int_{\mathbb R}a(u)\,du=1.
\label{eq:shadowing-peak-kernel}
\ee
The Gabor and Laplace kernels correspond, respectively, to
$a(u)=(2\pi)^{-1/2}e^{-u^2/2}$ and
$a(u)=\tfrac12e^{-|u|}$.
For an initial condition $x$, define the finite complex measure
\be
\mathcal W_{\omega,\eta}^{x}
:=\int_{\mathbb R}
\eta a(\eta t)e^{-i\omega t}\delta_{S^t x}\,dt.
\label{eq:trajectory-wavelet-measure}
\ee
The integral is understood weakly: its action on $v\in C^0(X)$ is
the absolutely convergent integral
\be
\left\langle v,\mathcal W_{\omega,\eta}^{x}\right\rangle
=\int_{\mathbb R}
\eta a(\eta t)e^{-i\omega t}v(S^t x)\,dt.
\ee
The bound by $\|v\|_\infty$ proves that this is a continuous
functional on $C^0(X)$ and gives the  total-variation bound
\be
\|\mathcal W_{\omega,\eta}^{x}\|_{\mathrm{TV}}\leq1.
\ee
In particular, the peak-normalized wavelet average is
\be
\phi^{\mathrm{pk}}_{\omega,\eta}(x)
:=\left\langle f,\mathcal W_{\omega,\eta}^{x}\right\rangle.
\label{eq:shadowing-scalar-average}
\ee
The Shannon kernel is not absolutely integrable and is not
covered by the following estimates. Its exact periodic-orbit
response is established separately in
Proposition~\ref{prop:periodic-orbit-wavelet-limit} and used below in Remark \ref{rem:shannon-finite-shadowing}
to establish an analogous result.

\begin{proposition}[Wavelet response during a periodic-orbit shadowing episode]
\label{prop:finite-shadowing-wavelet}
Let $f\in C^0(X)$, and let $\Gamma$ be a periodic orbit of minimal
period $T_\Gamma$, with $\Omega_\Gamma=2\pi/T_\Gamma$ and
$\omega=k\Omega_\Gamma$, $k\in\mathbb Z\setminus\{0\}$.
Fix $x_\Gamma\in\Gamma$, and write
\be
m_f(\varepsilon)
:=\sup\{|f(x)-f(y)|:d(x,y)\leq\varepsilon\}.
\ee
The orbit-filtering error
\be
\varepsilon_{\Gamma,f}(\eta)
:=\sup_{0\leq s\leq T_\Gamma}
\left|
\phi^{\mathrm{pk}}_{\omega,\eta}(S^s x_\Gamma)
-c_{\Gamma,k}(f)e^{i\omega s}
\right|
\longrightarrow0
\qquad\text{as }\eta\downarrow0.
\label{eq:uniform-orbit-filter-error}
\ee
Suppose that $x$ shadows the orbit with starting phase $s_0$ in the sense that
\be
d(S^t x,S^{t+s_0}x_\Gamma)\leq\varepsilon,
\qquad |t|\leq L.
\label{eq:finite-shadowing-condition}
\ee
Then, for $0<R\leq L$ and $|\tau|\leq L-R$,
\be
\begin{aligned}
\left|
\phi^{\mathrm{pk}}_{\omega,\eta}(S^\tau x)
-c_{\Gamma,k}(f)e^{i\omega(\tau+s_0)}
\right|
\leq{}&
\varepsilon_{\Gamma,f}(\eta)+m_f(\varepsilon)
+2\|f\|_\infty
\int_{|u|>\eta R}a(u)\,du.
\end{aligned}
\label{eq:finite-shadowing-wavelet-bound}
\ee
\end{proposition}

\begin{proof}
Proposition~\ref{prop:periodic-orbit-wavelet-limit} identifies the
limiting Fourier harmonic on $\Gamma$.
The convergence is uniform in the starting phase: approximate the
continuous periodic signal $s\mapsto f(S^s x_\Gamma)$ uniformly by
a trigonometric polynomial. For that polynomial there are finitely
many harmonics, and the Riemann--Lebesgue lemma makes all nonresonant
terms tend to zero uniformly in $s$. Filtering the approximation
error changes its supremum norm by at most a factor $\|a\|_1=1$;
its $k$th Fourier coefficient changes by at most the same supremum
error. This proves \eqref{eq:uniform-orbit-filter-error}.

To prove (\ref{eq:finite-shadowing-wavelet-bound})
compare the wavelet averages at $S^\tau x$ and
$S^{\tau+s_0}x_\Gamma$. For $|t|\leq R$, the two sampled points
are within $\varepsilon$, since $|t+\tau|\leq L$.
The contribution of these times to the difference is at most
$m_f(\varepsilon)\int_{-R}^{R}\eta a(\eta t)\,dt
\leq m_f(\varepsilon)$.
For the remaining times, bound the difference of observable values
by $2\|f\|_\infty$ and substitute $u=\eta t$.
Adding the orbit-filtering error finishes the proof.
\end{proof}

When $c_{\Gamma,k}(f)\neq0$ and the right-hand side of
\eqref{eq:finite-shadowing-wavelet-bound} is small compared with
$|c_{\Gamma,k}(f)|$, the filtered signal has both appreciable
amplitude and approximately harmonic evolution during the interior
of the shadowing episode. The tail integral is
$\operatorname{erfc}(\eta R/\sqrt2)$ for Gabor filtering and
$e^{-\eta R}$ for Laplace filtering.

\begin{corollary}[Orbit-supported limits at selected trajectory centers]
\label{cor:selected-center-orbit-limit}
Under the assumptions of Proposition~\ref{prop:finite-shadowing-wavelet},
let $\eta_n>0$, $\varepsilon_n>0$, and $L_n>0$ satisfy
$\eta_n\downarrow0$, $\varepsilon_n\to0$, and
$\eta_nL_n\to\infty$. Suppose that initial conditions $x_n$ satisfy
\be
d(S^t x_n,S^t x_\Gamma)\leq\varepsilon_n,
\qquad |t|\leq L_n.
\label{eq:selected-center-shadowing}
\ee
Then
\be
\mathcal W_{\omega,\eta_n}^{x_n}
\overset{w^*}{\longrightarrow}\Phi_{\Gamma,k}
\qquad\text{in }C^0(X)',
\label{eq:selected-center-orbit-measure-limit}
\ee
and, in particular,
$\phi^{\mathrm{pk}}_{\omega,\eta_n}(x_n)
\to c_{\Gamma,k}(f)$.

If $\mu$ is an ergodic invariant probability measure with
$\Gamma\subset\operatorname{supp}\mu$, then, for any prescribed
sequences satisfying the conditions above, such centers can be
chosen on one typical trajectory:
$x_n=S^{t_n}x_0$, with $t_n\uparrow\infty$, for
$\mu$-almost every $x_0$.
\end{corollary}

\begin{proof}
Apply \eqref{eq:finite-shadowing-wavelet-bound} to any
$v\in C^0(X)$, with $s_0=\tau=0$ and $R=L_n$.
It gives
\be
\begin{aligned}
\left|
\left\langle v,\mathcal W_{\omega,\eta_n}^{x_n}\right\rangle
-\left\langle v,\Phi_{\Gamma,k}\right\rangle
\right|
\leq{}&\varepsilon_{\Gamma,v}(\eta_n)+m_v(\varepsilon_n)
+2\|v\|_\infty
\int_{|u|>\eta_nL_n}a(u)\,du
\longrightarrow0.
\end{aligned}
\ee
This proves the weak-$*$ convergence.

For the final assertion, each set
\be
U_n:=\left\{x\in X:
\sup_{|t|\leq L_n}d(S^t x,S^t x_\Gamma)
<\varepsilon_n\right\}
\ee
is an open neighborhood of $x_\Gamma$, by continuity of the flow
on a compact time interval. Hence $\mu(U_n)>0$.
The continuous-time ergodic theorem, applied to the countable
family of indicators $\mathbf1_{U_n}$, shows that almost every
trajectory visits every $U_n$ at arbitrarily large positive times.
Choosing these visits successively we obtain $t_n\uparrow\infty$.
\end{proof}

The centers in \eqref{eq:selected-center-orbit-measure-limit} depend
on the bandwidth: increasingly narrow filters are paired with
increasingly long and accurate shadowing episodes.

Proposition~\ref{prop:continuity} establishes continuity of the
filtered observable at each fixed positive bandwidth.
Corollary~\ref{cor:selected-center-orbit-limit} extends this
comparison to a joint limit: the bandwidth decreases while
the selected initial conditions approach the periodic orbit
closely enough to remain near it over increasingly long
averaging windows.
Proposition~\ref{prop:finite-shadowing-wavelet} quantifies
the required relationship between spatial closeness,
shadowing duration, and bandwidth.

\begin{remark}[Finite-window Shannon filtering]
\label{rem:shannon-finite-shadowing}
The argument of Proposition~\ref{prop:periodic-orbit-wavelet-limit}
also gives a finite-window Shannon analogue of
Proposition~\ref{prop:finite-shadowing-wavelet}.
Define
\be
\mathcal W_{\omega,\Delta,R}^{x}
:=
\int_{-R}^{R}
e^{-i\omega t}\frac{\sin(\Delta t)}{\pi t}
\delta_{S^t x}\,dt,
\qquad
\phi_{\omega,\Delta}^{(R)}(x)
:=
\langle f,\mathcal W_{\omega,\Delta,R}^{x}\rangle.
\ee
Assume the shadowing condition
\eqref{eq:finite-shadowing-condition}, with
$\omega=k\Omega_\Gamma$.
For $0<\Delta\leq\Omega_\Gamma/2$, $R\leq L$,
$\Delta R\geq1$, and $|\tau|\leq L-R$, we have
\be
\begin{aligned}
\left|
\phi_{\omega,\Delta}^{(R)}(S^\tau x)
-c_{\Gamma,k}(f)e^{i\omega(\tau+s_0)}
\right|
\leq{}&
\frac{2}{\pi}
\bigl[1+\log(\Delta R)\bigr]m_f(\varepsilon)
+\frac{2\|f\|_\infty}{\Delta R}.
\end{aligned}
\label{eq:shannon-finite-shadowing-bound}
\ee
Indeed, the difference between the two observable values within
the integration window is at most $m_f(\varepsilon)$, while
\be
\int_{-R}^{R}\frac{|\sin(\Delta t)|}{\pi|t|}\,dt
=
\frac{2}{\pi}\int_0^{\Delta R}\frac{|\sin u|}{u}\,du
\leq
\frac{2}{\pi}\bigl[1+\log(\Delta R)\bigr].
\ee
On the periodic orbit, the full Shannon response equals the
resonant Fourier harmonic exactly. The periodic-tail estimate
in Proposition~\ref{prop:periodic-orbit-wavelet-limit} bounds
the omitted part by $2\|f\|_\infty/(\Delta R)$, proving
\eqref{eq:shannon-finite-shadowing-bound}.

Consequently, for a fixed observable $f$, if $x_n$ shadows
$x_\Gamma$ within $\varepsilon_n$ on $[-R_n,R_n]$ and
\be
\Delta_n\downarrow0,
\qquad
\Delta_nR_n\longrightarrow\infty,
\qquad
m_f(\varepsilon_n)
\bigl[1+\log(\Delta_nR_n)\bigr]\longrightarrow0,
\ee
then
\be
\phi_{\omega,\Delta_n}^{(R_n)}(x_n)
\longrightarrow c_{\Gamma,k}(f).
\ee
The corresponding measure convergence requires care.
If each $x_n$ lies on an aperiodic trajectory, the map
$t\mapsto S^t x_n$ is injective on $[-R_n,R_n]$.
Pushforward along this map therefore preserves total variation,
giving
\be
\|\mathcal W_{\omega,\Delta_n,R_n}^{x_n}\|_{\mathrm{TV}}
=
\frac{2}{\pi}
\int_0^{\Delta_nR_n}\frac{|\sin u|}{u}\,du
\longrightarrow\infty.
\ee
Since weak-$*$ convergence in $C^0(X)'$ would imply uniformly
bounded total-variation norms, these truncated measures cannot
satisfy the conclusion of
Corollary~\ref{cor:selected-center-orbit-limit} in that topology.

A smoother test space does permit an analogue.
For $0<\alpha\leq1$, an $\alpha$-H\"older test function $v$
satisfies
$m_v(\varepsilon)\leq[v]_{C^\alpha}\varepsilon^\alpha$.
Thus, if
\be
\Delta_nR_n\longrightarrow\infty,
\qquad
\varepsilon_n^\alpha
\bigl[1+\log(\Delta_nR_n)\bigr]\longrightarrow0,
\ee
the same estimate gives
$\mathcal W_{\omega,\Delta_n,R_n}^{x_n}
\to\Phi_{\Gamma,k}$ in the dual norm of $C^\alpha(X)$.
\end{remark}
\subsection{Resonant wavelet response on a suspended Sturmian Cantor set}
\label{sec:cantor-suspension-example}

\subsubsection{Resonant responses beyond periodic orbits}
\label{rem:aperiodic-phase-carriers}
Periodic orbits are not the only invariant sets that can support
an oscillatory wavelet response. Suppose that a compact invariant
set $K$ is uniquely ergodic, with invariant probability measure
$\nu_K$, and admits a continuous phase function
$q:K\to\mathbb S^1$ satisfying
\be
q(S^t x)=e^{i\omega t}q(x).
\ee
For each starting point $x\in K$, define the finite complex measure
\be
\langle v,\Phi_{K,\omega}^{x}\rangle
:=
q(x)\int_K v(y)\overline{q(y)}\,d\nu_K(y),
\qquad v\in C^0(X).
\ee
This is a distributional eigenfunction at frequency $\omega$.
The superscript indicates the initial phase, just as the choice
of $x_\Gamma$ fixes the phase of the periodic-orbit functional.
In particular,
\be
\Phi_{K,\omega}^{S^s x}
=
e^{i\omega s}\Phi_{K,\omega}^{x}.
\ee
The definition is unchanged if $q$ is multiplied by a constant
of unit modulus.

For $x\in K$,
\be
e^{-i\omega t}v(S^t x)
=
q(x)(v\overline q)(S^t x).
\ee
Unique ergodicity and broad normalized Gabor or Laplace averaging
therefore give
\be
\mathcal W_{\omega,\eta}^{x}
\overset{w^*}{\longrightarrow}
\Phi_{K,\omega}^{x}
\qquad\text{in }C^0(X)',
\qquad \eta\downarrow0.
\ee
Indeed, uniform convergence of time averages  proves the
weighted-average limit for step-function envelopes of compact
support and approximation of the envelope in $L^1$  gives
the stated kernels. Consequently,
\be
\phi_{\omega,\eta}^{\mathrm{pk}}(x)
\longrightarrow
\langle f,\Phi_{K,\omega}^{x}\rangle.
\ee
The same comparison used in
Proposition~\ref{prop:finite-shadowing-wavelet} applies to
trajectories that stay close to a specified orbit in $K$
over the effective averaging window.

For Shannon filtering, convergence requires more care because
the absolute values of its averaging weights have an infinite
integral. Consider an aperiodic initial condition $x\in K$
and retain only observations at times $[-R,R]$. Different
times correspond to different states, so their weights cannot
cancel at the same point. The total variation of the resulting
trajectory measure, which adds the magnitudes of these weights,
is therefore
\be
\left\|\mathcal W_{\omega,\eta,R}^{x,\mathrm{Sh}}\right\|_{\mathrm{TV}}
=
\frac{2}{\pi}
\int_0^{\eta R}\frac{|\sin u|}{u}\,du.
\ee
This quantity grows without bound as $\eta R\to\infty$.
Since a weak-$*$ convergent sequence of finite measures must
have bounded total variation, these truncated measures cannot
converge in $C^0(X)'$ along such a sequence.

Nevertheless, Shannon averaging can recover the phase from
a particular observable. If $v$ agrees with the phase function
$q$ on $K$, then
$e^{-i\omega t}v(S^t x)=q(x)$.
The oscillatory phase of the signal is exactly canceled by
the filter's carrier, and the remaining Shannon kernel has
integral one. Thus the full average, obtained by letting
$R\to\infty$, equals $q(x)$ at every positive bandwidth.
This calculation establishes phase recovery for that observable,
but does not establish convergence for every continuous
observable. More generally, Shannon filtering converges to the resonant
component whenever the orbit signal admits an absolutely
convergent Fourier expansion.

Cantor invariant sets with irrational rotation factors occur in
chaotic maps; Boyland's construction provides examples of such
subsystems \cite{Boyland1993}. The following explicit suspension
example demonstrates their resonant wavelet response.

\paragraph{The suspension flow.}
Consider the cat map on the two-dimensional torus,
\be
P(\mathbf x)=C\mathbf x\pmod{\mathbb Z^2},
\qquad
C=\begin{pmatrix}2&1\\1&1\end{pmatrix},
\qquad
\mathbf x=(x,y)\in\mathbb T^2.
\ee
Its unit-roof suspension is the smooth three-dimensional manifold
\be
M_P:=\bigl(\mathbb T^2\times[0,1]\bigr)/\sim,
\qquad
(\mathbf x,1)\sim(P\mathbf x,0).
\label{eq:cantor-suspension-space}
\ee
The flow moves upward at unit speed. On reaching the roof, it
continues from the identified point on the base. Explicitly,
\be
S^t[\mathbf x,s]
=\bigl[P^n\mathbf x,s+t-n\bigr],
\qquad
n=\lfloor s+t\rfloor,
\qquad 0\leq s<1.
\label{eq:cantor-suspension-flow}
\ee
The return map is hyperbolic, but this constant-roof flow is not
mixing: the height coordinate supplies the eigenfunctions
$e^{2\pi i k s}$, $k\in\mathbb Z$.

\paragraph{An invariant Cantor set.}
Let $\alpha=(\sqrt5-1)/2$ and encode an irrational rotation by
the binary sequences
\be
c_n(\rho)
:=\lfloor\rho+(n+1)\alpha\rfloor
 -\lfloor\rho+n\alpha\rfloor,
\qquad n\in\mathbb Z,
\qquad \rho\in[0,1).
\ee
Let $\Sigma_\alpha$ be the closure of these sequences in
$\{0,1\}^{\mathbb Z}$, including their one-sided limits at coding
discontinuities. This is the two-sided Sturmian subshift associated
with rotation by $\alpha$ \cite{CreutzPavlov2023}.
To realize it inside the cat map, set
\be
\kappa=\frac{3-\sqrt5}{2},
\qquad
\mathbf v_s=
\begin{pmatrix}
(\sqrt5-1)/(2\sqrt5)\\-1/\sqrt5
\end{pmatrix},
\qquad
\mathbf v_u=\begin{pmatrix}1\\0\end{pmatrix}-\mathbf v_s,
\ee
so that $C\mathbf v_s=\kappa\mathbf v_s$ and
$C\mathbf v_u=\kappa^{-1}\mathbf v_u$. Define
\be
H(c):=
\mathbf v_s\sum_{j=0}^{\infty}c_{-j}\kappa^j
-\mathbf v_u\sum_{j=1}^{\infty}c_j\kappa^j
\pmod{\mathbb Z^2},
\qquad
K:=H(\Sigma_\alpha).
\label{eq:cantor-coding}
\ee
These series converge uniformly. If $(\sigma c)_n=c_{n+1}$,
direct substitution gives
\be
P\circ H=H\circ\sigma.
\ee
The coding $H$ is one-to-one on $\Sigma_\alpha$.
Before reduction modulo $\mathbb Z^2$, its image lies in
$[-1/\sqrt5,1/\sqrt5]\times[-1,0]$.
The horizontal width is less than one; a nonzero integer
difference between two image points would therefore require
a vertical difference of one. This occurs only for the all-zero
and all-one sequences, neither of which belongs to $\Sigma_\alpha$.
For equal unreduced images, linear independence of
$\mathbf v_s,\mathbf v_u$ fixes the two binary series, and
$\kappa<1/2$ makes each series expansion unique.
Thus $K$ is a compact invariant Cantor set. Its suspension is
\be
\widetilde K:=\bigl(K\times[0,1]\bigr)/\sim\ \subset M_P.
\ee

\paragraph{Rotation factors and eigenfunctionals.}
Every orbit in $K$ is aperiodic and dense in $K$.
There is a continuous phase map $\varrho:K\to\mathbb R/\mathbb Z$
satisfying
\be
\varrho(P\mathbf x)=\varrho(\mathbf x)+\alpha\pmod1.
\ee
It is one-to-one except over the countable orbit of the coding
boundary. Consequently, with respect to its unique invariant
probability measure, the dynamics on $K$ is measurably conjugate
to irrational rotation \cite{CreutzPavlov2023}.
The suspended dynamics is correspondingly measurably conjugate
to a linear flow with velocities $(\alpha,1)$ on a two-torus.
The actual invariant support is nevertheless $\widetilde K$,
not a smooth torus.

Writing $\widetilde\nu_K$ for the invariant probability measure
on $\widetilde K$, the associated frequencies and phase functions are
\be
\omega_{m,k}=2\pi(m\alpha+k),
\qquad
q_{m,k}([\mathbf x,s])
=e^{2\pi i m\varrho(\mathbf x)}e^{i\omega_{m,k}s},
\qquad m,k\in\mathbb Z.
\ee
The phase functions agree across the roof identification and satisfy
$q_{m,k}\circ S^t=e^{i\omega_{m,k}t}q_{m,k}$.
They therefore define finite-measure eigenfunctionals on the
ambient space through
\be
\langle v,\Phi_{m,k}\rangle
:=\int_{\widetilde K}v\,\overline{q_{m,k}}\,d\widetilde\nu_K,
\qquad v\in C^0(M_P),
\qquad
(\mathcal K^t)'\Phi_{m,k}=e^{i\omega_{m,k}t}\Phi_{m,k}.
\label{eq:cantor-eigenfunctional}
\ee
Their support contains no periodic orbit. This gives an explicit
example of oscillatory eigenfunctionals carried by an aperiodic
invariant set with an irrational rotation factor, rather than by
an individual periodic orbit.

\paragraph{Observable and wavelet computation.}
On the base, choose $f_0(x,y)=\cos(2\pi x)$. To obtain a smooth
observable on the suspension, define
\be
f([\mathbf x,s])
:=[1-\chi(s)]f_0(\mathbf x)+\chi(s)f_0(P\mathbf x),
\qquad
\chi(s)=\frac{e^{-1/s}}{e^{-1/s}+e^{-1/(1-s)}}
\quad(0<s<1),
\ee
with $\chi(0)=0$ and $\chi(1)=1$.
All positive-order derivatives of $\chi$ vanish at the endpoints,
so the observable and its derivatives match across the roof.
This choice is fixed throughout the manifold and contains no
localization factor selecting $K$. Its torus average is zero at
every height, so it is orthogonal to the global clock modes
with respect to ambient suspension volume.

We select the Cantor resonance
\be
\omega_*:=2\pi(1-\alpha)\simeq2.399963,
\qquad q_*:=q_{-1,1},
\ee
and compute the peak-normalized Gabor average
\be
\phi_{\omega_*,\eta}(z)
=\frac{\eta}{\sqrt{2\pi}}
\int_{\mathbb R}
e^{-\eta^2t^2/2}e^{-i\omega_*t}f(S^t z)\,dt,
\qquad z\in M_P.
\label{eq:cantor-gabor}
\ee
Here $\eta$ is the spectral standard deviation and frequencies
are in radians per unit of flow time; each return takes one time unit.
For $z=[\mathbf x,s]$, put $t=n+u-s$, $0\leq u\leq1$. The
observable in the integrand is then exactly
\be
f(S^{n+u-s}[\mathbf x,s])
=[1-\chi(u)]f_0(P^n\mathbf x)
 +\chi(u)f_0(P^{n+1}\mathbf x).
\ee
We integrate each return interval with 64-point Gauss--Legendre
quadrature and sum over $-242\leq n\leq242$.
At the displayed width $\eta=0.025$, this includes at least six
standard deviations of the Gaussian time envelope on both sides.

To compute points in $K$, we truncate the two series defining
$H$ in \eqref{eq:cantor-coding}, retaining $j=0,\ldots,38$
in the first sum and $j=1,\ldots,38$ in the second. For quantitative comparisons, we choose 256 equally spaced
initial positions on the circle used in the coding construction:
\[
\rho_j=\frac{j+0.314159265}{256},\qquad j=0,\ldots,255.
\]
Each $\rho_j$ determines a binary sequence $c_n(\rho_j)$ and,
through the map $H$ in \eqref{eq:cantor-coding}, a base point
in $K$. We sample the suspension above each base point at
the 41 heights $s_\ell=\ell/40$, $\ell=0,\ldots,40$,
including both endpoints. For comparison with the Cantor set, we sample 8,192 base
points uniformly at random from a fine grid in $[0,1)^2$.
Each point has coordinates $(a/p,b/p)$, where
$p=2^{61}-1$ and $a,b$ are independently and uniformly
chosen from $\{0,\ldots,p-1\}$. This representation allows
the cat-map iterations to be computed exactly using
integer arithmetic. These draws use NumPy's PCG64 generator with
seed 20261105. For a trajectory on the Cantor set, each return point is
recomputed from the truncated coding sums using the updated
circle position $(\rho+n\alpha)\bmod1$, where $n$ is the
return number. For a  trajectory, the integer
coordinate pair $(a,b)$ is updated by multiplication with
$C$ and reduction modulo $p$; division by $p$ then gives
the position in the unit square. These integer updates are
exact, preventing rounding errors from growing through
repeated cat-map iterations.

Each  trajectory eventually returns to its starting
point and repeats, because the cat map maps the finite grid
one-to-one onto itself. We compare the magnitudes of the Gabor averages computed
along these comparison trajectories with those computed
along trajectories on $\widetilde K$, using the same
observable, filter frequency, bandwidth, and averaging interval.

To display the suspended Cantor set, we choose a separate
sample of 78 initial circle positions. We first sort the
distinct numbers in
\[
\{0,1\}\cup
\{(-j\alpha)\bmod1:j=-38,\ldots,39\}.
\]
These divide $[0,1]$ into 78 intervals within which the
truncated binary code is constant. We take the midpoint
of each interval and use the coding map $H$ to obtain
a point in $K$. Each resulting base point is displayed
at the same 41 suspension heights defined above.

To choose the comparison points shown in the figure, we
divide the unit square into $62\times62$ equal cells and
draw one point uniformly at random inside each cell,
continuing with the same random-number generator. We convert these coordinates
to the rational representation described above and compute
the filtered response above each point at the three heights
$s=0.06,0.50,0.94$.
\paragraph{Resonant response on the suspended set.}
The expected response follows directly from the phase function.
For $z\in\widetilde K$,
\be
e^{-i\omega_*t}f(S^t z)
=q_*(z)\,(f\overline{q_*})(S^t z).
\ee
Unique ergodicity on $\widetilde K$ makes the broad normalized
Gaussian average of the continuous function $f\overline{q_*}$
converge to its invariant mean. Hence
\be
\left.\phi_{\omega_*,\eta}\right|_{\widetilde K}
\longrightarrow C_*q_*
\quad\text{uniformly as }\eta\downarrow0,
\qquad
C_*:=\int_{\widetilde K}f\overline{q_*}\,d\widetilde\nu_K.
\label{eq:cantor-filter-limit}
\ee
Independent integration over the rotation phase and suspension
height gives $|C_*|\simeq0.212909$.

\begin{figure}[!htbp]
\centering
\includegraphics[width=\textwidth]{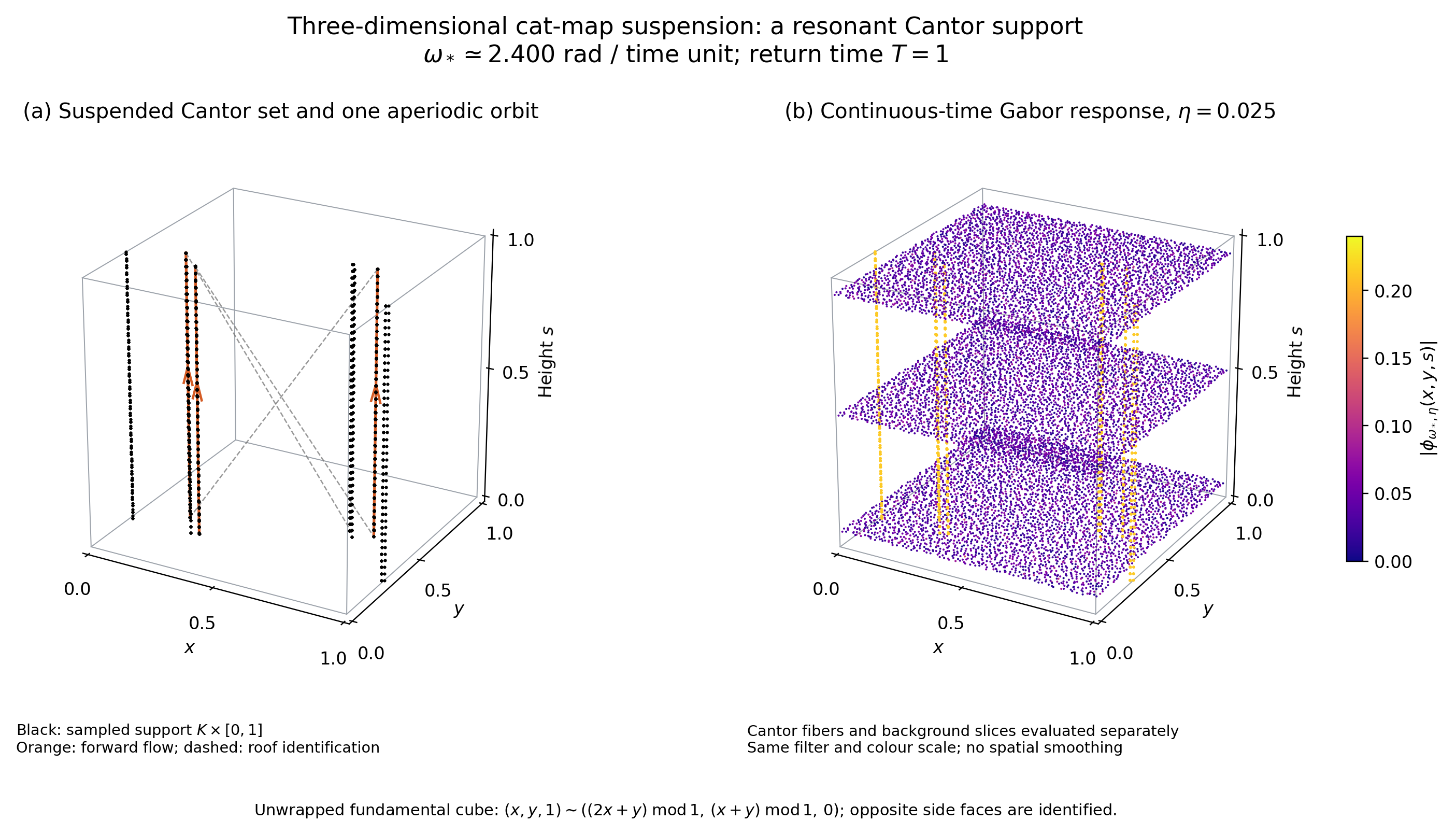}
\caption{\footnotesize
Wavelet response on a suspended Sturmian Cantor set.
(a) Finite approximation of the support $\widetilde K$ in an
unwrapped fundamental cube of the unit-roof cat-map suspension.
Black dots sample the Cantor fibers; orange curves and arrows
show successive portions of one aperiodic trajectory.
Dashed connectors denote roof-to-base identifications, not
physical jumps. Opposite side faces are also identified.
(b) Continuous-time Gabor magnitude at
$\omega_*=2\pi(1-\alpha)\simeq2.400$ and $\eta=0.025$.
The Cantor fibers and background slices at heights
$s=0.06,0.50,0.94$ are evaluated independently with the same
observable and filter, without spatial averaging.
The sampled suspended Cantor set has approximately $25$ times
the mean squared response of the uniform background samples. Fine Cantor clusters are
unresolved at this scale; the displayed strands are not a
finite collection of periodic orbits.
}
\label{fig:cantor-suspension-gabor}
\end{figure}

Figure~\ref{fig:cantor-suspension-gabor}a shows the suspended
Cantor support and successive portions of one aperiodic orbit.
The apparently isolated strands are unresolved clusters of the
Cantor set, continued through the suspension height and joined
dynamically by the roof identification.
Panel~b shows the computed Gabor magnitude on those strands
and on three background slices, all with the same colour scale.
At $\eta=0.025$, the sampled root-mean-square magnitude on the
suspended Cantor set is $0.212929$, compared with $0.042609$
for the background samples: a ratio of approximately $25$ in mean
squared response. Along the sampled Cantor fibers, the phase
change differs from $\omega_*s$ by at most
$5.7\times10^{-4}$ radians. A bandwidth comparison at
$\eta=0.2,0.1,0.05,0.025$, using the same base samples and the
five heights $s=0,\tfrac14,\tfrac12,\tfrac34,1$, shows that
decreasing $\eta$ leaves the Cantor response close to $|C_*|$, while
the sampled background root-mean-square response decreases
from $0.1213$ to $0.0426$.

Thus the wavelet computation identifies a persistent resonant
component on an aperiodic invariant support. The support was
sampled explicitly, so this comparison demonstrates resonant
contrast rather than recovery of the Cantor set from a coarse
grid.

\section{Koopman Wavelet Modes}
\label{sec:supp-KWM}

We define here the notion of Koopman Wavelet Modes (KWM's), and draw contrast with the two existing
notions of a Koopman mode - the point-spectrum mode and the continuous mode
density \cite{MezicENC}. Specifically, we show that KWM's are distinct but related to both.

The Koopman group has the spectral resolution
\be
\mathcal K^{t}=\int_{\mathbb R}e^{i\theta t}\,dE(\theta),
\ee

\subsection*{Discrete Koopman modes and continuous mode densities}

Let $\mathbf f=(f_1,\dots,f_m)\in\mathcal H^m$ be a vector of
observables. If $\omega_j$ is a simple eigenfrequency of the
Koopman generator $A$, with normalized eigenfunction $\phi_j$,
then the spectral projection $E(\{\omega_j\})$ has rank one.
Consequently,
\be
\mathbf f_{\omega_j}
:=
E(\{\omega_j\})\mathbf f
=
\phi_j\,\boldsymbol{\sigma}^{\omega_j},
\qquad
\boldsymbol{\sigma}^{\omega_j}
:=
\big(
\langle f_1,\phi_j\rangle_{\mathcal H},
\dots,
\langle f_m,\phi_j\rangle_{\mathcal H}
\big).
\label{eq:pointmode}
\ee
The coefficient vector
$\boldsymbol{\sigma}^{\omega_j}\in\mathbb C^m$ is the
\emph{Koopman mode} of $\mathbf f$ at frequency $\omega_j$
\cite[Definition~13]{MezicENC}.

\begin{remark}[Orthogonality of Koopman modes]
Although normalized eigenfunctions associated with distinct
eigenfrequencies are orthonormal in $\mathcal H$, their Koopman
mode vectors need not be orthogonal in $\mathbb C^m$.
They are orthonormal if $f_1,\ldots,f_m$ form an orthonormal
basis of a subspace containing the eigenfunctions under
consideration. Indeed, Parseval's identity gives
\be
\begin{aligned}
\left\langle
\boldsymbol{\sigma}^{\omega_j},
\boldsymbol{\sigma}^{\omega_k}
\right\rangle_{\mathbb C^m}
&=
\sum_{\ell=1}^{m}
\langle f_\ell,\phi_j\rangle_{\mathcal H}
\overline{\langle f_\ell,\phi_k\rangle}_{\mathcal H}
\\
&=
\langle\phi_k,\phi_j\rangle_{\mathcal H}
=
\delta_{jk}.
\end{aligned}
\ee
\end{remark}

\begin{definition}[Maximal spectral type]
\label{def:maximal-spectral-type}
Let $E$ be the projection-valued spectral measure of the
Koopman generator $A$ on a separable Hilbert space $\mathcal H$.
A finite positive Borel measure $\nu$ on $\mathbb R$ is a
\emph{measure of maximal spectral type} if, for every Borel
set $B\subset\mathbb R$,
\be
\nu(B)=0
\quad\Longleftrightarrow\quad
E(B)=0.
\ee
The \emph{maximal spectral type} is the equivalence class
$[\nu]$ under mutual absolute continuity. Thus its
representatives have the same null sets, although their
densities and normalizations may differ. Such a measure
exists when $\mathcal H$ is separable. The definition also applies separately to the point or continuous
spectral subspace, using the spectral projections restricted to
that subspace.\end{definition}

The measure $\nu$ provides a common reference for the spectral
content of all observables: every scalar spectral measure
$\mu_f(B)=\langle E(B)f,f\rangle_{\mathcal H}$ is absolutely
continuous with respect to $\nu$. It therefore permits
spectral contributions to be expressed as densities, including
the continuous Koopman mode density defined below in 
\eqref{eq:modedens}, without omitting any spectral component.

For observables $f,g\in\mathcal H$, define as before  the complex
cross-spectral measure
\be
\mu_{f,g}(B)
:=
\langle E(B)f,g\rangle_{\mathcal H}.
\ee
Since $\nu(B)=0$ implies $E(B)=0$, this measure is absolutely
continuous with respect to $\nu$. Its Radon--Nikodym density
\be
s_{f,g}
:=
\frac{d\mu_{f,g}}{d\nu}
\in L^1(\mathbb R,\nu)
\ee
therefore exists and is defined $\nu$-almost everywhere.
These densities are relative to the chosen measure $\nu$;
their existence does not require absolute continuity with
respect to Lebesgue measure.

The maximal spectral type specifies the common spectral null
sets. Spectral multiplicity describes how many generating
observables are needed to recover the Hilbert space, or a
chosen spectral component, through spectral projections:

\begin{definition}[Spectral multiplicity]
\label{def:spectral-multiplicity}
Let $E$ be the projection-valued spectral measure on
$\mathcal H$. Its \emph{spectral multiplicity} is the smallest
number of observables $f_1,\dots,f_r\in\mathcal H$ needed so that
\be
\mathcal H
=
\overline{\operatorname{span}}
\left\{
E(B)f_j:
B\subset\mathbb R\ \text{Borel},\quad 1\leq j\leq r
\right\},
\ee
where the closure is taken in $\mathcal H$ and a countably
infinite family is allowed.

The spectrum is \emph{simple}, or has multiplicity one, if
a single generating observable suffices. Multiplicity on a
spectral component is defined in the same way, with
$\mathcal H$ replaced by that component. In particular,
on $E(\{\omega\})\mathcal H$, it equals the dimension of
the corresponding eigenspace.
\end{definition}
 These
are complementary properties: operators can have the same
maximal spectral type but different spectral multiplicities.
Let $B\subset\mathbb R$ be a Borel frequency set, and suppose
that $E(B)\mathcal H$ has continuous spectrum and spectral
multiplicity one. Choose a generating observable
$f_0\in E(B)\mathcal H$ whose spectral projections span this
component. Its scalar spectral measure
$\nu:=\mu_{f_0}$ represents the maximal spectral type on
$E(B)\mathcal H$.

For each Borel set $C\subset B$, define the vector-valued
coefficient measure
\be
\boldsymbol{\sigma}_{\mathbf f}(C)
:=
\big(
\langle E(C)f_1,f_0\rangle_{\mathcal H},
\dots,
\langle E(C)f_m,f_0\rangle_{\mathcal H}
\big).
\ee
Each component is a cross-spectral measure absolutely
continuous with respect to $\nu$. Its Radon--Nikodym derivative
\be
\boldsymbol{\sigma}_{\mathbf f}(\theta)
:=
\frac{d\boldsymbol{\sigma}_{\mathbf f}}{d\nu}(\theta)
\label{eq:modedens}
\ee
provides a concrete realization of the continuous Koopman
mode density of \cite[Definition~15]{MezicENC}, relative to
the generating observable $f_0$.

The corresponding spectral component is
\be
\mathbf f_B
:=
E(B)\mathbf f
=
\int_B
\boldsymbol{\sigma}_{\mathbf f}(\theta)\,dE(\theta)f_0,
\label{eq:contmode}
\ee
where the spectral integral is taken componentwise in
$\mathcal H$. Indeed, the spectral-integral norm identity
and the generating property of $f_0$ imply that every
$E(B)f_j$ has a unique coefficient function in $L^2(\nu)$.
Pairing its spectral projections with $f_0$ identifies that
function with the corresponding Radon--Nikodym derivative
above.

The density is defined $\nu$-almost everywhere and depends
on the chosen generating observable. Higher spectral
multiplicity requires additional generating observables.
Thus, a discrete Koopman mode is a coefficient vector at
an eigenfrequency, whereas a continuous Koopman mode density
describes spectral contributions across frequency.
\subsection{Koopman Wavelet Modes and Reconstruction}

Let $\mathbf f=(f_1,\dots,f_m)^{\mathsf T}\in\mathcal H^m$
be a vector of observables. Spectral filtering and inner products
with scalar observables are understood componentwise.

We focus on the continuous spectral component. Contributions from
point spectrum can first be separated by Fourier averaging and
represented using ordinary Koopman modes. For mixing systems,
centering the observables removes the constant eigenfunctions.

\subsection{Shannon Koopman Wavelet Modes}

For $\omega\in\mathbb R$ and $\Delta>0$, write
\be
I_{\omega,\Delta}
:=
[\omega-\Delta,\omega+\Delta),
\qquad
\mathbf f_{\omega,\Delta}
:=
E(I_{\omega,\Delta})\mathbf f.
\ee

\begin{definition}[Shannon Koopman Wavelet Mode]
\label{def:KWM}
Let $\phi_{\omega,\Delta}$ be a nonzero scalar observable in
$E(I_{\omega,\Delta})\mathcal H$, and define its normalized version by
\be
\widehat\phi_{\omega,\Delta}
:=
\frac{\phi_{\omega,\Delta}}
{\|\phi_{\omega,\Delta}\|_{\mathcal H}}.
\ee
The \emph{Shannon Koopman Wavelet Mode} of $\mathbf f$
associated with $\widehat\phi_{\omega,\Delta}$ is the coefficient vector
\be
\boldsymbol{\sigma}^{\omega,\Delta}
:=
\big\langle
\mathbf f,\widehat\phi_{\omega,\Delta}
\big\rangle_{\mathcal H}
=
\big\langle
\mathbf f_{\omega,\Delta},\widehat\phi_{\omega,\Delta}
\big\rangle_{\mathcal H}.
\label{eq:KWM-definition}
\ee
Its associated contribution is the componentwise orthogonal projection
$\widehat\phi_{\omega,\Delta}\boldsymbol{\sigma}^{\omega,\Delta}$.
The mode depends on the selected observables, spectral band, and
normalized pseudo-eigenfunction.
\end{definition}

Because its spectral content lies in $I_{\omega,\Delta}$,
$\widehat\phi_{\omega,\Delta}$ is a normalized
$\Delta$-pseudo-eigenfunction of $A$ at frequency $\omega$, as shown in
Proposition~\ref{prop:spectral-filter-pseudoeigenfunction}.
The projection gives the exact decomposition
\be
\mathbf f_{\omega,\Delta}
=
\widehat\phi_{\omega,\Delta}
\boldsymbol{\sigma}^{\omega,\Delta}
+
\mathbf r_{\omega,\Delta},
\qquad
\big\langle
\mathbf r_{\omega,\Delta},\widehat\phi_{\omega,\Delta}
\big\rangle_{\mathcal H}
=
\mathbf 0.
\label{eq:KWMfactor}
\ee
A single pseudo-eigenfunction and its associated KWM need not represent the entire spectral component. The residual vanishes precisely when all
components of $\mathbf f_{\omega,\Delta}$ belong to the span of
$\widehat\phi_{\omega,\Delta}$.

\begin{remark}[Narrow bands and orbit coefficients]
\label{rem:narrow-band-mode-coefficients}
On the continuous spectral component, the normalized Shannon
mode coefficients tend to zero as the band shrinks. Indeed,
\be
\left|\sigma_a^{\omega,\Delta}\right|
=
\left|
\left\langle E(I_{\omega,\Delta})f_a,
\widehat\phi_{\omega,\Delta}\right\rangle_{\mathcal H}
\right|
\leq \|E(I_{\omega,\Delta})f_a\|_{\mathcal H}
\longrightarrow0,
\ee
because the scalar spectral measure has no atom at $\omega$.
Also,
$\|\mathbf r_{\omega,\Delta}\|_{\mathcal H^m}
\leq\|\mathbf f_{\omega,\Delta}\|_{\mathcal H^m}\to0$.
This residual tends to zero because the entire shrinking-band
component does; it is not a reconstruction of the full observable.

Orbit Fourier coefficients are recovered by evaluating continuous
observables on the limiting trajectory measures in
Corollary~\ref{cor:selected-center-orbit-limit}. These coefficients
are distinct from the Hilbert-space projection coefficients above.
\end{remark}
\paragraph{Other spectral filters.}
The projection-based definition also applies to pseudo-eigenfunctions
constructed using Gabor, Laplace, or other spectral filters satisfying
the hypotheses of
Proposition~\ref{prop:spectral-filter-pseudoeigenfunction}.
For pseudo-eigenfunctions constructed using general spectral filters, the mode coefficient is again defined by projecting the original observable:
\[
\boldsymbol{\sigma}^{\omega,\eta}
:=
\langle\mathbf f,\widehat\phi_{\omega,\eta}\rangle_{\mathcal H}.
\]The product \(\boldsymbol{\sigma}^{\omega,\eta}\widehat\phi_{\omega,\eta}\) represents the contribution associated with the selected pseudo-eigenfunction, not the entire observable. Reconstruction of \(\mathbf f\) requires a family of such contributions, as developed below.
\subsection{Reconstruction from spectral filters}

Scaling functions whose translates form a partition of unity,
such as cardinal B-splines, provide a direct route to constructing
spectral filters that admit exact reconstruction. Let $G$ be
a nonnegative scaling function, or a translate of one, satisfying
\be
\sum_{j\in\mathbb Z}G(u-j)=1.
\ee
We use $G$ in the spectral variable. Define
\be
\omega_j=2j\eta,
\qquad
g_{j,\eta}(\theta)
:=
G\!\left(\frac{\theta-\omega_j}{2\eta}\right).
\ee
Then $\sum_j g_{j,\eta}(\theta)=1$. Here $\eta$ is the spectral
scale, the frequency spacing is $2\eta$, and the support of each
filter also depends on the choice of $G$.

More generally, for any countable family of nonnegative bounded
spectral filters satisfying $\sum_j g_j(\theta)=1$ on the spectrum,
the spectral theorem gives
\be
\mathbf f
=
\int_{\mathbb R}
\Big(\sum_j g_j(\theta)\Big)\,dE(\theta)\mathbf f
=
\sum_j\mathcal P_{g_j}\mathbf f.
\label{eq:recon-general}
\ee
The series converges in $\mathcal H^m$: the partial sums of the
filters are bounded by one and converge pointwise to one, so the
spectral-integral norm identity and dominated convergence apply
to each component.

\paragraph{Shannon filters.}
The centered rectangular choice $G=\chi_{[-1/2,1/2)}$,
a translate of the Haar scaling function, gives the Shannon
filters. With $\eta=\Delta$,
\be
\omega_j=2j\Delta,
\qquad
I_{j,\Delta}
=
[\omega_j-\Delta,\omega_j+\Delta),
\qquad
g_{j,\Delta}=\chi_{I_{j,\Delta}}.
\ee
These intervals partition the frequency axis, and hence
\be
\mathbf f
=
\sum_{j\in\mathbb Z}E(I_{j,\Delta})\mathbf f
=
\sum_{j\in\mathbb Z}\mathbf f_{\omega_j,\Delta},
\label{eq:recon-shannon}
\ee
with convergence in $\mathcal H^m$.
The ranges of spectral projections onto disjoint intervals are
orthogonal in $\mathcal H$. However, this  does not imply
orthogonality of the mode vectors in $\mathbb C^m$. Let $f_1,\ldots,f_m$ form an orthonormal basis of a
subspace containing the normalized pseudo-eigenfunctions used
to define the modes. Then the associated mode vectors are also orthonormal in $\mathbb C^m$.
Again, Parseval's identity gives
\be
\left\langle
\boldsymbol{\sigma}^{j},\boldsymbol{\sigma}^{k}
\right\rangle_{\mathbb C^m}
=
\sum_{\ell=1}^{m}
\langle f_\ell,\widehat\phi_j\rangle_{\mathcal H}
\overline{\langle f_\ell,\widehat\phi_k\rangle}_{\mathcal H}
=
\langle\widehat\phi_k,\widehat\phi_j\rangle_{\mathcal H}
=
\delta_{jk}.
\ee

\paragraph{Linear B-spline filters.}
An overlapping support example is the linear B-spline scaling function
\be
G(u)=(1-|u|)_+,
\qquad
(a)_+:=\max\{a,0\}.
\ee
Its integer translates sum to one.
The corresponding spectral filters are
\be
g_{j,\eta}(\theta)
=
\left(1-\frac{|\theta-\omega_j|}{2\eta}\right)_+,
\qquad
\omega_j=2j\eta.
\ee
Each triangular filter has half-width $2\eta$, so neighboring
filters overlap while preserving the partition of unity.

Their time-domain kernels follow directly by inverse Fourier
transformation:
\be
\begin{aligned}
\psi_{j,\eta}(t)
&:=
\frac{1}{2\pi}
\int_{\mathbb R}
g_{j,\eta}(\theta)e^{-i\theta t}\,d\theta
\\
&=
\frac{e^{-i\omega_j t}}{\pi}
\int_0^{2\eta}
\left(1-\frac{u}{2\eta}\right)\cos(ut)\,du
\\
&=
\frac{\eta}{\pi}e^{-i\omega_j t}
\left(\frac{\sin(\eta t)}{\eta t}\right)^2,
\end{aligned}
\ee
where the value at $t=0$ is understood by continuity as
$\psi_{j,\eta}(0)=\eta/\pi$.
Thus the linear B-spline produces a modulated sinc-squared
kernel, which is absolutely integrable and, for every fixed
$\eta>0$, decays as $O(|t|^{-2})$.

These overlapping filters retain the exact reconstruction
\eqref{eq:recon-general}. Unlike the Shannon filters, however,
they are not spectral projections, and their filtered
components are generally not orthogonal in $\mathcal H$.
\subsection{Koopman Wavelet Modes for general spectral filters}

Let $\mathbf f=(f_1,\dots,f_m)\in\mathcal H^m$, and let
$\{g_{j,\eta}\}_{j\in J_\eta}$ be a finite family of bounded
spectral filters satisfying the hypotheses of
Proposition~\ref{prop:spectral-filter-pseudoeigenfunction}.
The filtered components generate the space
\be
\mathcal V_\eta
:=
\operatorname{span}
\left\{
\mathcal P_{g_{j,\eta}}f_a:
j\in J_\eta,\quad a=1,\dots,m
\right\}.
\ee
We use these components to select pseudoeigenfunctions, and
define the mode coefficients by projecting the original
observables $\mathbf f$.

Let $d_\eta=\dim\mathcal V_\eta$. Choose a linearly independent
subfamily of the nonzero filtered components and normalize its
members to obtain a basis
$\{\widehat\phi_{\ell,\eta}\}_{\ell=1}^{d_\eta}$ of
$\mathcal V_\eta$, with
\be
\|\widehat\phi_{\ell,\eta}\|_{\mathcal H}=1.
\ee
Each basis element retains the central frequency and effective
spectral width of its defining filter and observable.

Because overlapping filters generally produce nonorthogonal
pseudoeigenfunctions, let
$\{\phi^d_{\ell,\eta}\}_{\ell=1}^{d_\eta}\subset\mathcal V_\eta$
be their biorthogonal dual basis:
\be
\left\langle
\widehat\phi_{\ell,\eta},\phi^d_{r,\eta}
\right\rangle_{\mathcal H}
=
\delta_{\ell r}.
\ee
Define the associated Koopman Wavelet Mode vectors directly
from $\mathbf f$ by
\be
\boldsymbol{\sigma}^{\ell,\eta}
:=
\left\langle
\mathbf f,\phi^d_{\ell,\eta}
\right\rangle_{\mathcal H},
\label{eq:KWM-general-dual-modes}
\ee
where the inner product is taken componentwise. Then
\be
\mathbf f
=
\sum_{\ell=1}^{d_\eta}
\widehat\phi_{\ell,\eta}
\boldsymbol{\sigma}^{\ell,\eta}
+
\mathbf r_\eta,
\qquad
(\mathbf r_\eta)_a\perp\mathcal V_\eta,
\quad a=1,\dots,m.
\label{eq:KWM-general-reconstruction}
\ee
Indeed, pairing each component of the residual with
$\phi^d_{r,\eta}$ gives zero by biorthogonality. Since the dual
basis also spans $\mathcal V_\eta$, the sum in
\eqref{eq:KWM-general-reconstruction} is the componentwise
orthogonal projection of $\mathbf f$ onto $\mathcal V_\eta$.
If the chosen pseudoeigenfunctions are orthonormal, then
$\phi^d_{\ell,\eta}=\widehat\phi_{\ell,\eta}$, and the coefficients
reduce to the ordinary projection formula.

To reconstruct $\mathbf f$ as $\eta\downarrow0$, we refine the
family of filters as their widths decrease. Additional frequency
centers are included to maintain coverage of the spectral content
of $\mathbf f$. Thus the index set $J_\eta$, the space
$\mathcal V_\eta$, and its dimension $d_\eta$ all depend on
$\eta$; the number of basis pseudo-eigenfunctions is not held fixed.

The required spectral coverage can be stated as follows.
Suppose there are scalar weights $a_{j,\eta}$ such that the
combined multiplier
\be
s_\eta(\theta)
:=
\sum_{j\in J_\eta}a_{j,\eta}g_{j,\eta}(\theta)
\ee
approximates the constant multiplier $1$ in the sense that
\be
\sum_{a=1}^{m}
\int_{\mathbb R}
|1-s_\eta(\theta)|^2\,d\mu_{f_a}(\theta)
\longrightarrow0
\qquad\text{as }\eta\downarrow0.
\label{eq:KWM-spectral-coverage}
\ee
This condition means that the combined filters recover
increasingly all of the spectral content of each component
of $\mathbf f$.

For each component,
\be
\mathcal P_{s_\eta}f_a
=
\sum_{j\in J_\eta}
a_{j,\eta}\mathcal P_{g_{j,\eta}}f_a
\in\mathcal V_\eta.
\ee
Substituting the definition of the mode coefficients, the
reconstructed observable is
\be
\sum_{\ell=1}^{d_\eta}
\widehat\phi_{\ell,\eta}\,
\boldsymbol{\sigma}^{\ell,\eta}
=
\sum_{\ell=1}^{d_\eta}
\widehat\phi_{\ell,\eta}\,
\left\langle
\mathbf f,\phi^d_{\ell,\eta}
\right\rangle_{\mathcal H}
=
P_{\mathcal V_\eta}\mathbf f,
\ee
where $P_{\mathcal V_\eta}$ denotes orthogonal projection onto
$\mathcal V_\eta$, applied componentwise. This equality follows
because $\{\widehat\phi_{\ell,\eta}\}$ is a basis of
$\mathcal V_\eta$ and $\{\phi^d_{\ell,\eta}\}$ is its
biorthogonal dual within that space.
The sum therefore gives the best approximation to $\mathbf f$
whose components belong to $\mathcal V_\eta$.
 Its residual is therefore no larger than the
error of this particular approximation. Since
\[
f_a-\mathcal P_{s_\eta}f_a
=
\int_{\mathbb R}[1-s_\eta(\theta)]\,dE(\theta)f_a,
\]we obtain
\[
\|f_a-\mathcal P_{s_\eta}f_a\|_{\mathcal H}^{2}
=
\int_{\mathbb R}|1-s_\eta(\theta)|^2\,d\mu_{f_a}(\theta).
\]
From (\ref{eq:KWM-general-reconstruction})
\be
\begin{aligned}
\|\mathbf r_\eta\|_{\mathcal H^m}^{2}
&\leq
\sum_{a=1}^{m}
\|f_a-\mathcal P_{s_\eta}f_a\|_{\mathcal H}^{2}
\\
&=
\sum_{a=1}^{m}
\int_{\mathbb R}
|1-s_\eta(\theta)|^2\,d\mu_{f_a}(\theta)
\longrightarrow0.
\end{aligned}
\ee
Consequently,
\be
\sum_{\ell=1}^{d_\eta}
\widehat\phi_{\ell,\eta}
\boldsymbol{\sigma}^{\ell,\eta}
\longrightarrow
\mathbf f
\qquad\text{in }\mathcal H^m.
\ee
Thus narrower filters improve frequency localization, while
refinement of the filter family supplies the spectral coverage
needed for reconstruction.
\begin{example}[Gaussian filters]
For simplicity, take the spectral frequency to be nondimensional
and let $0<\eta\leq1$. Consider the Gaussian filters
\be
g_{j,\eta}(\theta)
=
\exp\!\left[
-\frac{(\theta-\omega_j)^2}{2\eta^2}
\right],
\qquad
\omega_j=j\eta^2,
\qquad
|j|\leq N_\eta:=\lceil\eta^{-3}\rceil.
\ee
The standard deviation is $\eta$, the spacing between centers is $\eta^2$,
and  the range of frequency centers expands approximately as
$[-\eta^{-1},\eta^{-1}]$. Choose
\be
a_{j,\eta}
=
\frac{\eta}{\sqrt{2\pi}},
\ee
equal to the center spacing divided by the Gaussian spectral
mass $\sqrt{2\pi}\eta$. Then
\be
s_\eta(\theta)
=
\frac{\eta}{\sqrt{2\pi}}
\sum_{j=-N_\eta}^{N_\eta}
\exp\!\left[
-\frac{(\theta-j\eta^2)^2}{2\eta^2}
\right]
\ee
is a Riemann-sum approximation to
\be
\frac{1}{\sqrt{2\pi}\eta}
\int_{\mathbb R}
\exp\!\left[
-\frac{(\theta-\omega)^2}{2\eta^2}
\right]\,d\omega
=
1.
\ee
Write
\be
q_1(u)=\frac{1}{\sqrt{2\pi}}e^{-u^2/2},
\qquad
u_j=j\eta-\frac{\theta}{\eta}.
\ee
Then
\be
s_\eta(\theta)
=
\eta\sum_{j=-N_\eta}^{N_\eta}q_1(u_j),
\ee
is a Riemann sum for a fixed Gaussian with grid spacing $\eta$. For every fixed $\theta$, the grid spacing $\eta$ tends to zero,
while
\be
u_{-N_\eta}\longrightarrow-\infty,
\qquad
u_{N_\eta}\longrightarrow+\infty,
\ee
because $N_\eta\eta\sim\eta^{-2}$. Consequently,
\be
s_\eta(\theta)
\longrightarrow
\int_{\mathbb R}q_1(u)\,du
=
1.
\ee

To bound this sum uniformly, note that $q_1$ increases to its
maximum at zero and then decreases. 

Choose \(k\) so that \(u_k\leq0<u_{k+1}\).
For \(j\leq k-1\), the Gaussian increases throughout \([u_j,u_{j+1}]\), so
\[
\eta q_1(u_j)
\leq
\int_{u_j}^{u_{j+1}}q_1(u)\,du.
\]For \(j\geq k+2\), it decreases throughout \([u_{j-1},u_j]\), so
\[
\eta q_1(u_j)
\leq
\int_{u_{j-1}}^{u_j}q_1(u)\,du.
\]These integration intervals are disjoint. The two remaining terms, at \(j=k\) and \(j=k+1\), are each bounded by \(\eta q_1(0)\). Therefore,
\[
\eta\sum_{j\in\mathbb Z}q_1(u_j)
\leq
\int_{\mathbb R}q_1(u)\,du+2\eta q_1(0)
=
1+\sqrt{\frac{2}{\pi}}\,\eta.
\]

Thus,
\be
0\leq s_\eta(\theta)
\leq
1+\sqrt{\frac{2}{\pi}}\,\eta.
\ee
Since $0<\eta\leq1$, this uniform bound gives
\be
0\leq s_\eta(\theta)<2,
\qquad
|1-s_\eta(\theta)|^2\leq1.
\ee
Since $\mu_{f_a}(\mathbb R)=\|f_a\|_{\mathcal H}^2<\infty$,
pointwise convergence and dominated convergence therefore yield
\be
\sum_{a=1}^{m}
\int_{\mathbb R}
|1-s_\eta(\theta)|^2\,d\mu_{f_a}(\theta)
\longrightarrow0.
\ee
Thus condition~\eqref{eq:KWM-spectral-coverage} holds, and
the reconstruction residual satisfies
$\|\mathbf r_\eta\|_{\mathcal H^m}\to0$.
\end{example}
\begin{remark}[Partition-of-unity reconstruction]
For the full partition-of-unity family in
\eqref{eq:recon-general}, every component of $\mathbf f$ already
belongs to the closed span of its filtered components.
Projection onto that space therefore has zero residual at
every positive bandwidth. 
\end{remark}
\section{Examples}
\label{sec:supp-examples}
\subsection{Lorenz system}
\subsubsection{Detection of the Unstable Periodic Orbits}

The existence and location of unstable periodic orbits in the Lorenz
system have been extensively studied. Barrio, Dena, and Tucker constructed
a database of periodic orbits of multiplicity up to ten, with numerical
initial conditions accurate to one thousand digits and interval enclosures
certifying one hundred digits \cite{Barrio2015}. This database provides
a benchmark for numerical computations of unstable periodic orbits.

Rather than constructing a complete database, we seek to determine whether
frequency-localized Koopman pseudo-eigenfunctions recover the geometric
locations of these orbits from trajectory data. We first consider the
shortest periodic orbit of the Lorenz system with parameters
$\sigma=10$, $\rho=28$, and $\beta=8/3$, whose period is
$T_{\min}\approx1.5587$ \cite{Sparrow1982,Barrio2015}.
Its symbolic word is LR: the orbit makes one excursion around each
lobe, with L and R denoting the negative- and positive-$x$ lobes,
respectively. We locate a near recurrence on a chaotic trajectory and
then refine the initial condition and period by Newton shooting.
These computations are numerical, rather than interval-certified.

Let $S^t(\mathbf x)$ denote the Lorenz flow and
$\mathbf F(\mathbf x)$ its vector field. A periodic orbit satisfies
$S^{T_p}(\mathbf x_p)=\mathbf x_p$.
We sample a chaotic trajectory at
$\mathbf x_j=S^{j\delta t_{\mathrm{int}}}(\mathbf x_0)$,
with $\delta t_{\mathrm{int}}=0.005$.
After discarding an initial transient, we examine discrete lags $m$
near $1.5587/\delta t_{\mathrm{int}}$ and minimize the recurrence distance
$d_{j,m}=\|\mathbf x_{j+m}-\mathbf x_j\|$.
The selected near recurrence gives the initial period estimate
$T^{(0)}=m\delta t_{\mathrm{int}}=1.56$, with recurrence error
$\|S^{T^{(0)}}(\mathbf x^{(0)})-\mathbf x^{(0)}\|
\approx4.58\times10^{-2}$.
The pair $(\mathbf x^{(0)},T^{(0)})$ initializes the Newton iteration.

The periodicity residual is
$\mathbf R(\mathbf x,T)=S^T(\mathbf x)-\mathbf x$.
Shifting the initial point along a periodic orbit leaves this residual
zero, so the periodicity equations do not determine a unique starting
phase. To fix this freedom, we require the corrected starting point to
lie in the hyperplane through $\mathbf x^{(0)}$ perpendicular to
$\mathbf F(\mathbf x^{(0)})$. The resulting four-dimensional system is
\be
\begin{aligned}
S^T(\mathbf x)-\mathbf x&=\mathbf 0,\\
(\mathbf x-\mathbf x^{(0)})\cdot\mathbf F(\mathbf x^{(0)})&=0.
\end{aligned}
\label{eq:upo-shooting-system}
\ee
This phase condition removes the neutral flow direction, provided the
associated Floquet multiplier $1$ is simple; it does not remove the
orbit's dynamical instability.

At Newton iteration $r$, the correction $(\delta\mathbf x,\delta T)$
satisfies
\be
\begin{pmatrix}
DS^{T^{(r)}}(\mathbf x^{(r)})-I
&\mathbf F\!\left(S^{T^{(r)}}(\mathbf x^{(r)})\right)\\[2mm]
\mathbf F(\mathbf x^{(0)})^{\mathsf T}&0
\end{pmatrix}
\begin{pmatrix}\delta\mathbf x\\\delta T\end{pmatrix}
=-
\begin{pmatrix}
S^{T^{(r)}}(\mathbf x^{(r)})-\mathbf x^{(r)}\\[1mm]
(\mathbf x^{(r)}-\mathbf x^{(0)})\cdot\mathbf F(\mathbf x^{(0)})
\end{pmatrix}.
\label{eq:upo-newton-correction}
\ee
The matrix $DS^T(\mathbf x)$ is obtained by integrating the variational
equations alongside the trajectory. The state and period are updated by
adding the correction, with backtracking if needed to decrease the
augmented residual.

Refinement gives
$
T_p\approx1.558652210716,
$ and $
\mathbf x_p\approx
(9.56454905,\,16.19193825,\,17.00656638).
$
Using the unrounded state and period, a tighter reintegration and
shooting refinement gives a periodicity residual below $10^{-12}$.
The coordinates displayed above are rounded and are not sufficient to
reproduce this residual. The computed period agrees with the reported
value $T_{\min}\approx1.5587$.

The LR orbit also satisfies the half-period symmetry
\be
\begin{aligned}
x(t+T_p/2)&=-x(t),\\
y(t+T_p/2)&=-y(t),\\
z(t+T_p/2)&=z(t),
\end{aligned}
\ee
which is verified numerically. Consequently, the nonzero-frequency
Fourier components of $x-\langle x\rangle$ occur only at odd harmonics
of $\Omega_{\mathrm{LR}}=2\pi/T_p$, whereas those of
$z-\langle z\rangle$ occur only at even harmonics. Symmetry determines
these allowed harmonics, not their relative amplitudes.

\paragraph{Additional periodic orbits.}
The same recurrence-seeded shooting procedure gives the additional
orbit families LLR/LRR and LLLRR/LLRRR used below. Their periods are
$
T_{\mathrm{LLR}}=T_{\mathrm{LRR}}\approx2.30590726394,
$ and
$
T_{\mathrm{LLLRR}}=T_{\mathrm{LLRRR}}\approx3.82025416344.
$
For the section-based refinement of LLR/LRR, the starting point is
fixed on $z=27$ and the closure equations are solved for $(x,y,T)$.
The five-symbol orbit is taken from the recurrence-seeded Newton
computations. Symmetry partners are obtained by
$(x,y,z)\mapsto(-x,-y,z)$, and the symbolic words are checked from
successive lobe excursions, up to cyclic shifts.
One-period closure checks for the two families give residuals below
$10^{-13}$ and $3\times10^{-11}$, respectively.

For the LR and LLR/LRR section overlays in
Figure~\ref{fig:lorenz-icf}, the closure equations on $z=27$ were
refined using DOP853 integration with relative tolerance
$2\times10^{-12}$ and absolute tolerance $10^{-13}$.
The nonlinear solver tolerance was $10^{-11}$ for the return-chart
computation and $10^{-10}$ for the cross-section maps.
The latter calculation gave closure residuals
$5.09\times10^{-14}$ for LR and $9.57\times10^{-15}$ for LLR/LRR.

\subsubsection{Comparison of spectral and periodic-orbit computations for the Lorenz model}

We compute the filtered observable
$\phi_{\omega,\eta}=\mathcal P_{g_\eta}f$ for
$f(x,y,z)=x-\langle x\rangle$, using the time-domain representation
of the spectral filter. Throughout this subsection, $\theta$ denotes
the spectral integration variable, $\omega$ the central angular
frequency, and $\eta$ the filter scale: $\eta=\Delta$ for Shannon,
$\eta=\sigma$ for Gabor, and $\eta=\gamma$ for Laplace.
The kernel associated with $g_\eta(\theta,\omega)$ is denoted by
$\psi_\eta(t,\omega)$.

For trajectory samples $\mathbf x_k=S^{k\Delta t}\mathbf x_0$,
the numerical approximation is
\be
\phi_{\omega,\eta}^{(M,\Delta t)}(\mathbf x_k)
:=
\Delta t\sum_{m=-M}^{M}
\psi_\eta(m\Delta t,\omega)f(\mathbf x_{k+m}).
\label{eq:lorenz-filter-quadrature}
\ee
The physical half-window is $R=M\Delta t$, and the kernel contains
$2M+1$ samples. Only initial conditions for which the full two-sided
window is available are included. The centers are chosen from the
periodic-orbit frequencies computed above; in particular,
$\omega=\Omega_{\mathrm{LR}}\approx4.03117$ and
$\omega=\Omega_{\mathrm{LLR/LRR}}\approx2.72482$.
The corresponding phase increment per sample is $\omega\Delta t$,
not $\omega$ itself.

\paragraph{Orbit-centered calculations.}
All panels of Figure~\ref{fig:lorenz} are computed from a single
trajectory by the script \path{lorenz_panels/lorenz_figure_panels.py}.
The trajectory starts at $(1,1,1)$ and is integrated with DOP853,
relative tolerance $10^{-9}$, and absolute tolerance $10^{-11}$.
After discarding the first $100$ time units, a record of duration
$48{,}000$ is retained at $\Delta t=0.2$, giving $240{,}001$
samples. The sample mean of $x$ over this record is subtracted
before filtering.

The three filters in Figure~\ref{fig:lorenz}a--c are centered at
$\omega=\Omega_{\mathrm{LR}}=2\pi/T_p$ and share the half-width at
half-maximum
\[
h=\frac{2\pi(0.025)}{\Delta t}\approx0.785398,
\]
that is, $0.025$ cycles per sample. Thus
$\Delta=h$ for the Shannon filter,
$\sigma=h/\sqrt{2\ln2}\approx0.667056$ for the Gabor filter, and
$\gamma=h$ for the peak-normalized Lorentzian filter
$\gamma^2/[(\theta-\omega)^2+\gamma^2]$, whose kernel is
$(\gamma/2)e^{-i\omega t}e^{-\gamma|t|}$.
All three spectral multipliers are peak-normalized, and their kernels
are evaluated by
\eqref{eq:lorenz-filter-quadrature} with $M=600$, so each kernel
contains $1{,}201$ samples and extends $120$ time units on either
side of the evaluation point. Discarding the first and last $600$
samples leaves $238{,}801$ initial conditions with complete temporal
windows. The sampled kernels have gains
$0.9933$ (Shannon), $1.0000$ (Gabor), and $1.0021$ (Laplace) at the center frequency.
Figure~\ref{fig:lorenz}d,e use the Shannon filter with the same
$\Delta$, centered at $\Omega_{\mathrm{LLR}}=2\pi/T_{\mathrm{LLR}}$.

The overlaid orbits are computed in the same script by
recurrence-seeded shooting. A separate trajectory from $(1,1,1)$
is integrated with DOP853, with relative and absolute tolerances
$10^{-10}$. After a transient of $100$ time units, $1{,}000$ time
units are sampled at $\delta t_{\mathrm{int}}=0.005$. For each
target period $T_*=1.5587$ (LR) or $2.3059$ (LLR), the smallest
recurrence distance is selected over all sampled starting points
and integer lags within two samples of
$\operatorname{round}(T_*/\delta t_{\mathrm{int}})$.
Both orbits are refined using the phase-anchored shooting system
\eqref{eq:upo-shooting-system}, with backtracking, DOP853 integration
of the state and variational equations at relative and absolute
tolerances $10^{-12}$, and an augmented-residual stopping threshold
of $10^{-11}$. The saved computations have closure residuals
$9.72\times10^{-14}$ for LR and $1.84\times10^{-13}$ for LLR.
The lobe words are checked from successive maxima of $z$, and LRR
is obtained from LLR by $(x,y,z)\mapsto(-x,-y,z)$.

For display, the complex coefficients are smoothed over the $128$
nearest sampled states in Euclidean Lorenz coordinates, including the
evaluation point. The normalized Gaussian weights are proportional to
$\exp[-d^2/(2(0.65d_{128})^2)]$, where $d$ is the neighbor distance
and $d_{128}$ the distance to the outermost selected neighbor
(median $d_{128}\approx0.51$). The
magnitude is taken after this averaging. All valid states are drawn
in increasing order of magnitude. Magnitudes $a$ below the $90$th
percentile $q_{90}$ are colored through $(a/q_{90})^{2.5}$ on the lower
$90\%$ of the color bar, using the purple-to-green part $[0,0.8]$ of
the viridis color map; the top decile is white. The view has elevation
$20^\circ$ and azimuth $-60^\circ$. This state-space smoothing is
distinct from the unsmoothed ICON-FA calculations below.

Figure~\ref{fig:lorenz}f is computed from the same record. The power
spectral densities of $x-\langle x\rangle$ and $z-\langle z\rangle$
are Welch estimates with a Hann window of $4{,}096$ samples
($819.2$ time units), $50\%$ overlap, and the mean removed from each
segment, giving a frequency resolution of $1.22\times10^{-3}$ cycles per time
unit. Each spectrum is divided by its own maximum. The $x$ spectrum decreases with frequency and has no local
feature at $\Omega_{\mathrm{LLR}}$ or $\Omega_{\mathrm{LR}}$.
The $z$ spectrum has its maximum at $\omega/2\pi\approx1.324$,
slightly above $2\Omega_{\mathrm{LR}}/2\pi\approx1.283$.

For a fresh calculation, run the following command with an empty
output directory:
\begin{quote}\small
\verb|python lorenz_panels/lorenz_figure_panels.py OUTPUT_DIRECTORY|
\end{quote}
The script writes all six panel
images, the trajectory and coefficient cache
\path{lorenz_panels_cache.npz}, and the settings and diagnostics
in \path{lorenz_panels_metadata.json}. An existing cache is reused,
so an empty directory is required to regenerate the trajectory.

\paragraph{Finite temporal windows.}
Truncating the time integral to $[-R,R]$ replaces
$\psi_\eta$ by $\psi_\eta\chi_{[-R,R]}$ and hence replaces the
spectral filter by
\be
g_\eta^{(R)}(\theta,\omega)
=
\int_{\mathbb R}
g_\eta(\vartheta,\omega)
\frac{\sin((\theta-\vartheta)R)}{\pi(\theta-\vartheta)}
\,d\vartheta,
\ee
where the quotient at $\vartheta=\theta$ is interpreted by continuity.
The truncation therefore modifies the filter on a frequency scale of
order $R^{-1}$ and introduces spectral ringing. Resolving the nominal
filter shape requires a window long compared with its characteristic
kernel duration, typically $\eta R\gg1$.

For an absolutely integrable kernel, the pointwise truncation error
is bounded by
\be
\left|
\int_{|t|>R}\psi_\eta(t,\omega)f(S^t\mathbf x)\,dt
\right|
\leq
\|f\|_\infty
\int_{|t|>R}|\psi_\eta(t,\omega)|\,dt.
\ee
With the normalizations in Figure~\ref{fig:filters-wavelets-upo}c, these
tail integrals are
\be
\begin{aligned}
\int_{|t|>R}|\psi_\sigma(t,\omega)|\,dt
&=\operatorname{erfc}\!\left(\frac{\sigma R}{\sqrt{2}}\right),
\\
\int_{|t|>R}|\psi_\gamma(t,\omega)|\,dt
&=\frac{2}{\gamma}e^{-\gamma R},
\end{aligned}
\ee
for the Gabor and Laplace kernels, respectively, where
$\operatorname{erfc}$ is the complementary error function.
Their truncation errors are therefore controlled by Gaussian and
exponential tails. The Shannon kernel is not absolutely integrable,
so this bound does not apply. Its symmetric truncations converge in
$\mathcal H$ to the interval projection when the spectral measure has
no atoms at the band edges; a convergence rate requires additional
spectral regularity. Its dependence on the window length must
therefore be checked separately.

\paragraph{Sampling and aliasing.}
For an untruncated sampled kernel, Poisson summation gives
\be
\Delta t\sum_{m\in\mathbb Z}
\psi_\eta(m\Delta t,\omega)\mathcal K^{m\Delta t}f
=
\int_{\mathbb R}
\left[
\sum_{\ell\in\mathbb Z}
g_\eta\!\left(\theta+\frac{2\pi\ell}{\Delta t},\omega\right)
\right]dE(\theta)f.
\label{eq:aliasing}
\ee
For Gabor and Laplace kernels the sampled kernel sums converge
absolutely. For Shannon the identity is understood through symmetric
limits in $\mathcal H$, assuming no spectral atoms at the translated
band edges. Thus sampling periodizes the spectral filter, with
replicas separated by $2\pi/\Delta t$.
Writing
\be
b_{\eta,\Delta t}(\theta,\omega)
:=
\sum_{\ell\neq0}
g_\eta\!\left(\theta+\frac{2\pi\ell}{\Delta t},\omega\right),
\ee
the squared aliasing error is exactly
$\int_{\mathbb R}|b_{\eta,\Delta t}(\theta,\omega)|^2
\,d\mu_f(\theta)$.
This sampling error is distinct from the temporal truncation error.

For the Shannon filter specifically, the condition
\be
|\omega|+\Delta<\frac{\pi}{\Delta t}
\label{eq:nyquist}
\ee
places the selected interval inside the principal Nyquist interval.
Its nonzero replicas lie outside that interval and do not overlap.
Consequently,
\be
\|\mathcal P_{b_{\Delta,\Delta t}}f\|_{\mathcal H}
\leq
\|g_\Delta\|_\infty
\mu_f\!\left(\{|\theta|>\pi/\Delta t\}\right)^{1/2}
\leq
\|g_\Delta\|_\infty
\left(\frac{\Delta t}{\pi}\right)^p
\|A^p f\|_{\mathcal H},
\ee
provided $f\in D(A^p)$, with $p\geq1$ an integer.
Gaussian and Lorentzian filters have no compact spectral support,
so \eqref{eq:nyquist} is not an exact band-containment condition
for them. Their aliasing errors also include the tails of the
replicated filters within the principal interval and are described
by the general expression above.

\subsubsection{Initial condition--frequency analysis on the symmetry-reduced return chart}
\label{sec:icf-analysis}

Initial condition--frequency (ICON-FA) analysis displays spectral content
across initial conditions rather than along a time-indexed record.
For the centered observable $f=x-\langle x\rangle$, we approximate
the Shannon-filtered observable
$
\phi_{\omega,\Delta}
:=E([\omega-\Delta,\omega+\Delta])f
$
at sampled trajectory states using a truncated time-domain kernel,
and display its magnitude. The seven-frequency stack uses a
half-bandwidth of $0.001$ cycles per filter sample and sampling
interval $\Delta t=0.2$, corresponding to angular half-bandwidth
$\Delta=2\pi(0.001)/\Delta t\approx0.031416$.

\paragraph{Trajectory and frequency-stack calculation.}
Both the frequency stack and the cross-section maps in
Figure~\ref{fig:lorenz-icf} use a Lorenz trajectory integrated
from $(1,1,1)$ over $0\leq t\leq6100$ with DOP853,
relative tolerance $10^{-9}$, and absolute tolerance $10^{-11}$.
The first $100$ time units were discarded. Resetting the time
origin gives a record on $[0,6000]$ with $300{,}001$ states,
sampled every $0.02$ time units. The sample mean of $x$ over
this entire record was subtracted before filtering.

For the frequency stack, coefficients were evaluated at these
$0.02$-spaced states, but the quadrature spacing was $\Delta t=0.2$.
This was implemented by filtering the ten interlaced subsequences
separately. Each Shannon kernel contained $4{,}001$ samples
($M=2000$), spanning $[-400,400]$ relative to its evaluation time.
Only the $260{,}001$ states with evaluation times in $[400,5600]$
were retained. The seven angular-frequency centers were
$2.586233$, $2.724821$, $2.952062$, $3.422437$, $3.916915$,
$4.031166$, and $4.434434$, all with the half-bandwidth stated
above. Section crossings for this chart were located by linear
interpolation between successive trajectory samples.
The stack uses a common linear color scale whose upper limit is
the $99.5$th percentile across the seven sets of valid magnitudes;
larger values are saturated.

\begin{figure}[htbp]
\centering
\includegraphics[width=\textwidth]{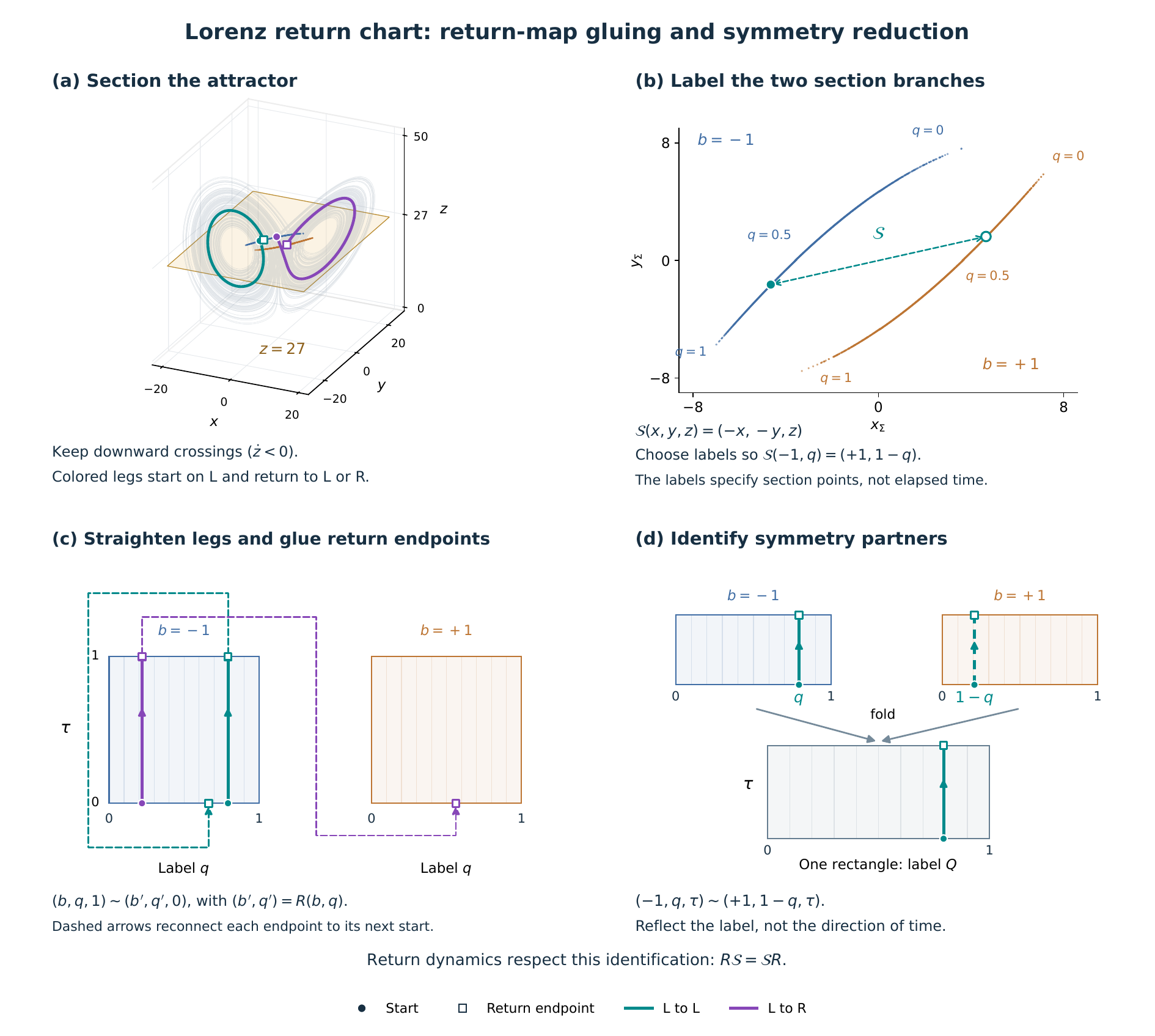}
\caption{\footnotesize Construction of the symmetry-reduced Lorenz return chart.
(a) Downward crossings of $z=27$ define the section. Two numerical
return segments start on the left branch and return to the left
(turquoise) or right (purple).
(b) Oppositely oriented section labels pair $(-1,q)$ with
$(+1,1-q)$ under symmetry.
(c) Normalizing elapsed return time straightens each segment;
dashed arrows join its endpoint to the next starting point,
which represents the same state.
(d) Superposing symmetry partners produces one rectangle without
reversing time. Return-map gluing and symmetry folding are distinct
operations. Panels (a)--(b) show numerical Lorenz geometry;
(c)--(d) illustrate the construction. The illustrative labels differ
from the numerical display labels described below.}
\label{fig:lorenz-return-chart-geometry}
\end{figure}

\paragraph{Return chart and symmetry reduction.}
Figure~\ref{fig:lorenz-return-chart-geometry} illustrates the construction.
Successive downward crossings of
$
\Sigma=\{(x,y,z)\in X:z=27,\ \dot z<0\}
$
divide a trajectory into return segments. Let $p_b(q)$ denote a
starting section point, where $b=\pm1$ labels its branch and
$q\in[0,1]$ labels the point within that branch.  We orient them so that
\be
p_{+1}(1-q)=\mathcal S p_{-1}(q),
\qquad \mathcal S(x,y,z)=(-x,-y,z).
\label{eq:icf-symmetry-labels}
\ee
If $r_b(q)$ is the first-return time, the segment is represented by
\be
x_0=S^{\tau r_b(q)}p_b(q),
\qquad 0\leq\tau<1.
\ee
Holding $q$ fixed and rescaling elapsed time to $\tau$ straightens
each segment into a vertical line. The return map $R$ joins its
endpoint to the next starting point:
\be
(b,q,1)\sim(b',q',0),
\qquad (b',q')=R(b,q).
\label{eq:icf-return-gluing}
\ee
The joined endpoints represent the same physical state; distinct
starting points are not thereby identified.

Because $\mathcal S$ commutes with the flow, symmetry partners have
equal return times and symmetry-related return points. We therefore
superpose the two rectangles by
\be
(-1,q,\tau)\sim(+1,1-q,\tau).
\label{eq:icf-symmetry-fold}
\ee
Unlike return-map gluing, this identifies distinct symmetry-related
states. Time runs forward on both branches. For the centered $x$
observable and the ideal bands used here, which exclude zero,
symmetry changes the sign of the filtered observable but preserves
its magnitude. In this chart, LR gives one reduced vertical line,
while the LLR/LRR pair shares three.

\paragraph{Numerical labels and rendering.}

For the numerical frequency stack, each trajectory segment between
successive section crossings was assigned a horizontal label $q$.
We first separated the segments into left- and right-lobe groups,
according to whether their mean $x$ coordinate was negative or positive.
Within the left-lobe group, segments were ordered by increasing
$y_\Sigma$ at their starting section crossing; within the right-lobe
group, they were ordered by decreasing $y_\Sigma$. These opposite
orderings account for the Lorenz symmetry, which sends
$y_\Sigma$ to $-y_\Sigma$.

Each ordered list was then assigned evenly spaced labels
$q\in[0,1]$. The two lists were displayed over the same horizontal
interval, rather than side by side, to superpose symmetry-related
segments. Because the lists come from a finite trajectory, this
symmetry matching is approximate. Thus $q$ records the position
within an ordered list, not a physical distance or a complete
coordinate for the section state. Its numerical values differ
from the illustrative labels in
Figure~\ref{fig:lorenz-return-chart-geometry}.

Every point on a segment inherits its starting label $q$.
Its vertical coordinate $\tau$ is the elapsed time since the starting
crossing divided by that segment's return time, increasing from zero
to one on both branches.

Filter coefficients were computed without spatial averaging.
For the $260\times180$ display grid, 260 representative return
segments were selected across the ordered labels. Each $\tau$-cell
was assigned the magnitude at the nearest sampled phase on its
selected segment. This nearest-neighbor selection uses chart labels
and return phase, not distance in Lorenz state space. The rendering
subsamples the computed values without averaging or interpolating them.

\paragraph{Cross-section frequency maps.}
Panels (c)--(e) of Figure~\ref{fig:lorenz-icf} instead evaluate the
filtered observable only at downward crossings of $z=27$ with
$x>0$. Crossings were refined by cubic Hermite interpolation,
using the Lorenz vector field for the endpoint derivatives,
and a scalar root solve with absolute time tolerance $10^{-11}$.
Here the filters use the full $0.02$ sampling resolution and
a half-window of $1000$ time units ($M=50{,}000$ and
$100{,}001$ kernel samples), with trapezoidal endpoint weights.
Only crossings in $[1000,5000]$ have complete windows, giving
$2628$ initial conditions. Complex coefficients were linearly
interpolated in time to the refined crossings before taking
magnitudes. The crossings were ordered by their $x$ coordinates
and assigned evenly spaced labels $q\in(0,1)$, without folding
the two branches. This label differs from the return-chart
label used in panel (a).

The $301$ frequency centers satisfy
$\omega/(2\pi)=0.25,0.252,\ldots,0.85$.
All three spectral filters have unit peak and equal integrated
squared gain. Their angular widths are
$\Delta\approx0.314159$, $\sigma\approx0.354491$, and
$\gamma=0.4$ for Shannon, Gabor, and Laplace, respectively.
Thus the Lorentzian used in these maps is
$g_\gamma(\theta,\omega)=\gamma^2/[(\theta-\omega)^2+\gamma^2]$,
with time kernel $(\gamma/2)e^{-i\omega t}e^{-\gamma|t|}$.
This unit-peak normalization differs by the factor $\gamma/2$
from the Lorentzian pair in Figure~\ref{fig:filters-wavelets-upo}c.
No additional normalization of the discrete kernel sum was applied.
The maps use a shared linear color scale, saturated above the
$99.5$th percentile across all three filters, with no spatial
averaging of coefficients.

As a temporal-window check, the half-window was increased from
$1000$ to $2000$ at four frequencies:
$\omega/(2\pi)=0.32$, $1/T_{\mathrm{LLR}}$, $1/T_{\mathrm{LR}}$,
and $0.8$. Across the $1292$ crossings with complete support for
both windows, the norm of the difference of the Shannon
magnitudes, divided by the norm for the longer window, ranged
from $1.09\%$ to $1.49\%$. Gabor and Laplace differences were
below $10^{-14}$ in relative norm. At the LR frequency, changing
the quadrature spacing from $0.02$ to $0.04$ on the same
trajectory changed the complex coefficients by less than
$0.19\%$ in relative norm for each filter.

\subsection{Rayleigh-Benard Convection}
The numerical experiments use a direct numerical simulation (DNS) of two-dimensional Rayleigh--B\'enard convection from \emph{The Well} dataset \cite{ohana2024well}. The simulations were generated by Rudy Morel using the Dedalus spectral PDE framework \cite{burns2020dedalus}. We consider the case with Rayleigh number $Ra=10^7$ and Prandtl number $Pr=1$, discretized on a $512\times128$ grid with uniformly spaced horizontal points and Chebyshev nodes in the vertical direction. The selected validation file contains five trajectories, each comprising $200$ snapshots of the buoyancy, pressure, and velocity fields over the nominal nondimensional interval $0\leq t\leq50$; the stored record ends at $t=49.749401$. Throughout this work we analyze trajectory~4 (zero-based indexing).
\subsubsection{Rayleigh--B\'enard data, filtering, and numerical checks}
\label{sec:rbc-computation}

\paragraph{Data and spatial regions.}
We use trajectory~4 (zero-based indexing) from the validation file
\texttt{rayleigh\_benard\_valid\_Rayleigh\_1e7\_Prandtl\_1.hdf5}
in The Well \cite{ohana2024well}. The two-dimensional Boussinesq
simulation was generated with Dedalus \cite{burns2020dedalus} on a
horizontally periodic domain $0\leq x\leq4$, $0\leq z\leq1$.
The upper and lower walls are no-slip, with fixed buoyancy zero and one,
respectively. The stored fields contain $512\times128$ spatial samples
on a Fourier--Chebyshev grid, uniform horizontally and nonuniform
vertically, and $200$ snapshots extending from $t=0$ to $49.749401$.
The snapshot spacing is approximately $0.25$, with small variations.

The original sampling masks were constructed using the file's legacy
coordinate labels, which assign uniformly spaced values to both axes.
In these labels, the cell and plume regions were selected as
$[0.3,0.7]\times[0.3,0.7]$ and
$[1.6,2.4]\times[0.4,0.6]$, respectively.
We retain these sample selections. In physical coordinates, the
selected cell points span approximately
$[0.305,0.695]\times[0.217,0.783]$, and the plume points span
$[1.602,2.391]\times[0.349,0.651]$.
Regional averages give equal weight to the selected sample points;
they are not physical-area averages. 
\paragraph{Time records and frequency convention.}
We exclude the initial convection onset stage by restricting the analysis
to $t\ge20$. The three diagnostics use different subintervals of the
remaining record, as specified below.
All frequencies in Figure~\ref{fig:rbc-consolidated} are angular
frequencies: the kernel carrier is $e^{-i\omega\tau}$.
The local temporal mean is subtracted separately for each record.
\begin{center}
\begin{tabular}{lrrl}
\hline
Diagnostic & Native time interval & Samples & Treatment of time \\
\hline
Regional responses & $20.000353$--$49.749401$ & 120 & Native quadrature \\
Global FFT & $30.000763$--$49.749401$ & 80 & Cubic resampling \\
Four-filter comparison & $25.000078$--$49.749401$ & 100 & Linear resampling \\
\hline
\end{tabular}
\end{center}
The global FFT is computed at every spatial sample point after uniform
resampling, pointwise temporal-mean subtraction, and Hann windowing.
The resulting one-sided, window-energy-normalized Fourier powers are
averaged with equal weight over the spatial sample points.
The original cycles-per-time axis is converted to angular frequency
$\omega$ by multiplication by $2\pi$. The plotted ordinate is a
discrete Fourier power, not a density per unit angular frequency,
and is therefore unchanged by this relabeling. Its dominant bin is
at $\omega=0.628362$; the weaker feature near $9.73961$ has approximately
$0.00106$ of the dominant power.
\paragraph{Regional Shannon responses.}
Let $b'=b-\overline b$ denote the buoyancy fluctuation relative to the
pointwise sample mean on the relevant record. The regional curves are
computed from the finite-record estimate
\be
\phi^{\mathrm{rec}}_{\omega,\Delta}(x,z;t_0)
:=\int_{t_a}^{t_b}
e^{-i\omega(s-t_0)}
\frac{\sin[\Delta(s-t_0)]}{\pi(s-t_0)}
b'(x,z,s)\,ds,
\label{eq:rbc-finite-shannon}
\ee
with the removable singularity assigned its limiting value
$\Delta/\pi$. For panels (c,d) in figure \ref{fig:rbc-consolidated}, this integral is evaluated by the
trapezoidal rule on the native time samples, at
$t_0=34.750595$ and $\Delta=0.05$, for centers from zero to four in steps
of $0.01$. For a region $D$, panel (c) displays
\be
Q_D(\omega)
:=\frac{\left\langle
|\phi^{\mathrm{rec}}_{\omega,0.05}(\cdot;t_0)|^2
\right\rangle_D}
{\left\langle |b'|^2\right\rangle_{D,\mathrm{record}}},
\label{eq:rbc-regional-response}
\ee
where the brackets denote arithmetic averages over the indicated grid
points and, in the denominator, time samples. Panel (d) displays
$$Q_D(\omega)/\max_\omega Q_D(\omega).$$ These are squared filter responses
relative to a reference mean square, not a partition of the variance.
The scanned filters overlap, and the numerator is evaluated at one
reference time. The approximately $29.75$-long record has nominal
angular Fourier spacing $2\pi/(t_b-t_a)\simeq0.211$; scanning more
finely does not supply correspondingly finer independent resolution.
In particular, the period $2\pi/0.16\simeq39.3$ exceeds this record.
\paragraph{Time-evolving four-filter calculation.}
Panels (e)--(l) of Figure~\ref{fig:rbc-consolidated} use
$\Delta=0.20$. The 100 stored samples are linearly interpolated
onto uniformly spaced times $t_n$, with
$\delta t=0.2500687$. The last resampled time lies slightly beyond
the available record and is assigned the final snapshot's value.
The displayed interval contains 40 samples from $40.004198$ to
$49.756876$, with the snapshot shown at $t=45.005571$.

At each spatial sample point, the filtered observable is approximated by
\be
\phi^{\mathrm{rec}}_{\omega,\Delta}(x,z;t_n)
=
\delta t\sum_{\ell=0}^{99}
\psi_{\omega,\Delta}(\tau_\ell)\,
b'(x,z;t_{n+\ell-50}),
\qquad
\tau_\ell=(\ell-50)\delta t,
\ee
where
\be
\psi_{\omega,\Delta}(\tau)
=
e^{-i\omega\tau}
\frac{\sin(\Delta\tau)}{\pi\tau},
\qquad
\psi_{\omega,\Delta}(0)=\frac{\Delta}{\pi}.
\ee
Samples outside the available record are set to zero.
The kernel therefore uses lags from approximately $-12.50$ to
$12.25$. Near the end of the record, part of the averaging window
extends beyond the available observations, which can affect
the filtered response. The finite wavelet convolution is computed through multiplication in the discrete Fourier domain followed by an inverse FFT.
In the main text and figure, $\phi_{\omega,\Delta}$ denotes this
finite-record estimate.

The four-filter sum $R$ is defined in
\eqref{eq:rbc-four-filter-sum}. Taking twice the real part adds
the conjugate negative-frequency contribution for each filter.
The selected bands are not disjoint: the band centered at $0.16$
overlaps its negative-frequency reflection, while those centered
at $0.61$ and $0.97$ overlap on $[0.77,0.81]$.
Together with finite-record truncation, this means that $R$ is
a four-filter approximation, not an exact orthogonal reconstruction.
Its purpose here is to capture the dominant coherent patterns,
rather than reproduce every component of the DNS field.
\paragraph{Spatial pattern agreement.}
We quantify agreement between the DNS fluctuation $b'$ and the
four-filter approximation $R$ using the Pearson correlation.
At each displayed time,
\be
r(t)
:=
\frac{
\displaystyle\sum_p
[b'_p(t)-\overline{b'}_{\mathrm{sp}}(t)]
[R_p(t)-\overline R_{\mathrm{sp}}(t)]
}{
\displaystyle
\left(
\sum_p[b'_p(t)-\overline{b'}_{\mathrm{sp}}(t)]^2
\sum_p[R_p(t)-\overline R_{\mathrm{sp}}(t)]^2
\right)^{1/2}
},
\ee
where $p$ indexes the spatial sample points and
$\overline{b'}_{\mathrm{sp}}(t)$ and
$\overline R_{\mathrm{sp}}(t)$ are their respective arithmetic
spatial means. The correlation lies between $-1$ and $1$;
values near $1$ indicate strong similarity of the spatial patterns.
Because it is unchanged by positive rescaling or constant offsets,
this measure assesses spatial organization rather than absolute amplitude.

The pooled correlation applies the same definition to all
space--time samples jointly, subtracting a single mean from each
pooled array. It is not the average of $r(t)$.
For $\Delta=0.20$, the pooled correlation is $0.880405$, with
$r(t)\in[0.848699,0.922476]$ over the displayed interval.
Repeating the calculation with $\Delta=0.15$, using the same record,
centering, and resampling, gives a pooled correlation of $0.874036$.
Both bandwidths therefore yield strong spatial agreement with
the DNS, supporting the ability of the selected wavelet components
to capture the dominant evolving patterns.

\subsection{Sleep-spindle analysis and detection benchmark}
\label{sec:sleep-spindle-methods}

We distinguish the illustrative multi-lead DREAMS analysis from the
quantitative single-lead NapEEG detector comparison. The former reveals
the temporal and geometric structure of individual episodes; the latter
compares a fully specified detection rule with released classical and
neural-network implementations on the same recordings.

\subsubsection{DREAMS data and multi-lead wavelet analysis}

\paragraph{Data and observables.}
We use the DREAMS Sleep Spindles Database \cite{DevuystDREAMS},
which contains eight 30-minute polysomnographic excerpts and supplied
central-channel spindle annotations. Figure~\ref{fig:sleep-spindles-compound}
and the traces in Figure~\ref{fig:koopman-schematic-spectra}h
use \path{excerpt1.edf}, with three simultaneous EEG leads:
frontal FP1-A1, central C3-A1, and occipital O1-A1. Each lead contains
180,000 samples at 100~Hz, so $\delta t=0.01$~s. All times are measured
from the beginning of the excerpt. The three leads share reference A1;
they are not independent measurements of three isolated neural sources.

Stored values are converted to microvolts using the calibration in the
EDF header. The central signal agrees with the independently supplied
ASCII export to within $5.0\times10^{-5}~\mu\mathrm V$.
For each lead $a$, the observable $f_a(t_n)$ is its voltage minus its
sample mean over the complete 1,800-s record. We apply no additional
bandpass or notch filter, artifact removal, or amplitude standardization
before the wavelet calculation. The source recordings and annotations
are distributed by the University of MONS--TCTS and Universit\'e Libre
de Bruxelles/CHU de Charleroi Sleep Laboratory under CC BY-NC-ND~3.0.

\paragraph{Gabor filtering.}
We use the Gaussian spectral filter and Gabor kernel of
Section~\ref{sec:kernel}, normalized to unit spectral peak, with
$\eta=2\pi~\mathrm{rad\,s^{-1}}$. Thus $\eta/(2\pi)=1$~Hz is the
Gaussian spectral standard deviation, not a hard cutoff. The kernel is
\be
\psi_\eta(\tau,\omega)
=
\frac{\eta}{\sqrt{2\pi}}
e^{-i\omega\tau}e^{-\eta^2\tau^2/2}.
\ee
For each lead, the finite-record estimate is
\be
\phi^{\mathrm{rec}}_{a,\omega,\eta}(t_n)
:=
\delta t\sum_{\ell=-L}^{L}
\psi_\eta(\ell\delta t,\omega)\,
f_a(t_n+\ell\delta t),
\qquad
L=800.
\label{eq:spindle-wavelet-average}
\ee
The sum uses native EEG samples and observations up to 8~s before and
after each evaluation time. It is evaluated on the full record before
selecting the displayed intervals; only times with the complete
observation window available are used. No additional normalization of
the discrete sum is applied. In the main text and figure,
$\phi_{a,\omega,\eta}$ denotes this numerical estimate.

The frequency scan contains 33 centres,
$\omega/(2\pi)=6,6.5,\ldots,22$~Hz. Frequency maps display
$|\phi_{a,\omega,\eta}|$ at 0.05-s intervals, with a common linear colour
scale across leads and displayed episodes. This reduction in display
sampling occurs after filtering; the EEG is not first resampled.
The real oscillatory component is shown as
$u_a(t)=2\operatorname{Re}\phi_{a,\omega,\eta}(t)$.
It is a frequency-localized contribution, not a reconstruction of the
entire EEG.

\paragraph{Annotated episodes and delayed coordinates.}
The 410--453~s interval was selected to illustrate recurring activity
around a strong central-channel Gabor response marked by both experts;
it is not a randomly selected validation interval.
Overlapping annotations from either expert are combined to define
the displayed intervals A--D:
422.69--423.69, 437.35--438.46, 440.77--441.91, and
443.63--445.09~s, respectively.
A--C overlap both experts' annotations; D is marked by Expert~1 only.
Annotations refer to the central channel and are repeated across the
three columns solely as temporal references.

For the burst-B trajectories in Figure~\ref{fig:sleep-spindles-compound}d,e,
we compare the original delayed observation vector
\be
\mathbf X(t)
=
\bigl(
f_{\mathrm{FP1}}(t),
f_{\mathrm{C3}}(t-0.02),
f_{\mathrm{O1}}(t-0.04)
\bigr)
\label{eq:spindle-delayed-observations}
\ee
with the vector obtained by replacing each $f_a$ by $u_a$, using the
same carrier $\omega=2\pi\times13~\mathrm{rad\,s^{-1}}$ for all leads.
The delays are offsets of two and four native samples. The 0.02-s
increment is approximately a quarter cycle at 13~Hz and separates
phase directions when the simultaneous signals are nearly in phase.
No per-burst recentering or normalization
is used. Original samples are joined by straight lines; cubic
interpolation smooths the filtered curve for display only.

\paragraph{Selection of the additional episode.}
To search for further episodes, the same Gabor analysis was applied
to all three EEG leads in each of the eight excerpts, retaining their
native sampling rates (100~Hz in excerpt~1, 50~Hz in excerpt~3, and
200~Hz in the others). Candidate intervals were selected separately
for each record and lead from the maximum coefficient magnitude over
centres between 11 and 16~Hz. Specifically, on the 0.05-s evaluation
grid we form
\be
\begin{aligned}
s_a(t)
&:=
\max_{\omega/(2\pi)\in\{11,11.5,\ldots,16\}}
|\phi^{\mathrm{rec}}_{a,\omega,\eta}(t)|,\\
z_a(t)
&:=
\frac{s_a(t)-m_a}
{1.4826\,\operatorname{median}_t|s_a(t)-m_a|},
\qquad
m_a:=\operatorname{median}_t s_a(t).
\end{aligned}
\label{eq:spindle-candidate-score}
\ee
The medians use all times with complete temporal support in that record.
We join intervals where $z_a\geq1.5$ across gaps no longer than 0.10~s
and retain intervals lasting 0.5--3~s whose peak satisfies $z_a\geq3$.
This standardization is used only to select candidates; the displayed
coefficients remain in microvolts.

Candidate lists were compared with the supplied annotations and then
inspected in the original EEG and auxiliary eye- and muscle-activity
channels. The event near 939.3~s was selected from this exploratory
inspection, not from an independent test set.
Its frontal-channel candidate interval is 938.90--940.05~s.
The displayed carrier, 12~Hz, is the scan centre with the largest
frontal response at its peak; that same carrier is used for all three
leads. Peak magnitudes are 7.546, 6.904, and
$3.124~\mu\mathrm V$ at 939.30, 939.39, and 939.40~s in the frontal,
central, and occipital leads, respectively.

The candidate interval has no overlap with either
\path{Visual_scoring1_excerpt1.txt} or
\path{Visual_scoring2_excerpt1.txt}, or with
\path{Automatic_detection_excerpt1.txt}.
Its distances from the nearest marked intervals in those three lists
are 11.79, 6.32, and 1.94~s, respectively.
Both experts' scoring covers this part of excerpt~1; the absence is
therefore not caused by an unavailable annotation file or by the
end of Expert~1's scoring at 1,000~s.
These checks establish absence from the supplied lists, not from every
later application of a spindle detector. The episode remains a
spindle-like candidate requiring independent expert review.

\paragraph{Numerical checks and interpretation.}
Direct evaluation of \eqref{eq:spindle-wavelet-average} at 939.30~s
agrees with the convolution implementation to within
$3\times10^{-15}~\mu\mathrm V$ in all three leads.
At the same 12-Hz carrier, changing the Gaussian standard deviation
from 1~Hz to 0.75 or 1.25~Hz retains the frontal event, with peak times
between 939.29 and 939.32~s.
Over the candidate interval, the root-mean-square Gabor magnitudes
in EOG1-A1, EOG2-A1, and EMG1 are approximately 0.28, 0.13, and
0.03 times the frontal EEG value.

\subsubsection{Chaotic sleep models and the periodic-orbit interpretation}
\label{sec:spindle-chaos-literature}

\paragraph{Thalamocortical model evidence.}
Paul, Cauller, and Llano \cite{PaulEtAl2016Chaos} studied a
deterministic, conductance-based circuit comprising a thalamocortical
relay neuron, a thalamic reticular neuron, and a cortical neuron.
Intrinsic ionic currents and reciprocal synaptic interactions generate
the activity without externally applied current. Varying synaptic
conductances produces periodic bursting and irregular firing, with an
intermediate regime that the authors identify as chaotic using phase
portraits, bifurcation diagrams, and positive estimated Lyapunov
exponents. Their interpretation concerns a dynamical mechanism for
sleep--wake transitions, rather than a demonstration of chaos in human
EEG. The model nevertheless shows how internally generated oscillations
and irregular dynamics can arise within the same thalamocortical circuit.

Foroutannia et al. \cite{ForoutanniaEtAl2021Chaos} connect this
possibility more directly to spindle activity. Their model includes
cortical excitatory and inhibitory neurons and thalamic relay and
reticular neurons, and generates slow up--down oscillations and fast
and slow spindles. They analyze spindle power, bifurcation diagrams,
and phase-space attractors as synaptic coupling changes. Their
Figure~4(a) explicitly illustrates a chaotic attractor, contrasted with
a limit cycle and an equilibrium at other coupling strengths in
Figures~4(b,c). They report that increasing fast--slow spindle activity
is associated with a tendency toward chaotic dynamics. Thus spindle
activity is considered within a model exhibiting chaotic-attractor
dynamics, not solely within a regular oscillatory regime. This is
model-based support for the coexistence of organized spindle-frequency
activity and dynamical irregularity, indicating importance of
the periodic orbits organizing individual spindle episodes.

\paragraph{Scope of the supporting literature.}
Postnova's review \cite{Postnova2019SleepModels} places chaotic
sleep--wake transitions among predictions of cellular sleep models
and emphasizes the need to connect those models to population-level
activity and EEG. More recently, Scibilia and Fortuna
\cite{ScibiliaFortuna2026Hyperchaos} reported chaotic and hyperchaotic
regimes in reduced sleep-regulation models, including regions with
two positive Lyapunov exponents. Their focus is sleep fragmentation
and state transitions, not individual spindle oscillations. These
studies establish a broader modeling context.

\paragraph{Connection to the present observations.}
The additional hypothesis here concerns the organization of transient
oscillations within such dynamics. Proposition~\ref{prop:finite-shadowing-wavelet}
shows how a sufficiently long, close passage near a resonant periodic
orbit produces a wavelet response approximating an orbit Fourier
harmonic. If that harmonic is appreciable in the measured observable,
repeated approaches to and departures from the orbit can provide a
mechanism for recurrent episodes of coherent oscillation. The growth,
organized rotation, and decay seen in the multi-lead spindle responses
are consistent with this mechanism and motivate its investigation in
thalamocortical models.

The EEG observations do not by themselves identify a UPO: the full
physiological state is unavailable, and narrowband filtering itself
favors loop-like trajectories. Likewise, a broadband spectrum estimated
from a finite record does not alone establish deterministic chaos or
the spectral type of the Koopman operator. Our interpretation therefore
combines prior model evidence for chaotic spindle-related dynamics with
observed fleeting coherence to formulate a mechanistic hypothesis.
A direct model-level test would locate spindle-frequency periodic
orbits, determine their stability, and compare nearby trajectory
passages with the corresponding wavelet responses.

\subsubsection{NapEEG spindle-detection benchmark}
\label{sec:napeeg-benchmark}

\paragraph{Cohort, signal, and reference annotations.}
We evaluated agreement with the public NapEEG spindle annotations
\cite{MeiEtAl2018NapEEG,MeiEtAl2017Spindles}. The available raw-data collection contained 40 recordings
from 20 participants. Six available recordings were removed by the authors'
published quality-exclusion list, and four lacked a corresponding public
manual-annotation file. The resulting cohort comprised 30 recordings from
17 participants; no recording was selected on the basis of detection
performance. The six quality exclusions were both recordings of participants
26 and 27, participant 12 on day 1, and participant 20 on day 2. The four
missing-annotation exclusions were participant 14 on day 1, participant 25
on day 1, and both recordings of participant 30. Thus this is the available,
eligible public cohort, not a claim to reproduce the complete cohort in the
original publication. The record manifest retains file identifiers and
checksums.

Every detector received the same complete C3 signal with acquisition
reference TP9, calibrated to microvolts using the BrainVision header, at
the native sampling rate of 1000~Hz. There was no added independent-component
analysis, rereferencing, hypnogram gating, or artifact-based selection of
time intervals. Detector-specific internal preprocessing is specified below.
Only the interval $[300,T-100)$~s of a recording of duration $T$ was scored,
following the source analysis's edge exclusions. This left 704.969 scored
minutes. Detection was performed on the full recording before evaluation
clipping; in particular, the Gabor normalization used the full supported
recording, not only the scored interval.

The manual labels mark spindle occurrences identified using more than three
of the six leads F3, F4, C3, C4, O1, and O2. They do not supply measured
event durations. Following the original annotation-processing code, a mark
at time $t_j$ was assigned the reference interval
$[t_j-0.5,t_j+1.5)$~s. The exported onset was verified to be the original
manual mark, so this shift was applied only once. All labels containing
the case-insensitive string ``spindle'' were retained without consolidation
or adjustment of their times. The primary scoring interval contained
2080 nonempty clipped reference intervals. Consequently, the following
scores measure agreement with these assigned reference windows, not
onset/offset accuracy or physiological ground truth. A single C3--TP9 input
and a multilead reference criterion also constitute a domain/label mismatch
shared by the compared single-lead methods.

\paragraph{KoopmanWaveletGabor amplitude candidates.}
KoopmanWaveletGabor uses the Gabor average and robust amplitude score in
equations~\eqref{eq:spindle-wavelet-average}
and~\eqref{eq:spindle-candidate-score}, with Gaussian spectral standard
deviation 1~Hz ($\eta=2\pi~\mathrm{rad\,s^{-1}}$) and carriers
$\nu\in\{11,11.5,\ldots,16\}$~Hz. The record mean was subtracted first. In
\eqref{eq:spindle-wavelet-average}, the native sampling requires
$\delta t=0.001$~s and $L=8000$, preserving the same 8-s half-window.
The peak-normalized kernel was sampled at the native rate, truncated to
$[-8,8]$~s, and applied by linear FFT convolution with the quadrature factor
$1/f_s$. Magnitudes were linearly interpolated to a 0.05-s grid. At each
grid time the amplitude was the maximum across the eleven carriers.
Its reference median and $1.4826$ times its median absolute deviation were
computed over $[8,T-8)$; the latter was bounded below by machine epsilon.
The saved implementation stored the amplitude bank and standardized score
in single precision, with filtering performed in double precision.

Candidates were contiguous grid runs with score $z\geq1.5$. Runs separated
by at most 0.1~s were joined before retaining events of duration 0.5--3~s
with maximum score at least 3. The event interval was half-open, from its
first grid time to one grid step after its last sample. The original peak
time was the first maximum of $z$ in that interval. Both additional gates
below accepted or rejected these complete candidates; neither gate changed
their boundaries or peak times.

\paragraph{Demodulated phase concentration.}
For a candidate peak $t_p$, let $J_p=[t_p-0.25,t_p+0.25]$~s. Using the
complex filtered signal $\phi_\nu$ at native sampling times, we first chose
the carrier with the largest mean magnitude in this window,
\begin{equation}
 \nu_p=\mathop{\mathrm{arg\,max}}_{\nu\in\{11,11.5,\ldots,16\}}
 \frac{1}{0.5}\int_{J_p}|\phi_\nu(s)|\,ds .
 \label{eq:napeeg-carrier-selection}
\end{equation}
Ties were resolved by the first, lowest-frequency carrier. The phase score
was then
\begin{equation}
 R_p=\frac{\left|\int_{J_p}\phi_{\nu_p}(s)
                   e^{-2\pi i\nu_p s}\,ds\right|}
              {\int_{J_p}|\phi_{\nu_p}(s)|\,ds} .
 \label{eq:napeeg-phase-concentration}
\end{equation}
A zero denominator gave $R_p=0$. Integrals were evaluated as the exact
integrals of the piecewise-linear interpolants of the native-sample
demodulated signal and magnitude, using cumulative trapezoidal integrals
and fractional-sample endpoints. This is an amplitude-weighted
concentration of demodulated phase, bounded by one; the carrier was selected
by amplitude, not by maximizing $R_p$. The displayed variant required
the strict inequality $R_p>0.90$ and full kernel-plus-phase-window support,
$t_p\in[8.25,T-8.25)$. The 0.5-s phase test was applied at the original
amplitude peak, not throughout the complete candidate. This tests phase
coherence, not constant amplitude: $R_p=1$ can also occur for
$\phi_{\nu_p}(s)=A(s)e^{2\pi i\nu_p s}$ with a changing positive envelope
$A$. It is therefore a phase-based diagnostic of approximately harmonic
evolution.

\paragraph{Raw-spectrum background test.}
The second gate used the unfiltered, mean-subtracted EEG. Native-rate 1-s segments, advanced by nominal 0.05-s steps, were
individually mean-subtracted and multiplied by three orthonormal, symmetric
discrete prolate spheroidal sequence tapers with time--bandwidth product
$NW=2$. An equally weighted mean of their squared Fourier magnitudes,
multiplied by $2/f_s$, estimated the one-sided power spectral density.
The DFT length was four times the segment length, giving a 0.25-Hz
frequency grid; zero padding interpolated the spectrum rather than
increasing its independent frequency resolution. Segment times were the
midpoints of their sampled endpoints.

For each segment, least squares fitted $\log P(\nu)$ against
$1$ and $\log\nu$ on the two flank bands 5--8 and 19--23~Hz.
The intercept was corrected by subtracting
$\operatorname{digamma}(3)-\log 3$, as in the saved implementation.
Exponentiating the fitted line defined the background $B(\nu)$.
Among actual local maxima of the raw PSD in 11--16~Hz, we selected the
largest ratio $P(\nu)/B(\nu)$; a segment without such a maximum received
ratio zero. Local maxima were required to exceed the preceding frequency
bin and equal or exceed the following bin. This independently selected raw
spectral peak need not equal the Gabor carrier in
equation~\eqref{eq:napeeg-carrier-selection}.

An event passed if $10\log_{10}(P/B)\geq6$~dB, equivalently
$P/B\geq10^{0.6}\simeq3.9811$, persisted for at least 0.5~s inside its
unchanged amplitude interval. Persistence was the duration of contiguous
passing time cells, whose edges were the midpoints between consecutive
spectrum times, clipped to the event interval. No gaps were joined in
this test. Thus the spectral estimation window was 1~s, while the required
persistence was 0.5~s.  All 4576 full-record amplitude candidates
were reconsidered, including candidates rejected by earlier phase cutoffs.

\paragraph{Comparator implementations.}
Comparisons used released implementations with fixed settings, not
reimplementations adjusted to NapEEG labels. The expanded comparison
contains KoopmanWaveletGabor and 15 released comparators. SUMO used its official pretrained
\texttt{final.ckpt} model \cite{KaulenEtAl2022SUMO}, repository commit
\texttt{1f1a61c1f576245c}\allowbreak\texttt{b82be39e7548fba4fda79db5}, with the checkpoint
checksum recorded in the analysis manifest. Its official preprocessing
applied sequential tenth-order Butterworth high- and low-pass filters
at 0.3 and 30~Hz in second-order-section, forward/backward form
(padding length 30), polyphase resampling to 100~Hz, and whole-record
zero-mean/unit-population-standard-deviation normalization. The model used
42-sample logit smoothing and softmax argmax classification, with ties
assigned to background. Positive contiguous model samples defined events;
no extra event-duration or gap rule was added. Inference used PyTorch
2.12.0 and no fine-tuning or training on NapEEG.

SUMOv2 used the released pretrained checkpoint and inference code
\cite{GriegerEtAl2026SUMOv2,SUMOv2Software}, repository commit
\texttt{032a185b8d87225c}\allowbreak\texttt{49ac8dbb1d1501ad5efb3c2d}.
Its preprocessing converted microvolts to volts, applied the released
order-10 second-order-section high-pass and low-pass filters at 0.3 and
30~Hz in forward/backward form with default padding, and resampled to
100~Hz. Unlike SUMO, it used whole-record median/interquartile-range
\texttt{RobustScaler} normalization and clipping to $[-20,20]$.
The released prediction path used 42-sample logit smoothing and softmax
argmax classification. Its event conversion merged a neighboring pair
only when both events were shorter than 0.3~s and their gap was shorter
than 0.1~s, then retained durations 0.3--2.5~s. The released vectorized
merging operation was retained, not replaced by repeated merging.
Inference used the whole-record option, float32 CPU evaluation, and
PyTorch 2.12.0, with no fine-tuning or stage gating. The published pipeline
uses N2 blocks; this is therefore a transfer of its released checkpoint
and inference implementation, not a reproduction of the end-to-end
published protocol. A synthetic 60-s comparison of the direct prediction
path with the released Lightning prediction path was bitwise identical;
preprocessing and event-conversion checks also passed. All 30 recordings
completed with finite preprocessing, logits, probabilities, and event
boundaries. An empty-positive-mask guard was included for robustness,
but was not used by any recording in this cohort.

YASA 0.8.1 \cite{VallatWalker2021YASA,YASASpindlesDocumentation} used spindle band 12--15~Hz, broad band
1--30~Hz, event duration 0.5--2~s, minimum distance 500~ms, and thresholds
0.2 for relative power, 0.65 for correlation, and 1.5 for RMS amplitude.
Both \texttt{multi\_only} and \texttt{remove\_outliers} were false, and no
hypnogram was supplied. Its native input-amplitude check was retained.
It rejected nine recordings before filtering because their trimmed standard
deviation exceeded its permitted range $0.1<\mathrm{SD}<1000~\mu\mathrm V$.
The all-30 YASA result below is explicitly an \emph{operational} result:
these nine returns contributed no predictions and their reference events
remained in the denominator. They were not interpreted as recordings
without spindles, silently dropped, or corrected by rescaling the EEG.

Eleven comparators used Wonambi 7.17 \cite{WonambiSoftware}.
Each was invoked through \texttt{DetectSpindle}, with the following
unmodified defaults.
These identify the tested software implementations, not original-author
code. The package internally subtracts the record mean; no additional
preprocessing or resampling was supplied.

\begin{itemize}
\item \texttt{Moelle2011}: 12--15~Hz Remez filter (rolloff 1.7~Hz,
      duration 2.36~s), 0.2-s moving RMS and flat smoothing, threshold
      mean $+1.5$ standard deviations, duration 0.5--3~s. The package's
      function cites M\"olle et al. (2002), despite its method identifier.
\item \texttt{Lacourse2018}: 11--16~Hz order-20 and 0.3--30~Hz order-5
      filters; 0.3-s feature windows at 0.1-s steps; relative power against
      4.5--30~Hz with a 2-s FFT; 30-s normalization using the 10th--90th
      percentile range; 0.3-s left-flat smoothing. The absolute-power,
      relative-power, covariance, and correlation thresholds were
      1.25, 1.6, 1.3, and 0.69, respectively; duration was 0.3--2.5~s.
\item \texttt{Ray2015}: order-4 filtering at 0.3--35~Hz, complex
      demodulation at 13.5~Hz, order-4 5-Hz low-pass filtering,
      $2/13.5$-s triangular smoothing, and 60-s normalization.
      Detection/selection thresholds were 2.33/0.1 and the minimum interval
      was 0.25~s. The package converts its default duration
      $(0.49,\mathrm{None})$ to $(0.49,10)$~s at execution.
\item \texttt{Wamsley2012}: the package's complex-Morlet transform
      with \texttt{fb=13.5}, \texttt{fc=0.5},
      \texttt{fc\_scaled=13.5}, and support extending six Gaussian
      envelope standard deviations on each side, followed by its
      $[\operatorname{Re}(w^2)]^2$ statistic and 0.1-s flat smoothing;
      threshold 4.5 times its mean, duration 0.3--3~s.
\item \texttt{Nir2011}: order-2 9.2--16.8~Hz filtering, Hilbert magnitude,
      and the package's Gaussian smoothing argument 0.04 (in samples,
      not seconds). Detection/selection thresholds were mean plus 3/1
      standard deviations, joining tolerance 1~s, and duration 0.5--2~s.
      The package implementation was not modified to reinterpret its
      smoothing argument.
\item \texttt{Martin2013}: 11.5--14.5~Hz Remez filtering (rolloff
      1.1~Hz, duration 2.56~s), 0.25-s moving RMS at 0.25-s steps,
      threshold at its 95th percentile, duration 0.5--3~s.
\item \texttt{Ferrarelli2007}: 11--15~Hz Remez filtering (rolloff
      0.9~Hz, duration 2.56~s), the package envelope-peak/trough selection,
      detection multiplier 8 and selection multiplier 2, duration
      0.3--3~s. The selection multiplier acts on the package's
      120-bin histogram-maximum threshold, not on an assumed standard
      deviation.
\item \texttt{FASST} and \texttt{FASST2}: order-4 11--18~Hz
      Butterworth filtering, with the detection threshold set to the
      90th percentile of the signed bandpass signal before rectification
      or RMS calculation. FASST used absolute amplitude; FASST2 used
      0.1-s moving RMS. Both used 0.1-s flat smoothing and checked
      durations 0.4--1.3~s before merging events separated by less than
      1~s. Consequently, final merged events can exceed 1.3~s; no added
      post-merging duration filter was applied.
\item \texttt{UCSD}: a real-wavelet bank at 10--16~Hz in 0.5-Hz
      steps, with \texttt{dur=1}, detection \texttt{width=0.5},
      \texttt{win=0.5}, and selection \texttt{width=0.2},
      \texttt{win=0.2}. Detection and selection thresholds were
      median plus 2 and 1 standard deviations, respectively; the
      power-ratio cutoff was 0.5 and duration was 0.3--3~s.
\item \texttt{Concordia}: order-2 10--16~Hz Butterworth filtering,
      0.2-s moving RMS and flat smoothing, detection threshold mean
      plus 3 standard deviations, upper threshold mean plus 10 standard
      deviations, selection threshold mean plus 1 standard deviation,
      joining tolerance 0.2~s, and duration 0.5--3~s.
\end{itemize}
UCSD and Concordia were evaluated using the implementations
distributed with Wonambi \cite{WonambiSoftware}, with the
settings listed above.
Except for Nir's and Concordia's joining tolerances and Ray's and
FASST/FASST2's minimum intervals just stated,
the Wonambi joining-tolerance and minimum-interval defaults were zero;
cross-channel merging was false. Full parameter dictionaries and software
source hashes were saved. The standard-detector environment used NumPy
2.4.6 and SciPy 1.15.0; the SUMO environment used NumPy 1.26.2 and SciPy
1.15.0. A compatibility alias from \texttt{scipy.signal.tukey} to
\texttt{scipy.signal.windows.tukey} did not alter the window calculation.
The six Wonambi methods added to the initial comparison completed all
180 recording--method runs; the subsequent FASST, FASST2, UCSD, and
Concordia extension completed another 120. Intermediate transforms
were checked for finite values; numerical failures were not recoded as
successful zero-event runs.

DETOKS used the author code \cite{ParekhEtAl2015DETOKS}, revision
\begin{quote}\small\ttfamily
0545b1e386a73badb15a1f28fd3bc0986b8609d4
\end{quote}
Its released demonstration settings were transferred unchanged to the
full calibrated native-1000-Hz signal. There was no extra centering,
amplitude scaling, resampling, or chunking. The three regularization
weights were $(0.6,7,8)$, with $\mu=0.5$, $d=2$, 30 iterations,
and the demonstration's nominal 1-Hz setting
\texttt{fc=1/(fs/2)}. The STFT length was
$2^{\lceil\log_2 f_s\rceil}=1024$, with \texttt{M=4} and
\texttt{K=2}. The recovered oscillatory component was filtered with the
released order-4 11.5--15.5~Hz Butterworth forward/backward filter;
the discrete Teager operator threshold was 0.03 and accepted spindle
durations were 0.5--3~s. The fixed discrete Teager threshold is
sampling-rate dependent. 

The original MATLAB implementation was run in Octave 10.3.0
with Signal 1.4.8. The supplied \texttt{tvd.cpp} source was
compiled without changing its algorithm, and graphical progress
updates were disabled.

Compatibility adjustments were recorded separately. In particular,
the inverse short-time Fourier transform reconstructs a real-valued
signal, but numerical rounding can leave small imaginary components.
We checked that both the real and imaginary components contained
no infinite or undefined values. The imaginary component was
discarded only when
\[
\max |\operatorname{Im}x|
\leq 10^{-12}\max\{1,\max|\operatorname{Re}x|\},
\]
where $x$ is the reconstructed signal. Thus the permitted imaginary
component is at most $10^{-12}$ for signals with maximum real
amplitude at most one, and at most $10^{-12}$ times that amplitude
for larger signals. 

 Every recording completed with 30 finite
cost values, 30 total-variation calls, and 91 inverse-STFT calls;
the largest observed guarded inverse-STFT ratio was
$1.55\times10^{-16}$ (rounded upward). The total-variation inputs
were exactly real. Synthetic tests and a repeated full-record pilot
verified the compatibility path, and the final pilot reproduced its
saved event boundaries and cost values exactly. The completion
certificate records source, runtime-overlay, input, and prediction
hashes for all 30 recordings before scoring.

\paragraph{Event matching and uncertainty.}
Detection was performed on each complete recording, but evaluation
excluded its first 300~s and final 100~s, following the source
analysis. Thus, for a recording of duration $T$ seconds, only
the interval $[300,T-100)$ was scored. Predicted events and
reference intervals crossing these boundaries were restricted
to their portions within the scoring window; those lying
entirely outside it were excluded. A detected event and a reference interval were eligible to
match if their overlapping duration was at least 20\% of
the total duration covered by either interval
(intersection-over-union, IoU $\geq0.2$). Each detection and each reference interval could be matched
only once. Among all pairings satisfying the overlap criterion,
we selected one giving the largest total number of matches. With matched pairs denoted TP, unmatched predictions FP,
and unmatched references FN, pooled sensitivity, precision, and $F_1$ were
\begin{equation}
 \frac{\mathrm{TP}}{\mathrm{TP}+\mathrm{FN}},\qquad
 \frac{\mathrm{TP}}{\mathrm{TP}+\mathrm{FP}},\qquad
 \frac{2\mathrm{TP}}{2\mathrm{TP}+\mathrm{FP}+\mathrm{FN}},
 \label{eq:napeeg-agreement-metrics}
\end{equation}
respectively. Counts were pooled before computing ratios; these are not
averages of recording-level $F_1$ scores. Note that ``FP'' denotes an unmatched
prediction under this annotation rule, not a demonstrated physiological
false spindle.

We estimated uncertainty by creating 10,000 alternative participant
samples from the available cohort. Each sample contained the same
number of participants as the original cohort, selected randomly
with repetition allowed. A participant could therefore appear
several times or not at all. All recordings from a participant
were kept together, and their counts were repeated whenever
that participant was selected again.

For each sample, we recalculated the detection scores from the
saved predictions. We used identical participant selections for
all methods and calculated differences between methods within
each sample. The middle 95\% of the resulting values defined
each uncertainty interval. For reproducibility, we used NumPy's
\texttt{default\_rng}/PCG64 with seed 20261117 and calculated the
2.5th and 97.5th percentiles using linear interpolation.

If a score could not be calculated because its denominator was
zero, that repetition was omitted for that score and the omission
was recorded. All reported $F_1$ intervals, and all sensitivity
and precision intervals for the full 30-recording comparison,
used all 10,000 repetitions. In the separate comparison restricted
to the 21 recordings accepted by YASA, DETOKS had no predicted
events in four repetitions, making precision undefined. This left
9996 valid precision values; that interval is not shown in the table.

These intervals describe variation associated with the sampled
participants. The predictions, annotations, and detector settings
were held fixed, so the intervals do not include uncertainty in
expert labeling or in the earlier choice of methods and thresholds.
The 95\% level applies to each interval separately, rather than
to all comparisons collectively.

\begin{table}[t]
\centering
\footnotesize
\setlength{\tabcolsep}{8pt}
\caption{NapEEG comparison on all 30 recordings from 17 participants.
Detections were matched one-to-one to the assigned 2-s reference
intervals using IoU $\geq0.2$. Brackets give 95\% uncertainty
intervals from participant resampling. YASA's nine rejected
recordings remain included, with no detections on those recordings.
The intervals apply to the selected detector settings.}
\label{tab:napeeg-all30}
\begin{tabular}{@{}lc@{}}
\hline
Method & $F_1$ [95\% interval] \\
\hline
KoopmanWaveletGabor & 0.514 [0.458, 0.560] \\
M\"olle2011        & 0.473 [0.411, 0.521] \\
Concordia          & 0.473 [0.411, 0.523] \\
FASST              & 0.421 [0.358, 0.471] \\
Ray2015            & 0.413 [0.345, 0.471] \\
SUMOv2             & 0.403 [0.316, 0.468] \\
FASST2             & 0.402 [0.347, 0.448] \\
Martin2013         & 0.389 [0.325, 0.448] \\
Nir2011            & 0.389 [0.327, 0.441] \\
Lacourse2018       & 0.356 [0.258, 0.426] \\
SUMO               & 0.350 [0.273, 0.411] \\
UCSD               & 0.294 [0.202, 0.370] \\
YASA               & 0.251 [0.144, 0.348] \\
Ferrarelli2007     & 0.212 [0.138, 0.290] \\
Wamsley2012        & 0.109 [0.043, 0.169] \\
DETOKS             & 0.048 [0.012, 0.090] \\
\hline
\end{tabular}
\end{table}

\paragraph{Detection performance.}
KoopmanWaveletGabor achieved the highest observed pooled $F_1$
among the sixteen implementations under the primary matching
rule (Table~\ref{tab:napeeg-all30}). Its $F_1$ was 0.514,
compared with 0.473 for both M\"olle2011 and Concordia.
The pretrained neural networks SUMOv2 and SUMO achieved
0.403 and 0.350, respectively. The improvement over
M\"olle2011 was 0.0410, with a paired 95\% uncertainty
interval of [0.0104, 0.0694].

\paragraph{Additional checks.}
To examine the effect of YASA's recording rejections, we
recalculated every method's scores on the same 21 recordings
that YASA accepted. This subset was selected using the software's
amplitude checks, after the initial analysis; no detector was
rerun or modified. KoopmanWaveletGabor retained the highest
observed $F_1$ at 0.511, followed by Concordia at 0.484 and
M\"olle2011 at 0.477.

\paragraph{Development history and interpretation.}
NapEEG is a separate dataset from DREAMS, where the detector
was initially developed. However, after the initial NapEEG
evaluation, several existing detector variants and phase and
background thresholds were compared on these same recordings.
The reported KoopmanWaveletGabor version uses $R>0.90$ chosen after the NapEEG set was examined.  In the range of $R=0.9-0.98$ the sensitivity of results is small.  Its settings are explicit
and it has no learned weights. The uncertainty
intervals keep that selection fixed. 
\section{Discussion and conclusions}
\label{sec:supp-discussion}

In this Appendix we developed spectral tools that
extract Koopman spectral information directly from trajectory data,
without constructing a matrix approximation of the operator.
For $N$ observables sampled at $m$ uniformly spaced times,
FFT-based convolution computes the filtered time series at
a chosen central frequency and bandwidth in
$\mathcal O(Nm\log m)$ operations, assuming that the
truncated kernel contains at most $m$ samples.
For fixed record length, the cost therefore grows linearly
with the number of observables. This avoids constructing
a dense $N\times N$ Koopman approximation, whose storage grows
quadratically with the number of observables and whose computation
requires additional matrix operations. The method also avoids
the pairwise interactions between time samples in standard
transformer self-attention, whose cost grows quadratically with
sequence length at fixed model width.

The program of Meyer and collaborators
\cite{Meyer1,MeyerCoifman} establishes wavelets as a tool of
harmonic analysis on $\mathbb R^n$, using wavelet coefficients
to characterize function and distribution spaces and to obtain
almost-diagonal representations of broad classes of operators.
Here, spectral filters are applied through the functional calculus
of the Koopman operator. Their time-domain kernels average
observables along trajectories, producing frequency-localized
observables adapted to the dynamics. Evaluating these observables
across initial conditions reveals where their spectral content
is expressed on the attractor, providing the basis for
initial condition--frequency analysis (ICON-FA).

The resulting pseudo-eigenfunctions evolve approximately by
multiplication with a single oscillatory factor.
Specifically, Proposition~\ref{prop:spectral-filter-pseudoeigenfunction}
gives
\be
\frac{
\left\|
\mathcal K^t\phi_{\omega,\eta}
-e^{i\omega t}\phi_{\omega,\eta}
\right\|_{\mathcal H}
}{
\|\phi_{\omega,\eta}\|_{\mathcal H}
}
\leq
|t|\Delta_{\mathrm{eff}}(\omega,\eta;f).
\ee
Thus each filtered observable has approximately eigenfunction-like
evolution whenever
$|t|\Delta_{\mathrm{eff}}(\omega,\eta;f)\ll1$.
This is the precise sense in which these observables provide
an approximate counterpart to diagonal evolution, even when
the Koopman operator has continuous spectrum.

The periodic-orbit filtering result and
Proposition~\ref{prop:finite-shadowing-wavelet} relate these averages
to the recurrent geometry of the dynamics. Near a sufficiently
long and close passage along a resonant periodic orbit,
peak-normalized Gabor and Laplace filtering approximates its
Fourier harmonic, with explicit errors for orbit filtering,
trajectory separation, and the temporal tail.
Corollary~\ref{cor:selected-center-orbit-limit} gives an
orbit-supported weak-$*$ limit for trajectory wavelet measures
at centers selected from increasingly accurate, long passages.
The example in Section~\ref{sec:cantor-suspension-example} also
shows a resonant response on a more complex example of an aperiodic invariant set carrying
an irrational rotation factor.

Koopman Wavelet Modes associate spatial patterns with these
pseudo-eigenfunctions, and the reconstruction results specify
how families of such contributions represent the selected
observables. Together, these constructions connect operator
theory, harmonic analysis, and periodic-orbit geometry,
providing both a mathematical description of fleeting coherence
and a direct means of detecting it from data.

%
%

\end{document}